\pdfoutput=1
\documentclass[sigconf,nonacm]{acmart}

\newcommand{\cmark}{\ding{51}}
\usepackage{algorithm}
\usepackage{algorithmic}
\usepackage{enumitem}
\usepackage{placeins}
\usepackage{stfloats}
\setcopyright{none}
\renewcommand\footnotetextcopyrightpermission[1]{}

\newcommand{\ValKtOneAConeW}{277.3}

\newcommand{\ValKtOneACsixteenW}{274.0}

\newcommand{\ValKtOneACeightW}{275.1}

\newcommand{\ValKtOneADsevW}{234.2}

\newcommand{\ValKtOneADfivW}{201.3}

\newcommand{\ValKtOneADtwoW}{149.6}

\newcommand{\ValKtOneAPowerSpan}{125.5}

\newcommand{\ValKtOneAIdleW}{113.4}

\newcommand{\ValKtOneATotRatio}{5.82}

\newcommand{\ValKtOneADynRatio}{6.21}

\newcommand{\ValKtOneAThrRatio}{5.75}

\newcommand{\ValRatioCeightTot}{1.74}

\newcommand{\ValRatioCsixteenTot}{2.15}

\newcommand{\ValMjEight}{10.10}

\newcommand{\ValMjSixteen}{10.01}

\newcommand{\ValBirdCleanAcc}{54.17}

\newcommand{\ValBirdCleanJ}{42.9}

\newcommand{\ValHilVsStag}{89.0}

\newcommand{\ValHilVsNaive}{91.3}

\newcommand{\ValHilJtVsStag}{8.7}

\newcommand{\ValHilSplitInc}{17.0}

\newcommand{\ValHilPauseMult}{3.74}

\newcommand{\ValHilSlotTenJump}{82.3}

\newcommand{\ValHilHitDrop}{16.9}

\newcommand{\ValMrgMeterKOne}{+59}

\newcommand{\ValMrgMeterKTwo}{+6}

\newcommand{\ValMrgMeterKEight}{-102}

\newcommand{\ValMrgMeterKEleven}{-81}

\newcommand{\ValMrgAdmKOne}{+72}

\newcommand{\ValMrgAdmKTwo}{+40}

\newcommand{\ValMrgAdmKFour}{+4}

\newcommand{\ValMrgAdmKEight}{-84}

\newcommand{\ValMrgAdmKEleven}{-52}

\newcommand{\ValMrgFourFiftyMeterKTwo}{-441}

\newcommand{\TableKToneBRows}{%
$C=4$ & 72.0\% (16,692/23,198) & 6,506 & 0.0 & 324.2$\pm$14.8 (77.2) & 74.7\% (17,324/23,198) & 5,874 & 319.6$\pm$6.9 (84.7) & $1.01\times$ ($0.91\times$) & --- \\
$C=8$ & 4.3\% (2,708/62,589) & 20,489 & 2.0 & 347.9$\pm$35.6 (162.2) & 74.7\% (17,324/23,198) & 5,874 & 200.2$\pm$9.2 (71.1) & $1.74\times$ ($2.28\times$) & 10.10 \\
$C=16$ & 0.0\% (0/95,499) & 23,198 & 6.7 & 322.4$\pm$37.8 (146.4) & 74.2\% (17,216/23,198) & 5,982 & 150.1$\pm$5.6 (59.2) & $2.15\times$ ($2.47\times$) & 10.01 \\
$C=32$ & 0.0\% (0/102,005) & 23,198 & 2.0 & 300.4$\pm$39.5 (156.9) & 1.2\% (308/25,123) & 22,890 & 283.6$\pm$16.4 (163.1) & $1.06\times$ ($0.96\times$) & --- \\
}

\newcommand{\TableKTtwoRows}{%
\textbf{\texttt{Clean k=0} (Default)} & 65.0/120 (54.17\%) & 1.00 & 42.9$\pm$7.0 [42.8] & 1.18\,s & --- & Reference ($1.00\times$) \\
\texttt{ErrorOnly-Gate-1} & 64.3/120 (53.61\%) & 1.09 & 45.7$\pm$11.4 [45.5] & 1.48\,s & 1F/4S (50\%) & $1.07\times$ ($1.05\times$ tot) | +0.6\,pp ([-1.1,+2.5]) \\
\texttt{Best-of-3 Exec-Vote} & 63.3/120 (52.78\%) & 3.00 & 119.3$\pm$24.5 [119.5] & 9.44\,s & 0F/2S (52\%) & $2.82\times$ ($2.72\times$ tot) | +1.4\,pp ([-0.8,+4.0]) \\
\texttt{Free-Loop} ($k_{\max}{=}2$) & 58.3/120 (48.61\%) & 1.95 & 87.2$\pm$6.9 [87.2] & 2.40\,s & 6F/14S (52\%) & $2.05\times$ ($1.83\times$ tot) | +5.6\,pp ([-3.0,+13.0]) \\
}

\newcommand{\TableKTfourRows}{%
\texttt{Naive\_C8} (KV-Safe Baseline) & 6.5/14 & 36.4 (34.4)\,W & 2,290.8$\pm$419.5\,J & 193.2\,W & 100.0\% (100.0\%) & 66.8\% & 125.1\,J \\
\texttt{Staggered\_PI\_C8} (Async PI) & 5.5/14 & 34.5 (32.5)\,W & 1,812.0$\pm$33.2\,J & 202.4\,W & 100.0\% (100.0\%) & 66.8\% & 126.3\,J \\
\textbf{\texttt{SyncBurst\_Shared}} (5s Sync) & 2.0/14 & 11.5 (9.5)\,W & 198.9$\pm$53.1\,J & 189.7\,W & 90.0\% (100.0\%) & 66.8\% & 115.2\,J \\
\texttt{SyncBurst\_SplitPool} ($+$6+2 Split) & 2.5/14 & 12.8 (10.8)\,W & 232.8$\pm$29.2\,J & 179.8\,W & 90.0\% (100.0\%) & 66.8\% & 114.7\,J \\
\texttt{SyncBurst\_MidPause} ($+$Batch Hold) & 2.0/14 & 52.1 (50.1)\,W & 871.0$\pm$8.0\,J & 262.1\,W & 89.2\% (100.0\%) & 49.9\% & 121.7\,J \\
}

\newcommand{\TableMainDecompRows}{%
540\,MWh & [.02,.98] & 130.8 & 60.1 & 123.7 & 56.2 & 55.4 & $-3.98$ & $+0.79$ ([+0.00,+2.37]) \\
540\,MWh & [.10,.90] & 136.6 & 65.9 & 139.6 (2\,br) & 66.3 & 62.5 & $+0.42$ & $+3.82$ ([+0.00,+8.97]) \\
630\,MWh & [.02,.98] & 88.8 & 15.9 & 61.6 & 19.1 & 19.1 & $+3.24$ & $+0.00$ ([+0.00,+0.00]) \\
630\,MWh & [.10,.90] & 93.5 & 46.8 & 87.9 (3\,br) & 44.3 & 44.3 & $-2.48$ & $+0.00$ ([+0.00,+0.00]) \\
}

\newcommand{\TableThreeRegimeUntouchedRows}{%
\multicolumn{9}{l}{\emph{Regime 1: Short Uncorrelated ($L{\in}\{1,2\}$, 59d Jan--Feb~2026 Holdout, c=0.40, 450 usable MWh, 19 net-unavail)}} \\
\texttt{No-Sess.\ (Point)} $+$ Pace & 21 (21/0/0/0/0) & 99.32\% & 449.3 & 99.35\% & 99.60\% (115) & 0 & 16.1 & 6,514.7 \\
\texttt{No-Sess.\ (Robust)} $+$ Pace & 19 (18/0/1/0/0) & 99.32\% & 454.0 & 99.34\% & 99.72\% (82) & 0 & 16.1 & 6,473.4 \\
\texttt{Nest: Meter + Age} $+$ Pace & 19 (18/0/1/0/0) & 99.32\% & 454.0 & 99.34\% & 99.72\% (82) & 0 & 16.1 & 6,473.4 \\
\textbf{\texttt{Nest: Age + Tier} $+$ Pace} & 19 (18/0/1/0/0) & 99.32\% & 454.0 & 99.34\% & 99.72\% (82) & 0 & 16.1 & 6,473.4 \\
\texttt{Exact Placebo: Shuf.-Tier} $+$ Pace & 19 (18/0/1/0/0) & 99.32\% & 454.0 & 99.34\% & 99.72\% (82) & 0 & 16.1 & 6,473.4 \\
\emph{\texttt{Active-Session Oracle} (Info Ref.)} & 18 (18/0/0/0/0) & 99.35\% & 433.7 & 99.37\% & 99.67\% (94) & 0 & 5.6 & 6,528.9 \\
\midrule
\multicolumn{9}{l}{\emph{Regime 2: Long Dispersed (EXACT SAME tasks \& MWh as Clustered, dispersed starts, Jan--Feb~2026, 450 usable MWh)}} \\
\texttt{No-Sess.\ (Point)} $+$ Pace & 23 (22/0/1/0/0) & 99.23\% & 604.5 & 99.14\% & 99.55\% (130) & 0 & 22.9 & 6,709.5 \\
\texttt{No-Sess.\ (Robust)} $+$ Pace & 18 (18/0/0/0/0) & 99.25\% & 594.7 & 99.15\% & 99.54\% (132) & 0 & 23.0 & 6,587.7 \\
\texttt{Nest: Meter + Age} $+$ Pace & 18 (18/0/0/0/0) & 99.25\% & 594.8 & 99.15\% & 99.55\% (130) & 0 & 22.8 & 6,601.3 \\
\textbf{\texttt{Nest: Age + Tier} $+$ Pace} & 16 (16/0/0/0/0) & 99.25\% & 583.9 & 99.17\% & 99.51\% (142) & 0 & 15.7 & 6,551.7 \\
\texttt{Exact Placebo: Shuf.-Tier} $+$ Pace & 18 (18/0/0/0/0) & 99.24\% & 600.9 & 99.14\% & 99.55\% (131) & 0 & 22.6 & 6,589.3 \\
\emph{\texttt{Active-Session Oracle} (Info Ref.)} & 20 (20/0/0/0/0) & 99.29\% & 528.9 & 99.25\% & 99.61\% (111) & 0 & 5.5 & 6,902.3 \\
\midrule
\multicolumn{9}{l}{\emph{Regime 3: Long Clustered Waves (EXACT SAME tasks clustered into waves, Jan--Feb~2026, 450 usable MWh)}} \\
\texttt{Grid-Blind} ($0$ usable MWh) & 268 (267/0/1/0/0) & 100.00\% & 0.0 & 100.00\% & 100.00\% (0) & 0 & 0.0 & 9,532.5 \\
\texttt{No-Sess.\ (Point)} $+$ Pace & 24 (21/0/1/2/0) & 99.11\% & 859.0 & 98.78\% & 99.74\% (76) & 0 & 35.6 & 6,908.1 \\
\texttt{No-Sess.\ (Robust)} $+$ Pace & 4 (4/0/0/0/0) & 98.88\% & 1147.4 & 98.37\% & 99.60\% (115) & 0 & 35.6 & 6,436.1 \\
\texttt{Nest: Meter + Age} $+$ Pace & 10 (9/0/0/1/0) & 99.01\% & 994.4 & 98.58\% & 99.75\% (72) & 0 & 32.8 & 6,448.6 \\
\textbf{\texttt{Nest: Age + Tier} $+$ Pace} & 11 (10/0/1/0/0) & 99.13\% & 1110.2 & 98.42\% & 99.78\% (62) & 0 & 19.6 & 6,439.4 \\
\texttt{Exact Placebo: Shuf.-Tier} $+$ Pace & 5 (4/0/0/1/0) & 98.86\% & 1154.7 & 98.36\% & 99.59\% (118) & 0 & 32.9 & 6,453.3 \\
\emph{\texttt{Active-Session Oracle} (Info Ref.)} & 15 (15/0/0/0/0) & 99.18\% & 956.8 & 98.64\% & 99.80\% (59) & 0 & 6.1 & 6,613.3 \\
\texttt{KV-Oblivious} $+$ Pace & 63 (4/0/0/27/32) & 98.43\% & 1419.1 & 97.98\% & 99.52\% (137) & 6401 & 35.5 & 7,067.5 \\
\emph{\texttt{Foresight Comparator}} & 2 (2/0/0/0/0) & 98.83\% & 962.1 & 98.63\% & 99.60\% (115) & 0 & 0.0 & 2,403.6 \\
}

\newcommand{\TableProspectiveAllRegimesRows}{%
c=0.40 / Short-Unc & Meter-Only & 810 & MISS (2br, 100.00\%, Sh 100.0\%) & PASS (0br, 99.59\%, Sh 99.4\%) & MISS (11br, 99.78\%, Sh 99.7\%) & 180 / None \\
c=0.40 / Short-Unc & \textbf{Age+Tier} & 810 & MISS (2br, 100.00\%, Sh 100.0\%) & PASS (0br, 99.59\%, Sh 99.4\%) & MISS (11br, 99.78\%, Sh 99.7\%) & 180 / None \\
c=0.40 / Short-Unc & \emph{Oracle Ref.} & 720 & PASS (0br, 100.00\%, Sh 100.0\%) & PASS (0br, 99.53\%, Sh 99.4\%) & MISS (13br, 99.66\%, Sh 99.8\%) & 180 / None \\
c=0.40 / Long-Disp & Meter-Only & 810 & MISS (2br, 100.00\%, Sh 100.0\%) & PASS (0br, 99.59\%, Sh 99.4\%) & MISS (12br, 99.74\%, Sh 99.5\%) & 270 / None \\
c=0.40 / Long-Disp & \textbf{Age+Tier} & 720 & MISS (1br, 100.00\%, Sh 100.0\%) & MISS (0br, 99.49\%, Sh 99.4\%) & MISS (11br, 99.70\%, Sh 99.5\%) & 270 / None \\
c=0.40 / Long-Disp & \emph{Oracle Ref.} & 720 & PASS (0br, 100.00\%, Sh 100.0\%) & MISS (0br, 99.43\%, Sh 99.4\%) & MISS (13br, 99.69\%, Sh 99.6\%) & 270 / None \\
c=0.40 / Long-Clust & Meter-Only & 540 & PASS (0br, 99.78\%, Sh 100.0\%) & MISS (0br, 99.13\%, Sh 99.5\%) & MISS (4br, 99.05\%, Sh 99.6\%) & 540 / None \\
c=0.40 / Long-Clust & \textbf{Age+Tier} & 630 & PASS (0br, 99.96\%, Sh 100.0\%) & MISS (0br, 99.28\%, Sh 99.5\%) & MISS (9br, 99.41\%, Sh 99.8\%) & 540 / None \\
c=0.40 / Long-Clust & \emph{Oracle Ref.} & 720 & PASS (0br, 99.95\%, Sh 100.0\%) & MISS (0br, 99.42\%, Sh 99.4\%) & MISS (9br, 99.59\%, Sh 99.8\%) & 180 / None \\
\midrule
c=0.45 / Short-Unc & Meter-Only & 540 & PASS (0br, 100.00\%, Sh 100.0\%) & MISS (1br, 99.85\%, Sh 99.9\%) & MISS (10br, 99.81\%, Sh 100.0\%) & 180 / None \\
c=0.45 / Short-Unc & \textbf{Age+Tier} & 540 & PASS (0br, 100.00\%, Sh 100.0\%) & MISS (1br, 99.85\%, Sh 99.9\%) & MISS (10br, 99.81\%, Sh 100.0\%) & 180 / None \\
c=0.45 / Short-Unc & \emph{Oracle Ref.} & 540 & PASS (0br, 100.00\%, Sh 100.0\%) & MISS (1br, 99.89\%, Sh 99.8\%) & MISS (10br, 99.81\%, Sh 100.0\%) & 180 / None \\
c=0.45 / Long-Disp & Meter-Only & 540 & PASS (0br, 100.00\%, Sh 100.0\%) & MISS (1br, 99.82\%, Sh 99.8\%) & MISS (10br, 99.82\%, Sh 100.0\%) & 270 / None \\
c=0.45 / Long-Disp & \textbf{Age+Tier} & 540 & PASS (0br, 100.00\%, Sh 100.0\%) & MISS (1br, 99.83\%, Sh 99.8\%) & MISS (11br, 99.81\%, Sh 100.0\%) & 270 / None \\
c=0.45 / Long-Disp & \emph{Oracle Ref.} & 540 & PASS (0br, 100.00\%, Sh 100.0\%) & MISS (1br, 99.85\%, Sh 99.8\%) & MISS (10br, 99.81\%, Sh 100.0\%) & 270 / None \\
c=0.45 / Long-Clust & Meter-Only & 270 & MISS (1br, 99.96\%, Sh 100.0\%) & MISS (1br, 99.68\%, Sh 99.9\%) & MISS (10br, 99.46\%, Sh 100.0\%) & 540 / None \\
c=0.45 / Long-Clust & \textbf{Age+Tier} & None & --- & --- & --- & None / None \\
c=0.45 / Long-Clust & \emph{Oracle Ref.} & None & --- & --- & --- & None / None \\
}

\newcommand{\TableFrontierJFtwofiveRows}{%
450\,MWh (500) & 181.5 / 1 (99.68\%) & 168.3 / 3 (99.75\%) & 136.6 / 4 (99.84\%) & 174.4 / 1 (99.69\%) & 47.4 / 0 (99.95\%)\cmark \\
540\,MWh (600) & 130.8 / 0 (99.78\%)\cmark & 137.2 / 0 (99.80\%)\cmark & 63.0 / 0 (99.93\%)\cmark & 119.3 / 0 (99.80\%)\cmark & 47.4 / 0 (99.95\%)\cmark \\
630\,MWh (700) & 88.8 / 0 (99.86\%)\cmark & 95.5 / 0 (99.88\%)\cmark & 44.3 / 0 (99.96\%)\cmark & 82.7 / 0 (99.87\%)\cmark & 47.4 / 0 (99.95\%)\cmark \\
720\,MWh (800) & 31.3 / 0 (99.95\%)\cmark & 47.1 / 1 (99.95\%) & 44.3 / 0 (99.96\%)\cmark & 29.7 / 0 (99.95\%)\cmark & 47.4 / 0 (99.95\%)\cmark \\
900\,MWh (1000) & 4.5 / 0 (99.99\%)\cmark & 41.0 / 0 (99.96\%)\cmark & 44.3 / 0 (99.96\%)\cmark & 2.8 / 0 (100.00\%)\cmark & 47.4 / 0 (99.95\%)\cmark \\
1080\,MWh (1200) & 4.5 / 1 (99.99\%) & 41.0 / 0 (99.96\%)\cmark & 44.3 / 0 (99.96\%)\cmark & 2.8 / 1 (100.00\%) & 48.3 / 0 (99.95\%)\cmark \\
}

\newcommand{\TableFrontierUntouchedRows}{%
180\,MWh (200) & 2402.0 / 17 (97.72\%) & 1552.2 / 22 (98.36\%) & 1691.5 / 21 (98.50\%) & 2746.3 / 18 (97.05\%) & 1553.5 / 22 (98.64\%) \\
270\,MWh (300) & 1646.7 / 9 (98.07\%) & 1292.7 / 18 (98.69\%) & 1387.4 / 17 (98.76\%) & 1668.3 / 11 (98.03\%) & 1308.4 / 20 (98.88\%) \\
360\,MWh (400) & 1373.5 / 6 (98.57\%) & 1199.7 / 16 (98.88\%) & 1271.6 / 15 (98.93\%) & 1371.7 / 8 (98.61\%) & 1156.7 / 15 (99.00\%) \\
450\,MWh (500) & 1147.4 / 4 (98.88\%) & 994.4 / 10 (99.01\%) & 1110.2 / 11 (99.13\%) & 1154.7 / 5 (98.86\%) & 956.8 / 15 (99.18\%) \\
540\,MWh (600) & 952.5 / 4 (99.05\%) & 832.1 / 10 (99.23\%) & 955.6 / 10 (99.28\%) & 922.4 / 5 (99.07\%) & 763.5 / 11 (99.35\%) \\
630\,MWh (700) & 818.2 / 4 (99.25\%) & 678.4 / 10 (99.36\%) & 773.0 / 9 (99.41\%) & 803.8 / 4 (99.28\%) & 611.0 / 10 (99.51\%) \\
720\,MWh (800) & 652.7 / 3 (99.41\%) & 500.7 / 8 (99.54\%) & 619.8 / 8 (99.51\%) & 649.6 / 4 (99.42\%) & 509.7 / 9 (99.59\%) \\
810\,MWh (900) & 404.7 / 3 (99.59\%) & 360.7 / 9 (99.60\%) & 499.4 / 7 (99.59\%) & 393.6 / 4 (99.58\%) & 417.9 / 9 (99.70\%) \\
900\,MWh (1000) & 239.5 / 3 (99.67\%) & 274.6 / 10 (99.67\%) & 393.0 / 6 (99.67\%) & 219.9 / 4 (99.68\%) & 335.9 / 8 (99.74\%) \\
1080\,MWh (1200) & 177.9 / 3 (99.75\%) & 145.6 / 9 (99.82\%) & 256.5 / 8 (99.80\%) & 168.8 / 4 (99.77\%) & 228.4 / 8 (99.81\%) \\
}

\newcommand{\TableFixedBandAdmLogRows}{%
JF25, 540\,MWh & [.02,.98] & 130.8 / 0\cmark & 126.4 / 0\cmark & 56.2 / 0\cmark & 55.4 / 0\cmark \\
JF25, 540\,MWh & [.10,.90] & 136.6 / 0\cmark & 137.9 / 0\cmark & 66.3 / 0\cmark & 62.5 / 0\cmark \\
JF25, 630\,MWh & [.02,.98] & 88.8 / 0\cmark & 89.2 / 0\cmark & 19.1 / 0\cmark & 19.1 / 0\cmark \\
JF25, 630\,MWh & [.10,.90] & 93.5 / 0\cmark & 95.5 / 0\cmark & 44.3 / 0\cmark & 44.3 / 0\cmark \\
JF25, 900\,MWh & [.02,.98] & 4.5 / 0\cmark & 2.8 / 0\cmark & 2.8 / 0\cmark & 2.8 / 0\cmark \\
JF25, 900\,MWh & [.10,.90] & 39.1 / 0\cmark & 41.0 / 0\cmark & 44.3 / 0\cmark & 44.3 / 0\cmark \\
JF26, 450\,MWh & [.02,.98] & 1147.4 / 4 & 1143.1 / 5 & 1233.8 / 5 & 1226.5 / 4 \\
JF26, 450\,MWh & [.10,.90] & 1001.0 / 10 & 1009.3 / 10 & 1339.4 / 12 & 1331.3 / 11 \\
JF26, 1080\,MWh & [.02,.98] & 177.9 / 3 & 168.8 / 4 & 172.0 / 4 & 158.6 / 3 \\
JF26, 1080\,MWh & [.10,.90] & 147.4 / 9 & 151.5 / 9 & 329.3 / 8 & 328.7 / 8 \\
}

\newcommand{\TableAppFiveDayRows}{%
2025-01-13 & 114.8 & 31 & 444/495 & 198.3 & 0.0/25.5 (+25.5) & 0.0/0.0/0.0 (+0.0) & 381/431 \\
2025-01-15 & 53.6 & 35 & 301/300 & 125.0 & 57.5/8.2 (-49.3) & 57.5/37.2/36.4 (-20.3) & 328/340 \\
2025-01-28 & 16.9 & 63 & 303/300 & 177.6 & 43.8/7.5 (-36.2) & 43.8/16.1/16.1 (-27.6) & 218/223 \\
2025-01-31 & 175.3 & 16 & 600/600 & 197.1 & 1.7/16.1 (+14.4) & 1.7/0.0/0.0 (-1.7) & 595/595 \\
2025-02-04 & 45.4 & 41 & 301/300 & 193.7 & 25.0/2.9 (-22.1) & 25.0/0.0/0.0 (-25.0) & 282/297 \\
}

\newcommand{\TableAppTwoSixDecompRows}{%
\multicolumn{9}{l}{\emph{Panel A: $1{,}080$ Usable MWh ($H{=}12$, $[0.02,0.98]$, required $(995{\times}45{,}908{+}999)//1000 = 45{,}679$; joint exogenous notice)}} \\
\texttt{CFG-0} & \texttt{No-Sess.}, $k{=}0$ (0\,m) & 3 (3/0/0) & 45,795/45,908 ($+116$) & 99.75\% & 99.82\% (0) & 177.9 & FAIL: pcc & 6,813.6 (7546/-2071/1338) \\
\texttt{CFG-JNT-1} & \texttt{No-Sess.}, $k{=}1$ (15\,m) & 1 (0/0/1) & 45,738/45,908 ($+59$) & 99.63\% & 99.79\% (0) & 296.2 & FAIL: thermal & 5,304.1 (7263/-3196/1236) \\
\texttt{CFG-JNT-2} & \texttt{No-Sess.}, $k{=}2$ (30\,m) & 0 (0/0/0) & 45,685/45,908 ($+6$) & 99.51\% & 99.81\% (0) & 357.0 & \textbf{PASS}\cmark & 4,700.5 (6785/-3279/1195) \\
\texttt{CFG-JNT-4} & \texttt{No-Sess.}, $k{=}4$ (60\,m) & 0 (0/0/0) & 45,656/45,908 ($-23$) & 99.45\% & 99.81\% (0) & 361.1 & FAIL: int & 4,137.9 (6661/-3729/1205) \\
\texttt{CFG-JNT-8} & \texttt{No-Sess.}, $k{=}8$ (120\,m) & 0 (0/0/0) & 45,577/45,908 ($-102$) & 99.28\% & 99.83\% (0) & 534.7 & FAIL: int & 3,896.6 (6296/-3688/1288) \\
\texttt{CFG-JNT-11} & \texttt{No-Sess.}, $k{=}11$ (165\,m) & 0 (0/0/0) & 45,598/45,908 ($-81$) & 99.32\% & 99.95\% (0) & 518.6 & FAIL: int & 3,054.2 (6070/-3821/805) \\
\texttt{CFG-PCC-11} & \texttt{No-Sess.}, PCC+feas only ($k{=}11$) & 0 (0/0/0) & 45,579/45,908 ($-100$) & 99.28\% & 99.70\% (0) & 508.2 & FAIL: int & --- \\
\texttt{CFG-PRC-11} & \texttt{No-Sess.}, Price only ($k{=}11$) & 4 (4/0/0) & 45,809/45,908 ($+130$) & 99.78\% & 99.90\% (0) & 113.2 & FAIL: pcc & --- \\
\texttt{CFG-0} & \texttt{Adm-Log}, $k{=}0$ (0\,m) & 4 (3/0/1) & 45,820/45,908 ($+141$) & 99.81\% & 99.89\% (0) & 172.0 & FAIL: pcc+thermal & 6,802.6 (7621/-2166/1348) \\
\texttt{CFG-JNT-1} & \texttt{Adm-Log}, $k{=}1$ (15\,m) & 0 (0/0/0) & 45,751/45,908 ($+72$) & 99.66\% & 99.82\% (0) & 319.8 & \textbf{PASS}\cmark & 5,321.5 (7294/-3209/1237) \\
\texttt{CFG-JNT-2} & \texttt{Adm-Log}, $k{=}2$ (30\,m) & 0 (0/0/0) & 45,719/45,908 ($+40$) & 99.59\% & 99.85\% (0) & 493.3 & \textbf{PASS}\cmark & 4,618.5 (6780/-3358/1196) \\
\texttt{CFG-JNT-4} & \texttt{Adm-Log}, $k{=}4$ (60\,m) & 0 (0/0/0) & 45,683/45,908 ($+4$) & 99.51\% & 99.91\% (0) & 478.3 & \textbf{PASS}\cmark & 4,107.2 (6657/-3761/1211) \\
\texttt{CFG-JNT-8} & \texttt{Adm-Log}, $k{=}8$ (120\,m) & 0 (0/0/0) & 45,595/45,908 ($-84$) & 99.32\% & 99.83\% (0) & 500.4 & FAIL: int & 3,713.0 (6286/-3871/1298) \\
\texttt{CFG-JNT-11} & \texttt{Adm-Log}, $k{=}11$ (165\,m) & 0 (0/0/0) & 45,627/45,908 ($-52$) & 99.39\% & 99.92\% (0) & 471.7 & FAIL: int & 3,038.8 (6059/-3818/798) \\
\texttt{CFG-R01} & \texttt{No-Sess.}, No $0{\to}1$ Ramp & 0 (0/0/0) & 45,795/45,908 ($+116$) & 99.75\% & 99.79\% (0) & 177.9 & \textbf{PASS}\cmark & 6,556.9 (7550/-2334/1341) \\
\texttt{CFG-R01} & \texttt{Adm-Log}, No $0{\to}1$ Ramp & 1 (0/0/1) & 45,806/45,908 ($+127$) & 99.78\% & 99.89\% (0) & 185.0 & FAIL: thermal & 6,564.1 (7623/-2409/1350) \\
\midrule
\multicolumn{9}{l}{\emph{Panel B: $450$ Usable MWh ($H{=}12$, $[0.02,0.98]$; separate capacity --- no tested $k{\le}11$ meets $99.5\%$ threshold)}} \\
\texttt{CFG-0} & \texttt{No-Sess.}, $k{=}0$ (0\,m) & 4 (4/0/0) & 45,394/45,908 ($-285$) & 98.88\% & 99.60\% (0) & 1147.4 & FAIL: pcc+int & 6,436.1 (7246/-1487/677) \\
\texttt{CFG-JNT-2} & \texttt{No-Sess.}, $k{=}2$ (30\,m) & 0 (0/0/0) & 45,238/45,908 ($-441$) & 98.54\% & 99.43\% (0) & 1380.6 & FAIL: int & 5,493.2 (7022/-2162/633) \\
\texttt{CFG-JNT-11} & \texttt{No-Sess.}, $k{=}11$ (165\,m) & 0 (0/0/0) & 45,217/45,908 ($-462$) & 98.49\% & 99.15\% (0) & 1246.9 & FAIL: int & 4,029.1 (5925/-2454/559) \\
\texttt{CFG-0} & \texttt{Adm-Log}, $k{=}0$ (0\,m) & 5 (4/0/1) & 45,422/45,908 ($-257$) & 98.94\% & 99.62\% (0) & 1233.8 & FAIL: pcc+thermal+int & 6,460.8 (7295/-1513/679) \\
\texttt{CFG-JNT-2} & \texttt{Adm-Log}, $k{=}2$ (30\,m) & 0 (0/0/0) & 45,207/45,908 ($-472$) & 98.47\% & 99.46\% (0) & 1520.5 & FAIL: int & 5,395.7 (6939/-2177/634) \\
\texttt{CFG-JNT-11} & \texttt{Adm-Log}, $k{=}11$ (165\,m) & 0 (0/0/0) & 45,218/45,908 ($-461$) & 98.50\% & 99.12\% (0) & 1347.0 & FAIL: int & 3,931.2 (5889/-2522/564) \\
\texttt{CFG-R01} & \texttt{No-Sess.}, No $0{\to}1$ Ramp & 1 (1/0/0) & 45,388/45,908 ($-291$) & 98.87\% & 99.58\% (0) & 1155.0 & FAIL: pcc+int & 6,179.2 (7249/-1749/679) \\
\midrule
\multicolumn{9}{l}{\emph{Panel C: Full Point Foresight Comparator ($q{=}0.50$, different horizon $H$ \& information class --- not part of $H{=}12$ curve)}} \\
\texttt{CFG-F12} & 450\,MWh, Point Foresight ($H{=}12$) & 2 (2/0/0) & 45,370/45,908 ($-309$) & 98.83\% & 99.60\% (0) & 962.1 & FAIL: pcc+int & 2,403.6 (5978/-4087/512) \\
\texttt{CFG-F24} & 450\,MWh, Point Foresight ($H{=}24$) & 0 (0/0/0) & 45,715/45,908 ($+36$) & 99.58\% & 99.91\% (0) & 384.8 & \textbf{PASS}\cmark & 2,251.6 (5732/-4204/724) \\
\texttt{CFG-F48} & 450\,MWh, Point Foresight ($H{=}48$) & 0 (0/0/0) & 45,741/45,908 ($+62$) & 99.64\% & 99.87\% (0) & 355.2 & \textbf{PASS}\cmark & 1,937.5 (5672/-4565/830) \\
\texttt{CFG-F12} & 1080\,MWh, Point Foresight ($H{=}12$) & 3 (3/0/0) & 45,853/45,908 ($+174$) & 99.88\% & 99.92\% (0) & 117.1 & FAIL: pcc & 2,468.7 (5985/-4202/686) \\
\texttt{CFG-F24} & 1080\,MWh, Point Foresight ($H{=}24$) & 1 (1/0/0) & 45,905/45,908 ($+226$) & 99.99\% & 100.00\% (0) & 3.2 & FAIL: pcc & -725.6 (5679/-7612/1207) \\
\texttt{CFG-F48} & 1080\,MWh, Point Foresight ($H{=}48$) & 1 (0/1/0) & 45,904/45,908 ($+225$) & 99.99\% & 100.00\% (0) & 7.7 & FAIL: ramp & -1,085.0 (5637/-8250/1529) \\
}

\newcommand{\TableAppSeedRows}{%
\texttt{No-Sess.} & $k{=}0$ (0\,m) & 0/5 (\texttt{FFFFF}) & --- & [+116, +226, +131, +89, +131] & $+89$ / $+131$ & 13 (122.8\,MW) & 0 & 172.2 \\
\texttt{No-Sess.} & $k{=}1$ (15\,m) & 2/5 (\texttt{FTFFT}) & --- & [+59, +131, +54, -25, +0] & $-25$ / $+54$ & 1 (15.2\,MW) & 1 (0.021$^\circ$C) & 330.8 \\
\texttt{No-Sess.} & $k{=}2$ (30\,m) & 2/5 (\texttt{TTFFF}) & --- & [+6, +112, -2, -109, -58] & $-109$ / $-2$ & 0 & 0 & 401.1 \\
\texttt{No-Sess.} & $k{=}4$ (60\,m) & 1/5 (\texttt{FTFFF}) & --- & [-23, +43, -76, -149, -112] & $-149$ / $-76$ & 0 & 0 & 498.1 \\
\texttt{No-Sess.} & $k{=}11$ (165\,m) & 0/5 (\texttt{FFFFF}) & --- & [-81, -49, -41, -182, -160] & $-182$ / $-81$ & 0 & 0 & 518.6 \\
\midrule
\texttt{Adm-Log} & $k{=}0$ (0\,m) & 0/5 (\texttt{FFFFF}) & None & [+141, +204, +143, +115, +123] & $+115$ / $+141$ & 14 (97.2\,MW) & 1 (0.093$^\circ$C) & 172.0 \\
\texttt{Adm-Log} & $k{=}1$ (15\,m) & 4/5 (\texttt{TTTFT}) & 501, 503 & [+72, +108, +65, +1, +42] & $+1$ / $+65$ & 1 (1.1\,MW) & 0 & 383.6 \\
\texttt{Adm-Log} & $k{=}2$ (30\,m) & 3/5 (\texttt{TTTFF}) & 503 & [+40, +100, +22, -25, -21] & $-25$ / $+22$ & 0 & 0 & 521.2 \\
\texttt{Adm-Log} & $k{=}4$ (60\,m) & 3/5 (\texttt{TTTFF}) & 501, 503 & [+4, +37, +1, -71, -76] & $-76$ / $+1$ & 0 & 0 & 487.8 \\
\texttt{Adm-Log} & $k{=}11$ (165\,m) & 1/5 (\texttt{FFTFF}) & 503 & [-52, -26, +3, -164, -89] & $-164$ / $-52$ & 0 & 0 & 474.3 \\
}

\newcommand{\TableAppTaskDiffRows}{%
Seed 501 & $+6\to +40$ & PASS$\to$PASS & $+34$ & $+136.26$ & 45 (12/33) & 13.6/207.8/221.4 & 79 (79/0) & 85.2/0.0/85.2 & 357.0 / 493.3 \\
Seed 502 & $+112\to +100$ & PASS$\to$PASS & $-12$ & $+77.12$ & 17 (2/15) & 2.2/80.0/82.1 & 5 (5/0) & 5.0/0.0/5.0 & 215.8 / 293.0 \\
Seed 503 & $-2\to +22$ & \textbf{FAIL$\to$PASS} & $+24$ & $+120.12$ & 45 (14/31) & 14.8/177.8/192.6 & 69 (69/0) & 72.5/0.0/72.5 & 401.1 / 521.2 \\
Seed 504 & $-109\to -25$ & FAIL$\to$FAIL & $+84$ & $-118.05$ & 2 (1/1) & 0.8/4.1/4.9 & 86 (83/3) & 105.9/17.0/123.0 & 687.2 / 569.2 \\
Seed 505 & $-58\to -21$ & FAIL$\to$FAIL & $+37$ & $-61.02$ & 54 (22/32) & 24.0/145.4/169.4 & 91 (58/33) & 67.4/163.1/230.4 & 736.2 / 675.2 \\
\textbf{Median paired} & --- & 2/5$\to$3/5 & $\mathbf{+34}$ & $\mathbf{+77.12}$ & --- & --- & --- & --- & 401.1 / 521.2 (marg.) \\
}

\newcommand{\TableAppThermalRescoreRows}{%
\texttt{No-Sess.}, $k{=}0$ (0\,m) & 0/5 & 0/5 & 0/5 & 0 / 0 / 0 & None & None \\
\texttt{No-Sess.}, $k{=}1$ (15\,m) & 2/5 & 2/5 & 3/5 & 1 / 1 / 0 & None & 501 \\
\texttt{No-Sess.}, $k{=}2$ (30\,m) & 2/5 & 2/5 & 2/5 & 0 / 0 / 0 & None & None \\
\texttt{No-Sess.}, $k{=}4$ (60\,m) & 1/5 & 1/5 & 1/5 & 0 / 0 / 0 & None & None \\
\texttt{No-Sess.}, $k{=}11$ (165\,m) & 0/5 & 0/5 & 0/5 & 0 / 0 / 0 & None & None \\
\texttt{Adm-Log}, $k{=}0$ (0\,m) & 0/5 & 0/5 & 0/5 & 1 / 1 / 1 & None & None \\
\texttt{Adm-Log}, $k{=}1$ (15\,m) & 3/5 & 4/5 & 4/5 & 1 / 0 / 0 & 501 & None \\
\texttt{Adm-Log}, $k{=}2$ (30\,m) & 3/5 & 3/5 & 3/5 & 0 / 0 / 0 & None & None \\
\texttt{Adm-Log}, $k{=}4$ (60\,m) & 3/5 & 3/5 & 3/5 & 0 / 0 / 0 & None & None \\
\texttt{Adm-Log}, $k{=}11$ (165\,m) & 1/5 & 1/5 & 1/5 & 0 / 0 / 0 & None & None \\
}

\newcommand{\TableAppBoundaryRows}{%
\multicolumn{8}{l}{\emph{Axis 1: Paired Deep-Task Label Swaps (\texttt{MASK-T12}, $t{\ge}12$, clean $A{=}55.4$\,MWh; $4{,}200$ deep / $45{,}527$ total int.\ tasks)}} \\
Frozen, $\eta=0\%$ (all-task 0.0\%) & 540 & [.02,.98] & 130.8 / 0 & 55.4 / 0 & 55.4 / 0 & $+0.0$ & 100.0\% \\
Frozen, $\eta=10\%$ (all-task 1.9\%) & 540 & [.02,.98] & 130.8 / 0 & 63.5 / 0 & 72.0 / 0 & $-8.6$ & 114.6\% \\
Frozen, $\eta=25\%$ (all-task 4.6\%) & 540 & [.02,.98] & 130.8 / 0 & 72.9 / 0 & 81.7 / 0 & $-8.8$ & 118.0\% \\
Frozen, $\eta=50\%$ (all-task 9.2\%) & 540 & [.02,.98] & 130.8 / 0 & 96.6 / 0 & 99.7 / 0 & $-3.1$ & 109.9\% \\
Retrained, $\eta=10\%$ (all-task 1.9\%) & 540 & [.02,.98] & 130.8 / 0 & 63.2 / 0 & 72.0 / 0 & $-8.7$ & 114.9\% \\
Retrained, $\eta=25\%$ (all-task 4.6\%) & 540 & [.02,.98] & 130.8 / 0 & 64.4 / 0 & 70.2 / 0 & $-5.8$ & 109.6\% \\
Retrained, $\eta=50\%$ (all-task 9.2\%) & 540 & [.02,.98] & 130.8 / 0 & 68.6 / 0 & 80.0 / 0 & $-11.3$ & 122.3\% \\
\midrule
\multicolumn{8}{l}{\emph{Axis 3a: Fixed-Manifest Overlap (\texttt{MASK-T8}, $t{\ge}8$, clean $A{=}56.2$\,MWh, exact $201.0$\,MW peak; $\dagger$ = $2025\text{-}01\text{-}19$ s$31$, $3.83$\,MW ramp br.)}} \\
Fixed Partial (deep rec 73\%, all 5.1\%) & 540 & [.02,.98] & 130.8 / 0 & 67.6 / 1$^\dagger$ & 69.0 / 0 & $-1.4$ & --- (br diff) \\
Fixed Partial (deep rec 73\%, all 5.1\%) & 630 & [.02,.98] & 88.8 / 0 & 21.2 / 0 & 15.4 / 0 & $+5.8$ & 92.1\% \\
Fixed High (deep rec 39\%, all 11.3\%) & 540 & [.02,.98] & 130.8 / 0 & 94.1 / 0 & 116.9 / 0 & $-22.8$ & --- (small $\Delta$) \\
Fixed High (deep rec 39\%, all 11.3\%) & 630 & [.02,.98] & 88.8 / 0 & 44.7 / 0 & 64.9 / 0 & $-20.2$ & 184.4\% \\
\midrule
\multicolumn{8}{l}{\emph{Axis 3b: Joint Stress Overlap (\texttt{MASK-T12}, peak $265$--$267$\,MW) \& Axis 4: Heavy Tail (\texttt{MASK-T12}, $L{\le}16$, $5.41\%$ slots $\ge 8$)}} \\
Joint Partial ($\{1..4\}$ vs.\ $\{3..8\}$) & 540 & [.02,.98] & 241.9 / 1 & 169.8 / 0 & 176.8 / 0 & $-7.0$ & --- (br diff) \\
Joint Partial ($\{1..4\}$ vs.\ $\{3..8\}$) & 630 & [.02,.98] & 206.8 / 1 & 130.5 / 0 & 130.7 / 0 & $-0.2$ & --- (br diff) \\
Joint High ($\{2..6\}$ vs.\ $\{3..7\}$) & 540 & [.02,.98] & 331.2 / 0 & 282.7 / 0 & 272.9 / 0 & $+9.8$ & 83.2\% \\
Joint High ($\{2..6\}$ vs.\ $\{3..7\}$) & 630 & [.02,.98] & 300.4 / 0 & 224.8 / 0 & 219.4 / 0 & $+5.4$ & 93.3\% \\
Heavy tail, \texttt{Adm-Log} ($L_{\mathrm{mem}}{=}8$) & 540 & [.02,.98] & 146.5 / 2 & 64.7 / 0 & 61.2 / 0 & $+3.5$ & --- (br diff) \\
Heavy tail, \texttt{Adm-Log} ($L_{\mathrm{mem}}{=}16$) & 540 & [.02,.98] & 146.5 / 2 & 63.3 / 0 & 61.2 / 0 & $+2.1$ & --- (br diff) \\
Heavy tail, \texttt{Adm-Log} ($L_{\mathrm{mem}}{=}8$) & 540 & [.10,.90] & 129.4 / 0 & 58.5 / 0 & 42.8 / 6 & $+15.7$ & --- (br diff) \\
Heavy tail, \texttt{Adm-Log} ($L_{\mathrm{mem}}{=}16$) & 540 & [.10,.90] & 129.4 / 0 & 54.1 / 0 & 42.8 / 6 & $+11.2$ & --- (br diff) \\
Heavy tail, \texttt{Adm-Log} ($L_{\mathrm{mem}}{=}8$) & 630 & [.02,.98] & 107.2 / 2 & 27.4 / 0 & 26.7 / 0 & $+0.7$ & --- (br diff) \\
Heavy tail, \texttt{Adm-Log} ($L_{\mathrm{mem}}{=}16$) & 630 & [.02,.98] & 107.2 / 2 & 22.5 / 0 & 26.7 / 0 & $-4.2$ & --- (br diff) \\
Heavy tail, \texttt{Adm-Log} ($L_{\mathrm{mem}}{=}8$) & 630 & [.10,.90] & 86.3 / 0 & 38.7 / 0 & 29.5 / 6 & $+9.2$ & --- (br diff) \\
Heavy tail, \texttt{Adm-Log} ($L_{\mathrm{mem}}{=}16$) & 630 & [.10,.90] & 86.3 / 0 & 38.7 / 0 & 29.5 / 6 & $+9.2$ & --- (br diff) \\
}

\newcommand{\TableAdaCrossArchRows}{%
\texttt{Qwen3-4B} GQA (Ada) & 29.2k vs.\ 139.6k & $C=8$ & 0.9\% / 74.8\% & 657.8 / 274.5 & $2.40\times$ ($2.53\times$) & 19.6 / 12.8\,s \\
\texttt{Qwen3-4B} GQA (Ada) & 29.2k vs.\ 139.6k & $C=16$ & 0.3\% / 72.4\% & 644.7 / 261.5 & $2.47\times$ ($2.49\times$) & 36.4 / 16.0\,s \\
\texttt{Qwen3-4B} GQA (Ada) & 29.2k vs.\ 139.6k & $C=32$ & 0.3\% / 0.3\% & 635.0 / 632.5 & $1.00\times$ ($1.01\times$) & 68.4 / 67.6\,s \\
\texttt{Qwen3.5-4B} Hybrid (Ada) & 106.1k vs.\ 434.5k & $C=8$ & 68.0\% / 68.0\% & 300.1 / 295.9 & $1.01\times$ ($1.01\times$) & 12.2 / 12.2\,s \\
\texttt{Qwen3.5-4B} Hybrid (Ada) & 106.1k vs.\ 434.5k & $C=16$ & 0.5\% / 68.0\% & 638.8 / 251.6 & $2.54\times$ ($2.57\times$) & 37.4 / 18.7\,s \\
\texttt{Qwen3.5-4B} Hybrid (Ada) & 106.1k vs.\ 434.5k & $C=32$ & 0.0\% / 68.0\% & 637.4 / 221.8 & $2.87\times$ ($2.86\times$) & 68.3 / 26.8\,s \\
}

\newcommand{\TableTwoGpuPhaseRows}{%
\texttt{Staggered\_Async} & 31,429.8\,J (15.0/16) & 155.9\,J & 609.5\,W & 130.6\,W & 616.5 (639.1)\,W & 64.5\% & 100.0\% & 67.6\% \\
\texttt{InPhase} ($0$\,s) & 2,357.8\,J (7.5/16) & 109.3\,J & 588.1\,W & 166.1\,W & 605.1 (654.8)\,W & 36.6\% & 100.0\% & 67.4\% \\
\textbf{\texttt{Offset-2.5s}} (nom.\ $180^\circ$) & 2,328.8\,J (8.0/16) & 108.7\,J & 537.9\,W & 118.1\,W & 572.0 (620.5)\,W & 14.8\% & 99.2\% & 67.6\% \\
}

\newcommand{\TablePoneARows}{%
JF25 unseen ($3101$--$3110$, $N{=}10$) & 540 & 5/5/6/5 & 5/5/6/6 & +74/+66/+67/+72 & 297.3/365.1/336.1/334.9 & $-29.0$ ($-22.7$; 8/0/2) & $+1.2$ ($-1.0$) & $+38.7$ / $+6.3$t \\
JF25 unseen ($3101$--$3110$, $N{=}10$) & 630 & 5/5/5/5 & 6/6/6/6 & +112/+104/+112/+111 & 204.1/260.6/233.4/233.5 & $-27.2$ ($-19.0$; 8/0/2) & $-0.1$ ($-0.4$) & $+29.3$ / $+4.9$t \\
\midrule
Dec25 OOT ($4101$--$4105$, $N{=}5$) & 540 & 0/0/0/0 & 2/2/1/0 & -95/-82/-74/-73 & 284.6/329.5/294.9/298.0 & $-34.5$ ($-23.6$; 5/0/0) & $-3.0$ ($+0.0$) & $+10.3$ / $+12.4$t \\
Dec25 OOT ($4101$--$4105$, $N{=}5$) & 630 & 0/0/0/0 & 2/2/1/0 & -55/-46/-43/-43 & 240.1/270.7/250.1/253.5 & $-20.6$ ($-4.5$; 4/0/1) & $-3.4$ ($+0.0$) & $+10.0$ / $+7.6$t \\
}

\newcommand{\TableTwoGpuNtenRows}{%
\texttt{InPhase-0s} ($0^\circ$) & 5.65 (6.9)\,ms & 591.3\,W & Reference & 169.7\,W & 39.3\% & 1,440.5\,J (2.3/4) & Reference & 99.00\% \\
\texttt{Offset-1.25s} (nom.\ $90^\circ$) & 0.90 (3.3)\,ms & 542.1\,W & $-49.2$ ([-67.0,-29.2]; 9/10) & 114.5\,W & 18.3\% & 1,166.7\,J (2.6/4) & $-273.8$ ([-440,-102]; 7/3) & 99.00\% \\
\texttt{Offset-2.5s} (nom.\ $180^\circ$) & 1.60 (5.3)\,ms & 530.5\,W & $-60.8$ ([-72.9,-48.5]; 10/10) & 97.5\,W & 13.0\% & 1,349.1\,J (2.5/4) & $-91.3$ ([-261,+87]; 7/3) & 99.00\% \\
\textbf{\texttt{Resync-2.5s}} (lockstep $180^\circ$) & 0.35 (1.2)\,ms & 523.9\,W & $-67.4$ ([-82.9,-51.7]; 10/10) & 99.1\,W & 10.9\% & 1,270.5\,J (2.1/4) & $-169.9$ ([-284,-36]; 8/2) & 97.75\% \\
}

\newcommand{\TableKvOosRows}{%
29.2k (unseen knee) & $C=6$ & $0.5$\,s & $1.06$ & 31.2\% / 42.2\% & 508.5 / 429.9$\pm$13.4\,J & 18.3\% \\
29.2k (unseen knee) & $C=5$ & $2.0$\,s & $0.88$ & 73.7\% / 74.8\% & 324.6 / 340.4$\pm$0.9\,J & 4.7\% \\
29.2k (unseen knee) & $C=6$ & $2.0$\,s & $1.06$ & 31.2\% / 37.1\% & 533.5 / 533.4$\pm$6.8\,J & 0.0\% \\
29.2k (unseen knee) & $C=7$ & $2.0$\,s & $1.24$ & 0.3\% / 9.6\% & 685.4 / 637.8$\pm$16.6\,J & 7.5\% \\
29.2k (unseen knee) & $C=6$ & $4.0$\,s & $1.06$ & 31.2\% / 29.5\% & 566.8 / 636.7$\pm$3.4\,J & 11.0\% \\
77.5k (unseen pool) & $C=8$ & $2.0$\,s & $0.53$ & 74.2\% / 74.8\% & 282.7 / 299.3$\pm$1.0\,J & 5.5\% \\
77.5k (unseen pool) & $C=12$ & $2.0$\,s & $0.80$ & 74.2\% / 70.4\% & 261.2 / 310.2$\pm$15.4\,J & 15.8\% \\
77.5k (unseen pool) & $C=16$ & $2.0$\,s & $1.06$ & 29.1\% / 6.1\% & 490.1 / 640.5$\pm$17.0\,J & 23.5\% \\
77.5k (unseen pool) & $C=20$ & $2.0$\,s & $1.33$ & 0.0\% / 28.2\% & 638.2 / 534.9$\pm$0.7\,J & 19.3\% \\
77.5k (unseen pool) & $C=24$ & $2.0$\,s & $1.60$ & 0.0\% / 18.9\% & 633.9 / 595.9$\pm$4.8\,J & 6.4\% \\
}

\newcommand{\TableVelevenActionRows}{%
H1: Lg, 2k, 0s + J50 & $0.11$ & 270.1\,J (1.00$\times$) & 0.0\,J & $+52.4$\,W & 25.1\,J (+-8\,W) & 100.0\% & 3/5 (465.7) & \textbf{PASS} \\
H1: Lg, 2k, 0s + Base & $0.11$ & 270.1\,J (1.00$\times$) & 0.0\,J & $+52.4$\,W & 25.1\,J (+-8\,W) & 100.0\% & 3/5 (510.4) & \textbf{FAIL} (C3b:SiteMWh) \\
H2: Lg, 2k, 2.5s + J50 & $0.11$ & 273.1\,J (1.01$\times$) & 0.0\,J & $+57.3$\,W & 32.0\,J (+-8\,W) & 100.0\% & 3/5 (465.7) & \textbf{PASS} \\
H2: Lg, 2k, 2.5s + Base & $0.11$ & 273.1\,J (1.01$\times$) & 0.0\,J & $+57.3$\,W & 32.0\,J (+-8\,W) & 100.0\% & 3/5 (510.4) & \textbf{FAIL} (C3b:SiteMWh) \\
H3: Sm, 2k, 2.5s + J50 & $0.55$ & 274.6\,J (1.02$\times$) & 0.0\,J & $+54.9$\,W & 47.1\,J (+-8\,W) & 100.0\% & 3/5 (465.7) & \textbf{PASS} \\
H3: Sm, 2k, 2.5s + Base & $0.55$ & 274.6\,J (1.02$\times$) & 0.0\,J & $+54.9$\,W & 47.1\,J (+-8\,W) & 100.0\% & 3/5 (510.4) & \textbf{FAIL} (C3b:SiteMWh) \\
H4: Lg, 5.8k, 2.5s + J50 & $0.30$ & 348.4\,J (1.00$\times$) & 1,834.3\,J & $+64.1$\,W & 83.4\,J (+23\,W) & 100.0\% & 3/5 (465.7) & \textbf{FAIL} (C2:15sWin) \\
H4: Lg, 5.8k, 2.5s + Base & $0.30$ & 348.4\,J (1.00$\times$) & 1,834.3\,J & $+64.1$\,W & 83.4\,J (+23\,W) & 100.0\% & 3/5 (510.4) & \textbf{FAIL} (C2:15sWin, C3b:SiteMWh) \\
H5: Lg, 2k, LowD + J50 & $0.11$ & 252.7\,J (0.94$\times$) & 0.0\,J & $+76.3$\,W & 536.7\,J (+275\,W) & 100.0\% & 3/5 (465.7) & \textbf{FAIL} (C3a:Recov/SLO) \\
H5: Lg, 2k, LowD + Base & $0.11$ & 252.7\,J (0.94$\times$) & 0.0\,J & $+76.3$\,W & 536.7\,J (+275\,W) & 100.0\% & 3/5 (510.4) & \textbf{FAIL} (C3a:Recov/SLO, C3b:SiteMWh) \\
H6: Sm, 5.8k, 2.5s + J50 & $1.41$ & 491.9\,J (1.41$\times$) & 8,946.9\,J & $-186.4$\,W & 1170.1\,J (+404\,W) & 67.2\% & 0/5 (740.5) & \textbf{FAIL} (C1:Eff, C2:15sWin, C3a:Recov/SLO, C3b:SiteMWh) \\
H6: Sm, 5.8k, 2.5s + Base & $1.41$ & 491.9\,J (1.41$\times$) & 8,946.9\,J & $-186.4$\,W & 1170.1\,J (+404\,W) & 67.2\% & 0/5 (740.5) & \textbf{FAIL} (C1:Eff, C2:15sWin, C3a:Recov/SLO, C3b:SiteMWh) \\
}

\newcommand{\TableVelevenThreeMapRows}{%
JF25 & Safe Sync ($1.00\times$) & All 3 Mappings (Identical) & 3/5 & 0.8 (0.0) & 249.7\,MW (1.00$\times$) & 320.0 & 0.0\,MWh (0.0\,sl) \\
JF25 & Safe Async ($1.10\times$) & Map 1a: Fixed-Thru (Unclip) & 2/5 & 1.6 (1.4) & 254.3\,MW (1.02$\times$) & 410.6 & 0.0\,MWh (0.0\,sl) \\
JF25 & Safe Async ($1.10\times$) & Map 1b: Pre-Surcharge AdmCap & 2/5 & 1.6 (1.4) & 254.3\,MW (1.02$\times$) & 410.6 & 0.0\,MWh (0.0\,sl) \\
JF25 & Safe Async ($1.10\times$) & Map 2: Fixed-Fleet (Hard 250\,MW) & 4/5 & 0.2 (0.0) & 250.0\,MW (1.00$\times$) & 410.6 & 0.5\,MWh (1.4\,sl) \\
JF25 & KV Cliff C=8 ($1.74\times$) & Map 1a: Fixed-Thru (Unclip) & 0/5 & 95.6 (66.4) & 348.5\,MW (1.39$\times$) & 392.0 & 0.0\,MWh (0.0\,sl) \\
JF25 & KV Cliff C=8 ($1.74\times$) & Map 1b: Pre-Surcharge AdmCap & 0/5 & 38.8 (32.0) & 323.8\,MW (1.29$\times$) & 748.4 & 0.0\,MWh (0.0\,sl) \\
JF25 & KV Cliff C=8 ($1.74\times$) & Map 2: Fixed-Fleet (Hard 250\,MW) & 0/5 & 4.2 (0.0) & 250.0\,MW (1.00$\times$) & 748.4 & 13.7\,MWh (36.0\,sl) \\
JF25 & KV Cliff C=16 ($2.15\times$) & Map 1a: Fixed-Thru (Unclip) & 0/5 & 199.8 (117.8) & 404.7\,MW (1.62$\times$) & 451.2 & 0.0\,MWh (0.0\,sl) \\
JF25 & KV Cliff C=16 ($2.15\times$) & Map 1b: Pre-Surcharge AdmCap & 0/5 & 85.8 (59.2) & 354.5\,MW (1.42$\times$) & 1,251.2 & 0.0\,MWh (0.0\,sl) \\
JF25 & KV Cliff C=16 ($2.15\times$) & Map 2: Fixed-Fleet (Hard 250\,MW) & 0/5 & 11.4 (0.0) & 250.0\,MW (1.00$\times$) & 1,251.2 & 22.0\,MWh (74.6\,sl) \\
\midrule
JF26 & Safe Sync ($1.00\times$) & All 3 Mappings (Identical) & 3/5 & 0.0 (0.0) & 248.2\,MW (0.99$\times$) & 510.4 & 0.0\,MWh (0.0\,sl) \\
JF26 & Safe Async ($1.10\times$) & Map 1a: Fixed-Thru (Unclip) & 0/5 & 1.4 (1.4) & 261.0\,MW (1.04$\times$) & 736.8 & 0.0\,MWh (0.0\,sl) \\
JF26 & Safe Async ($1.10\times$) & Map 1b: Pre-Surcharge AdmCap & 0/5 & 1.4 (1.4) & 261.0\,MW (1.04$\times$) & 736.8 & 0.0\,MWh (0.0\,sl) \\
JF26 & Safe Async ($1.10\times$) & Map 2: Fixed-Fleet (Hard 250\,MW) & 1/5 & 0.0 (0.0) & 250.0\,MW (1.00$\times$) & 736.8 & 0.8\,MWh (1.4\,sl) \\
JF26 & KV Cliff C=8 ($1.74\times$) & Map 1a: Fixed-Thru (Unclip) & 0/5 & 79.8 (57.8) & 352.1\,MW (1.41$\times$) & 603.0 & 0.0\,MWh (0.0\,sl) \\
JF26 & KV Cliff C=8 ($1.74\times$) & Map 1b: Pre-Surcharge AdmCap & 0/5 & 38.4 (31.8) & 293.6\,MW (1.18$\times$) & 926.8 & 0.0\,MWh (0.0\,sl) \\
JF26 & KV Cliff C=8 ($1.74\times$) & Map 2: Fixed-Fleet (Hard 250\,MW) & 0/5 & 3.0 (0.0) & 250.0\,MW (1.00$\times$) & 928.0 & 9.4\,MWh (36.6\,sl) \\
JF26 & KV Cliff C=16 ($2.15\times$) & Map 1a: Fixed-Thru (Unclip) & 0/5 & 170.6 (104.4) & 407.2\,MW (1.63$\times$) & 651.9 & 0.0\,MWh (0.0\,sl) \\
JF26 & KV Cliff C=16 ($2.15\times$) & Map 1b: Pre-Surcharge AdmCap & 0/5 & 77.2 (56.0) & 336.9\,MW (1.35$\times$) & 1,384.1 & 0.0\,MWh (0.0\,sl) \\
JF26 & KV Cliff C=16 ($2.15\times$) & Map 2: Fixed-Fleet (Hard 250\,MW) & 0/5 & 7.8 (0.0) & 250.0\,MW (1.00$\times$) & 1,384.4 & 17.7\,MWh (69.0\,sl) \\
}

\newcommand{\TableVelevenThirtyMinRows}{%
\texttt{Meter} & Causal ($k{=}0$) & 0/5 (\texttt{FFFFF}) & 2.6 / 0.0 & $+131$ & 160.6\,MWh \\
\texttt{Meter} & PCC+Surr Only ($30$\,m) & 3/5 (\texttt{TFTFT}) & 0.0 / 0.0 & $+31$ & 370.8\,MWh \\
\texttt{Meter} & Price Only ($30$\,m) & 0/5 (\texttt{FFFFF}) & 2.8 / 0.0 & $+59$ & 270.6\,MWh \\
\texttt{Meter} & Temp Only ($30$\,m) & 0/5 (\texttt{FFFFF}) & 2.6 / 0.0 & $+132$ & 152.0\,MWh \\
\texttt{Meter} & Joint Notice ($30$\,m) & 2/5 (\texttt{TTFFF}) & 0.0 / 0.0 & $-2$ & 479.5\,MWh \\
\texttt{Adm-Log} & Causal ($k{=}0$) & 0/5 (\texttt{FFFFF}) & 2.8 / 0.2 & $+142$ & 185.5\,MWh \\
\texttt{Adm-Log} & PCC+Surr Only ($30$\,m) & 3/5 (\texttt{TTTFF}) & 0.0 / 0.0 & $+59$ & 353.5\,MWh \\
\texttt{Adm-Log} & Price Only ($30$\,m) & 0/5 (\texttt{FFFFF}) & 2.6 / 0.0 & $+79$ & 335.7\,MWh \\
\texttt{Adm-Log} & Temp Only ($30$\,m) & 0/5 (\texttt{FFFFF}) & 2.8 / 0.2 & $+138$ & 189.4\,MWh \\
\texttt{Adm-Log} & Joint Notice ($30$\,m) & 3/5 (\texttt{TTTFF}) & 0.0 / 0.0 & $+22$ & 510.4\,MWh \\
}

\newcommand{\TableVtwelveUnifiedAuditRows}{%
Orig.\ 12 Example & \texttt{All-Approve} & 6 & 12/12 & 3/9/0/0 & 9/12 & 9/9 & 3/3 & 0 (0\,s) & 0.0 \\
Orig.\ 12 Example & \texttt{KV Screen Only} ($\rho{\le}1$) & 6 & 10/12 & 3/7/0/2 & 7/10 & 7/9 & 3/3 & 0 (0\,s) & 0.0 \\
Orig.\ 12 Example & \texttt{KV + Service/Rec} (No $15$\,s) & 6 & 4/12 & 3/1/0/8 & 1/4 & 1/9 & 3/3 & 752 (376\,s) & 89.3 \\
Orig.\ 12 Example & \texttt{Dev Probe Only} (No KV Pre-Scr.) & 6 & 3/12 & 3/0/0/9 & 0/3 & 0/9 & 3/3 & 902 (451\,s) & 121.2 \\
Orig.\ 12 Example & \textbf{\texttt{Full 3-Check Audit}} & 6 & 3/12 & 3/0/0/9 & 0/3 & 0/9 & 3/3 & 752 (376\,s) & 89.3 \\
Orig.\ 12 Example & \texttt{Eq.-Budget Rand.\ Probe} ($5/6$) & 6 & -- & mean of $\binom{6}{5}$ & 0.0\% & 0.0\% & 83.3\% & 752 (376\,s) & 101.0 \\
\midrule
Blind 6 Families & \texttt{All-Approve} & 6 & 6/6 & 3/3/0/0 & 3/6 & 3/3 & 3/3 & 0 (0\,s) & 0.0 \\
Blind 6 Families & \texttt{All-Reject} & 6 & 0/6 & 0/0/3/3 & NA & 0/3 & 0/3 & 0 (0\,s) & 0.0 \\
Blind 6 Families & \texttt{KV Screen Only} ($\rho{\le}1$) & 6 & 5/6 & 3/2/0/1 & 2/5 & 2/3 & 3/3 & 0 (0\,s) & 0.0 \\
Blind 6 Families & \texttt{500ms-P95} (\texttt{Offset-2.5s}) & 6 & 3/6 & 1/2/2/1 & 2/3 & 2/3 & 1/3 & 0 (0\,s) & 0.0 \\
Blind 6 Families & \texttt{Simple Emp.\ Rule} (2k+Lg) & 6 & 3/6 & 3/0/0/3 & 0/3 & 0/3 & 3/3 & 0 (0\,s) & 0.0 \\
Blind 6 Families & \texttt{Dev Probe Only} (No KV Pre-Scr.) & 6 & 3/6 & 3/0/0/3 & 0/3 & 0/3 & 3/3 & 1082 (541\,s) & 133.9 \\
Blind 6 Families & \textbf{\texttt{Full 3-Check Audit}} & 6 & 3/6 & 3/0/0/3 & 0/3 & 0/3 & 3/3 & 932 (466\,s) & 100.5 \\
Blind 6 Families & \texttt{Eq.-Budget Rand.\ Probe} ($5/6$) & 6 & -- & mean of $\binom{6}{5}$ & 0.0\% & 0.0\% & 83.3\% & 902 (451\,s) & 111.6 \\
}

\newcommand{\TableVtwelveBlindFamRows}{%
N1: Piecewise Duty (Lg, 2k) & $0.11$ (Screen-Neg) & 286.7\,J (1.00$\times$) & 0.0\,J & $+65.4$\,W & 0.0\,J (--) & 100.0\% & \textbf{PASS} (PASS @30s) \\
N2: H5 Staged Recov.\ (Lg, 2k) & $0.11$ (Screen-Neg) & 281.9\,J (0.98$\times$) & 0.0\,J & $+94.1$\,W & 241.9\,J (276.1\,J) & 100.0\% & \textbf{PASS} (FAIL @30s) \\
N3: Mixed Prefix (Lg, 50/50) & $0.30$ (Screen-Neg) & 349.3\,J (1.00$\times$) & 2,168.1\,J & $+37.0$\,W & 72.5\,J (--) & 100.0\% & \textbf{FAIL} (FAIL @30s) \\
N4: Mixed Prefix (Sm, 50/50) & $1.43$ (Screen-Pos) & 534.0\,J (1.53$\times$) & 11,040.9\,J & $-223.1$\,W & 2330.2\,J (--) & 37.5\% & \textbf{FAIL} (FAIL @30s) \\
N5: High-Duty Win.\ (Lg, 5.8k) & $0.30$ (Screen-Neg) & 395.1\,J (0.89$\times$) & 4,524.8\,J & $+18.6$\,W & 0.0\,J (--) & 100.0\% & \textbf{FAIL} (FAIL @30s) \\
N6: H5 Immed.\ Recov.\ (Lg, 2k) & $0.11$ (Screen-Neg) & 284.6\,J (0.99$\times$) & 0.0\,J & $+94.1$\,W & 242.0\,J (283.2\,J) & 100.0\% & \textbf{PASS} (FAIL @30s) \\
}

\newcommand{\TableVtwelveRzeroOneRows}{%
Default (Act.\ ramp on; unscored) & \texttt{Meter} & 0/5 & 2.6 & 0.2 & 0.0 & $+131$ \\
Default (Act.\ ramp on; unscored) & \texttt{Adm-Log} & 0/5 & 2.8 & 0.4 & 0.2 & $+142$ \\
Default (Act.\ ramp on; unscored) & \texttt{Live} & 0/5 & 2.8 & 0.2 & 0.0 & $+141$ \\
\midrule
Actuator Exempt (\texttt{CFG-R01}) & \texttt{Meter} & 4/5 & 0.0 & 0.2 & 0.0 & $+127$ \\
Actuator Exempt (\texttt{CFG-R01}) & \texttt{Adm-Log} & 1/5 & 0.2 & 0.4 & 0.2 & $+129$ \\
Actuator Exempt (\texttt{CFG-R01}) & \texttt{Live} & 3/5 & 0.2 & 0.2 & 0.0 & $+133$ \\
\midrule
Scoring-Aligned (Ramp scored) & \texttt{Meter} & 0/5 & 2.6 & 0.2 & 0.0 & $+131$ \\
Scoring-Aligned (Ramp scored) & \texttt{Adm-Log} & 0/5 & 2.8 & 0.4 & 0.2 & $+142$ \\
Scoring-Aligned (Ramp scored) & \texttt{Live} & 0/5 & 2.8 & 0.2 & 0.0 & $+141$ \\
}

\title[Hardware Cliffs and State Exposure in Grid-Aware Agentic Serving]{Hardware Cliffs and the Limits of State Exposure: Serving Multi-Turn LLM Agents under Connect-and-Manage Power Envelopes}

\author{Jiaheng Huang}
\affiliation{%
  \institution{NVIDIA}
  \city{Shenzhen}
  \country{China}
}
\email{kilianh@nvidia.com}

\author{Dingfeng Wang}
\affiliation{%
  \institution{NVIDIA}
  \city{Shenzhen}
  \country{China}
}
\email{dwang@nvidia.com}

\author{Huck Boon Soon}
\affiliation{%
  \institution{NVIDIA}
  \city{Shenzhen}
  \country{China}
}
\email{hsoon@nvidia.com}

\renewcommand{\shortauthors}{J. Huang, D. Wang, and H. B. Soon}

\begin{document}

\begin{abstract}
Can a multi-turn LLM service deliver a promised power reduction without shifting demand into recovery or sacrificing completed work? We audit power-control actions against four contract terms: the metering boundary, compliance window, recovery budget, and service obligation.

GPU measurements reveal two limits of peak power as a proxy for flexibility. Restricting the key--value cache increased energy per completed agent by a factor of $2.40$--$2.87$ on RTX~6000 Ada and $2.15$ on H800~NVL. The Ada runs recorded no scheduler preemptions. Cache hit rates dropped at different occupancy levels across models.

Staggering two GPUs by half a cycle reduced the $95$th percentile of $500$\,ms power by $60.8$\,W on average across ten paired workloads. Yet energy above the cap in $15$\,s windows rose in three. A separate throttling action met the event cap but produced a $536.7$\,J recovery rebound against a $250$\,J budget.

In a separate $250$\,MW site simulation, one policy met an admission target by accepting $24$ more synthetic workflow cohorts while rejecting an additional $120.12$\,MWh of lifetime demand.

Across six blind hardware tests, the audit identified all three deliverable actions without false approvals and saved $150$\,GPU-seconds relative to exhaustive probing. A simple rule matched these decisions without probing. Extending the recovery window from $15$ to $30$\,s at the same $250$\,J budget invalidated two approvals. These results show how contract terms change decisions, not how reliably the audit generalizes to production.
\end{abstract}


\maketitle
\pagestyle{plain}

\section{Introduction}
\label{sec:intro}

Consider a concrete pre-deployment decision on two dedicated RTX~6000 Ada GPUs serving multi-turn LLM agents: aggressive burst throttling (\texttt{H5}, \S\ref{sec:e2e_gate}) sustains a $76.3$\,W reduction below an unthrottled baseline over a $60$\,s curtailment event, incurs $0.0$\,J of $15$\,s cap excess ($0/4$ breaches), and completes $100\%$ of requests within a $16$\,s deadline---yet immediately after cap release, queued bursts trigger a $536.7$\,J ($+275.1$\,W peak) recovery rebound against a $250$\,J recovery scenario budget. Should an operator approve this action? Relying solely on event-window power compliance says yes; evaluating recovery and service tail says no.

This paper is a measurement and audit methodology study answering \emph{how to verify whether a power-shaping commitment in stateful LLM serving actually delivers}, rather than optimizing one electrical metric while shifting cost into cache recomputation, post-event rebound, or hidden service loss. Hyperscale AI data centers (AIDCs) deploy on $1$--$2$-year cycles ahead of $5$--$10$-year transmission upgrades~\cite{lu2026_nree_structural}, prompting grid operators such as PJM to propose connect-and-manage curtailment~\cite{pjm2026_large_loads} modeled via point-of-common-coupling (PCC) envelopes $[\underline{P}_{\text{PCC}}(t), \overline{P}_{\text{PCC}}(t)]$ and a modeled ramp cap $R_{\text{ramp}}$~\cite{lu2026_aidc_connect_manage} (treating the $150$\,MW/$15$\,min ramp limit as a modeling assumption rather than an enacted tariff). Multi-turn, tool-using LLM agents~\cite{li2023_bird,yao2023_react,zhao2026_ijepes_dispatch} violate smooth batch-training assumptions~\cite[Eqs.~2--5]{lu2026_aidc_connect_manage}: during external tool waits, compute is idle yet multi-kilotoken key--value (KV) prefixes in HBM remain necessary to avoid costly recomputation upon resumption~\cite{kwon2023_vllm}. Throughout, \emph{state exposure} denotes reporting workload metadata (elapsed ages, declared workflow tiers, and power) to a site controller, never uploading KV tensors.

\begin{figure*}[t]
\centering
\includegraphics[width=0.95\textwidth]{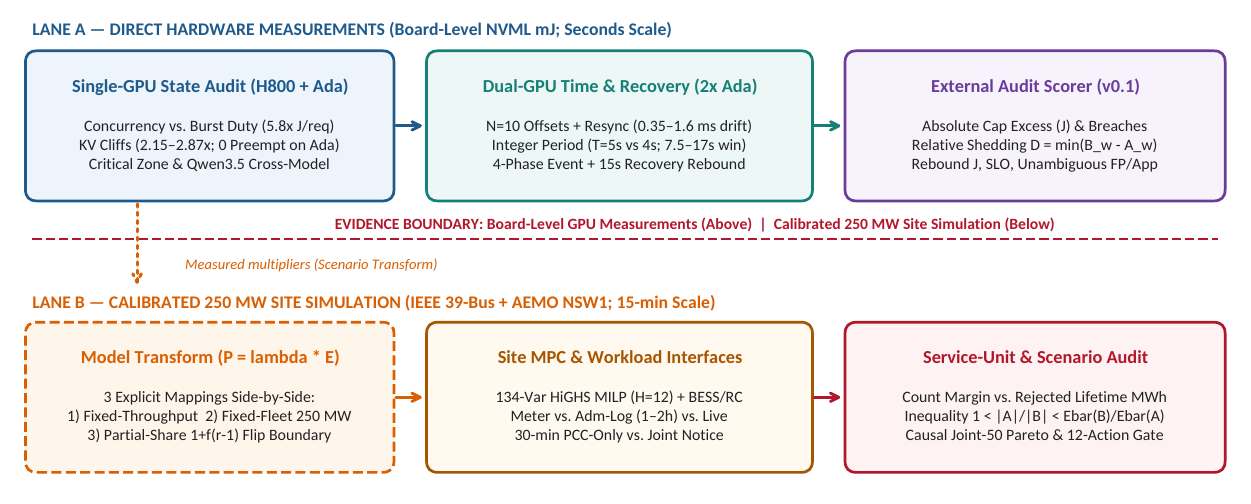}
\caption{Two-lane measurement and audit architecture separating direct board-level GPU measurements (Lane~A, NVML mJ, seconds scale, including both single-GPU H800/Ada and dual-GPU Ada testbeds) from calibrated $250$\,MW IEEE~39-bus site simulation (Lane~B, $15$\,min scale). The dotted link marks an explicit model transform ($P{=}\lambda E$ under three side-by-side mappings, \S\ref{sec:grid_eval}), never a claim of physical rack-scale measurement.}
\Description{Two-lane architectural diagram separating board-level NVML GPU measurements (single-GPU H800/Ada, dual-GPU Ada, and external audit scorer v0.1) in Lane A from calibrated 250 MW IEEE 39-bus site simulation (three P=lambda*E mappings, site MPC, and service-unit audit) in Lane B across a dashed evidence boundary.}
\label{fig:arch}
\end{figure*}

Our primary contribution is an auditable framework for testing power-flexibility commitments under a declared metering boundary, compliance window, recovery horizon, and service obligation (Table~\ref{tab:audit_contract}). Three independently reproducible counterexamples motivate why all three audit axes are necessary---Check~1 (\textbf{state}: unit-service efficiency and model-specific KV capacity screening), Check~2 (\textbf{time \& recovery}: compliance-window excess, integer-period cancellation, and post-event recovery rebound), and Check~3 (\textbf{service unit}: deadlines, cohort counts, and full-lifetime rejected demand; Table~\ref{tab:metric_pairs})---with our $250$\,MW site MPC serving strictly as the testbed for service-unit accounting and scenario mapping across an explicit evidence boundary (Figure~\ref{fig:arch}).

\begin{table*}[t]
\centering
\caption{Audit information-timing contract separating pre-decision features, pre-deployment probe measurements, and implementation-agnostic external scoring on unseen traces (\S\ref{sec:e2e_gate}, \texttt{audit\_benchmark\_v0.1}). Internal KV metrics (hit\%, $\rho_{\text{KV}}$) serve strictly as pre-decision features or mechanism diagnostics, never as eligibility requirements for external pass/fail.}
\label{tab:audit_contract}
\footnotesize
\resizebox{\textwidth}{!}{%
\begin{tabular}{@{}llll@{}}
\toprule
\textbf{Audit Axis} & \textbf{Pre-Decision / Dev-Probe Inputs} & \textbf{Independent External Scoring (Unseen Traces)} & \textbf{Required Isolation Controls} \\
\midrule
State (Cost/Eff.) & $K_{\text{avail}}$, $C_{\text{gpu}}$, prefix distribution ($\rho_{\text{KV}}$) & Matched-work J/completed agent, completion rate (hit\% = diagnostic) & Matched-mean mixed prefixes, stochastic waits, critical zone \\
Time \& Recovery & Dev-probe ($D01$, timed/metered) power trace, $C_w$ & Held-out $15$\,s excess J, $D{=}\min_w(B_w{-}A_w)$, $15$\,s recovery rebound J & Safe KV with varied duty, phase, non-divisor $T{=}4$\,s, non-int.\ win. \\
Service Unit & Declared tier, admission log, causal objective & Hardware interactive SLO, site task margin, tiered rejected MWh & Fixed physical load; vary arrival order, deep share, objective \\
\bottomrule
\end{tabular}}
\end{table*}

This paper makes four contributions:
\begin{itemize}[leftmargin=1.25em,itemsep=2pt,topsep=2pt]
    \item \textbf{KV-cliff boundary, critical-zone stress, and cross-model audit (\S\ref{sec:hw_char}):} We separate concurrency caps from duty pacing ($5.8\times$ J/req), replicate zero-preemption cliffs on dedicated Ada across pure-GQA and hybrid models ($2.40$--$2.87\times$), show that a low-cost $\rho_{\text{KV}}{\le}1$ boundary rivals a four-parameter physical model on held-out points, uncover a real false-safe onset at $\rho_{\text{KV}}{=}0.94$ under critical-zone stress, and evaluate hybrid \texttt{Qwen3.5-4B} under both zero-refit and calibrated columns.
    \item \textbf{Integer-period invariance and multi-window timing audit (\S\ref{sec:hil}):} We prove why periodic half-cycle offsets cancel over integer-multiple compliance windows ($15\,\text{s}{=}3{\times}5\,\text{s}$), pair offline circular-shift geometric baselines against measured dual-GPU residuals across $7.5$--$17$\,s windows, and verify across $N{=}10$ manifests ($T{=}5$\,s) and $3$ non-divisor manifests ($T{=}4$\,s) that $500$\,ms P95 cuts do not guarantee $15$\,s compliance.
    \item \textbf{Three-mapping site bridge, $30$\,min notice decomposition, and service reversal condition (\S\ref{sec:gasc}--\S\ref{sec:grid_eval}):} We compare Fixed-Throughput, Fixed-Fleet Hard-$250$\,MW (queue-stretching), and Partial-Share ($1{+}f(r{-}1)$) mappings via $P{=}\lambda E$ with a 2D flip boundary; audit $30$\,min PCC-only vs.\ joint notice directly; and derive the exact reversal inequality $1 < |A|/|B| < \bar{E}(B)/\bar{E}(A)$ separating counterexample existence ($2/5$) from synthetic frequency ($0/45$).
    \item \textbf{Open offline audit protocol (\texttt{v0.1}) and $12$-action isolated evaluation (\S\ref{sec:e2e_gate}):} We release a zero-GPU scorer verifying absolute caps, relative guaranteed shedding $D$, four-phase recovery rebound, and malformed-input checks, and evaluate $12$ isolated actions (dev probe $\to$ unseen test) with unambiguous denominators, demonstrating each check's unique catch and honest overlap.
\end{itemize}

\begin{table*}[t]
\centering
\caption{Three mismatch modes unifying our server and site studies: each power-control action pairs its target metric with the hidden cost it can conceal and the empirical finding that changes operator action.}
\label{tab:metric_pairs}
\footnotesize
\resizebox{\textwidth}{!}{%
\begin{tabular}{@{}llllll@{}}
\toprule
\textbf{Mismatch Mode} & \textbf{Control Decision} & \textbf{Target Metric} & \textbf{Hidden Cost / Companion} & \textbf{Cannot Infer} & \textbf{Finding That Changes Action} \\
\midrule
State & Cap concurrency & Board W & J/req, throughput & Lower $C_{\text{gpu}}$ saves energy & Flat W + $5.8\times$ J/req $\to$ use burst duty \\
State & Shrink KV pool & HBM headroom & Prefix hit\%, J/agent & $0$ preemptions $=$ no cliff & $\rho_{\text{KV}}{>}1$ triggers $2.15$--$2.87\times$ cliff $\to$ cap $C{\le}C^*$ \\
Timescale & Intra-GPU gate & Feas.\ excess J & Full J/turn, all-offer SLO & Excess cut $=$ total savings & Sub-idle misses $\to$ add external buffer/floor \\
Timescale & 2-GPU offset/resync & $500$\,ms P95 W & $15$\,s excess J, breaches, SLO & Short-win.\ gain $=$ slot pass & $15$\,s CI spans $0$ / SLO dip $\to$ do not rely for slot cap \\
Service unit & Admission log / obj. & Task margin & Rejected MWh \& tier mix & More tasks $=$ less demand lost & $+24$t with $+120.1$\,MWh $\to$ use causal joint objective \\
Service unit & Joint advance notice & Scored breaches & Joint PASS \& min margin & Longer notice $=$ more reliable & $0$ br + FAIL margin $\to$ revisit horizon/floor coupling \\
\bottomrule
\end{tabular}}
\end{table*}

\section{Related Work}
\label{sec:related}

\paragraph{Site-Level Energy Control.}
Prior studies address geographical load balancing~\cite{lin2012_datacenter_dr}, single-site temporal demand shifting~\cite{wierman2014_dr_datacenter,radovanovic2022_carbon_aware}, and storage-assisted power cost control~\cite{urgaonkar2011_storage_dc}. Recent energy--computation alignment work~\cite{lu2026_nree_structural} extends storage dispatch to transmission-constrained AIDCs. Lu et al.~\cite{lu2026_aidc_connect_manage} formulate battery-assisted operation under PJM-style connect-and-manage curtailment~\cite{pjm2026_large_loads} for checkpointed batch AI training. We inherit their PCC power balance, RC thermal and DOE/ASHRAE~90.1 chiller EIR model~\cite{doe2012_ashrae901}, binary-mode BESS physics, and exogenous PCC/ramp interface (equation-level mapping in Appendix~\ref{app:milp}). We replace smooth training checkpoints, daily SoC resets, and illustrative line sensitivities with multi-month discrete-event agentic inference, native-\texttt{case39()} tap-aware DC-OPF~\cite{thurner2018_pandapower}, and controlled workload-reporting and advance-notice diagnostics.

\paragraph{Inference Power Control.}
Single-turn LLM power managers such as \textsc{POLCA}~\cite{patel2024_polca} and \textsc{DynamoLLM}~\cite{stojkovic2025_dynamollm} regulate cluster power, hardware frequency, and model selection, while \textsc{Hugging Carbon}~\cite{wang2026_hugging_carbon} estimates training carbon emissions. \textsc{KAIROS}~\cite{kairos2026_agent_serving} uses local agent context to coordinate GPU frequency, concurrency, and placement without modeling transmission PCC envelopes or on-site BESS dispatch. For conventional stateless servers, \textsc{PowerNap}~\cite{meisner2009_powernap} demonstrated active/idle coalescing. Because our hosts operate without root DVFS privileges, we do not execute or claim to outperform frequency-scaling controllers such as \textsc{KAIROS} or \textsc{DynamoLLM}; instead, we measure unprivileged software burst gating, multi-turn prefix preservation, and cross-replica phase offsets across $500$\,ms and $15$\,s windows.

\paragraph{Multi-Turn Context Reuse.}
PagedAttention and RadixAttention~\cite{kwon2023_vllm,zheng2024_sglang} make multi-turn KV prefix reuse practical in serving engines. We build directly on \texttt{vLLM} automatic prefix caching to quantify how HBM KV capacity shifts the concurrency bracket at which prefix reuse collapses under tool waits, and how software power-control policies interact with resident prefixes. Table~\ref{tab:related_cmp} summarizes how our server-to-site verification scope compares with the closest prior works.

\begin{table*}[t]
\centering
\caption{Scope comparison against closely related power-management and connect-and-manage studies. Entries denote whether each work evaluates the listed capability directly (\cmark{} = evaluated; $\circ$ = partial or modeled; -- = outside scope).}
\label{tab:related_cmp}
\footnotesize
\resizebox{\textwidth}{!}{%
\begin{tabular}{@{}lccccc@{}}
\toprule
\textbf{Study} & \textbf{Multi-Turn KV State} & \textbf{OOS KV-Cliff Pred.} & \textbf{Short vs.\ Contract Window} & \textbf{Count vs.\ Demand Audit} & \textbf{HW + Site Gate} \\
\midrule
Lu et al.~\cite{lu2026_aidc_connect_manage} & -- (batch training) & -- & -- ($15$\,min only) & -- & $\circ$ (site MPC only) \\
\textsc{KAIROS}~\cite{kairos2026_agent_serving} & \cmark{} (local DVFS) & -- & -- & -- & -- (server only) \\
\textsc{DynamoLLM}~\cite{stojkovic2025_dynamollm} & -- (single-turn) & -- & -- & -- & -- (cluster DVFS) \\
\textsc{POLCA}~\cite{patel2024_polca} & -- (single-turn) & -- & $\circ$ (power capping) & -- & -- (server/rack) \\
\textsc{PowerNap}~\cite{meisner2009_powernap} & -- (stateless) & -- & \cmark{} (active/idle) & -- & -- (server only) \\
\textbf{This work} & \cmark{} (\S\ref{sec:hw_char}) & \cmark{} (\S\ref{sec:hw_char}, Eq.~\ref{eq:kv_pred}) & \cmark{} (\S\ref{sec:hil}: $500$\,ms vs.\ $15$\,s) & \cmark{} (\S\ref{sec:grid_eval}: Figs.~\ref{fig:task_tradeoff}--\ref{fig:causal_pareto}) & \cmark{} (\S\ref{sec:e2e_gate}: $3$-Check Gate) \\
\bottomrule
\end{tabular}}
\end{table*}

\section{Hardware Characterization of Stateful Agentic Serving}
\label{sec:hw_char}

\subsection{Platforms, Measurement Boundaries, and Quiescence}
We measure board-level GPU energy on two distinct hardware environments: (i)~a shared-host \textbf{NVIDIA H800~NVL} ($94$\,GiB HBM3, default/min hardware TDP $310$\,W/$200$\,W; quiescent co-tenant occupying $34$--$44$\,GiB HBM) running \texttt{vllm-nightly} (\texttt{v0.16.1rc1}) with CUDA graphs, \texttt{torch.compile}, automatic prefix caching, and chunked prefill (\texttt{bfloat16} \texttt{Qwen3-4B-Instruct-2507}, \texttt{max\_model\_len=8192}, \texttt{max\_num\_seqs=64}); and (ii)~a separate server with \textbf{two dedicated, zero-co-tenant NVIDIA RTX~6000 Ada GPUs} ($48$\,GiB each, $300$\,W TDP, $\sim 21$--$31$\,W idle) running \texttt{vLLM 0.28.0} on \texttt{Qwen3-4B-Instruct-2507} and hybrid Gated-DeltaNet \texttt{Qwen3.5-4B} (\texttt{--language-model-only}).

Because \texttt{nvmlDeviceGetPowerUsage} returns a $1$\,s averaged reading on Hopper GPUs~\cite{nvidia_nvml_docs}, every board energy value is differenced from the hardware cumulative millijoule counter \texttt{nvmlDeviceGetTotalEnergyConsumption}: $\Delta E = (E_1{-}E_0)/1000$\,J and average board power $\bar{P} = \Delta E/\Delta t$\,W. Dynamic energy subtracts each run's pre-run idle baseline, $\Delta E_{\text{dyn}} = \Delta E - P_{\text{base}}\Delta t$. Every suite executes an unscored warmup, uses unique per-run/per-block nonces to isolate cross-run prefix caching, includes complete trailing sleep frames in duty-cycle sweeps and metered drain phases in \S\ref{sec:hil}, and passes pre- and post-run quiescence gates (mean SM utilization $\le 5\%$, peak $\le 20\%$, board power $\le 138$\,W on shared H800 and $\le 55$\,W on dedicated Ada): all H800 runs ($18/18$ KT-1A, $24/24$ KT-1B, $12/12$ BIRD-120, $10/10$ closed-loop HIL, $6/6$ frozen-command HIL) and all Ada runs ($18/18$ KT-1A, $32/32$ KT-1B, $6/6$ 2-GPU runs) passed. Host static-power additions below are modeled sensitivity checks, not wall-plug measurements.

\subsection{Matched-Work Concurrency Caps vs.\ Duty-Cycle Pacing}
\begin{figure*}[t]
\centering
\includegraphics[width=0.92\textwidth]{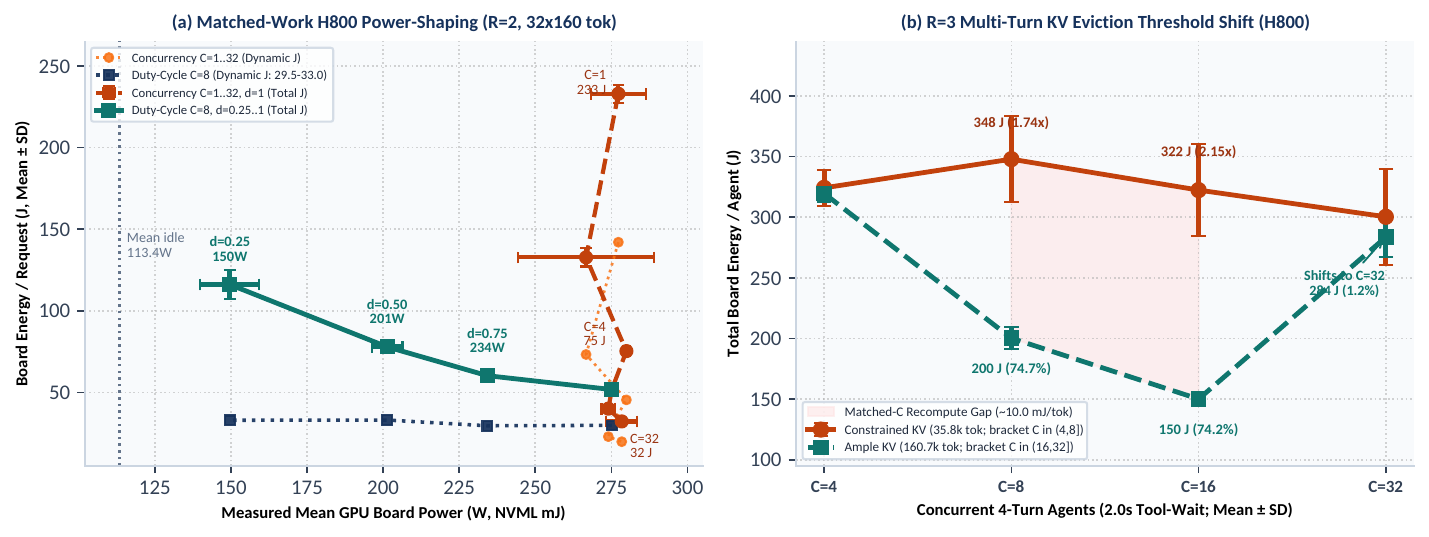}
\caption{NVIDIA H800~NVL measurements (\texttt{Qwen3-4B}, \texttt{vLLM}, NVML mJ counter). \textbf{(a)}~Matched-work sweep ($R{=}2$, $18$ runs, $32{\times}160$ output tokens, complete duty frames, mean $\pm$ SD): lowering concurrency pins board power at $267$--$280$\,W while inflating total ($\ValKtOneATotRatio\times$) and dynamic ($\ValKtOneADynRatio\times$) J/req; $C_{\text{gpu}}{=}8$ duty pacing sweeps $\ValKtOneAPowerSpan$\,W at approximately stable dynamic energy ($29.5$--$33.0$\,J/req). \textbf{(b)}~Multi-turn KV threshold sweep ($R{=}3$, $24$ runs, $742{,}320$ logical prompt tokens/run, mean $\pm$ SD): growing HBM KV capacity from $35.8\text{k}$ to $160.7\text{k}$ tokens moves the observed eviction bracket from $(4,8]$ to $(16,32]$, yielding matched-concurrency total-energy ratios of $\ValRatioCeightTot\times$ ($C_{\text{gpu}}{=}8$) and $\ValRatioCsixteenTot\times$ ($C_{\text{gpu}}{=}16$).}
\Description{Two-panel H800 NVL hardware characterization figure showing matched-work concurrency sweep vs duty-cycle burst pacing with both total and dynamic energy in panel (a), and constrained vs ample HBM KV-cache multi-turn energy cliff across concurrency 4 to 32 in panel (b).}
\label{fig:hw_power_kv}
\end{figure*}

Figure~\ref{fig:hw_power_kv}(a) compares zero-restart concurrency caps ($C_{\text{gpu}} \in \{1,2,4,8,16,32\}$, $d{=}1$) with synchronized burst duty-cycle pacing ($d \in \{0.25, 0.50, 0.75\}$ at $C_{\text{gpu}}{=}8$) on H800~NVL ($2$ randomized blocks, $18$ runs, \texttt{--gpu-memory-utilization 0.30}; per-run idle baselines $96.4$--$125.9$\,W, mean $\ValKtOneAIdleW$\,W). Every run executes $32$ unique-nonce grid-SQL requests with identical prompt templates ($59{,}328$--$59{,}360$ prompt tokens/run, cold prefix hit rate $1.7\%$--$2.5\%$) and \texttt{ignore\_eos=True, max\_tokens=160} (exact $5{,}120$ output tokens/run). Duty-cycle runs execute $4$ frames of $8$ requests with trailing sleep $t_{\text{burst}}(1{-}d)/d$ after all four bursts so realized duty equals target $d$.

Lowering $C_{\text{gpu}}$ from $16$ to $1$ provides no power-shaping authority: board power remains at $266.7$--$279.9$\,W ($\ValKtOneACsixteenW{\to}\ValKtOneAConeW$\,W) while throughput ($32/\Delta t$) drops $\ValKtOneAThrRatio\times$ ($6.86{\to}1.19$\,req/s), inflating per-request total board energy $\ValKtOneATotRatio\times$ ($40.0{\to}232.9$\,J/req) and dynamic energy $\ValKtOneADynRatio\times$ ($22.9{\to}142.0$\,J/req). Alternating $C_{\text{gpu}}{=}8$ bursts with true idle gaps sweeps board power across $\ValKtOneAPowerSpan$\,W: $\ValKtOneACeightW$\,W ($d{=}1.00$, $51.7$\,J/req total, $29.8$\,J/req dynamic), $\ValKtOneADsevW$\,W ($d{=}0.75$, $60.2$\,J/req), $\ValKtOneADfivW$\,W ($d{=}0.50$, $77.9$\,J/req), and $\ValKtOneADtwoW$\,W ($d{=}0.25$, $116.1$\,J/req, $42.4$\,W above its $107.2$\,W baseline). Dynamic energy remains approximately stable ($29.5$--$33.0$\,J/req), while total energy rises primarily from the idle-floor tax $P_{\text{base}} t_{\text{idle}}$. Replicating this sweep on one dedicated RTX~6000 Ada ($R{=}2$, $\sim 31$\,W idle) reproduces the same dichotomy: $C_{\text{gpu}}{:}16{\to}1$ keeps power at $289.6$--$294.4$\,W and inflates total board energy $5.92\times$ ($90.1{\to}533.4$\,J/req), whereas $C_{\text{gpu}}{=}8$ duty pacing sweeps $169.8$\,W ($293.5{\to}123.7$\,W).

\subsection{Multi-Turn KV Eviction Thresholds Across GPUs and Models}
To locate where multi-turn prefix reuse collapses under tool waits, we run $3$ randomized blocks on H800~NVL ($24$ runs, $C_{\text{gpu}} \in \{4,8,16,32\}$, $N{=}32$ four-turn agents, $2.0$\,s tool wait, exact $742{,}320$ logical prompt tokens and $2{,}776$ output tokens/run; Table~\ref{tab:kt1b_kv}, Figure~\ref{fig:hw_power_kv}(b)). Each agent accumulates $23{,}197.5$ logical prompt tokens across four turns (a representative per-turn prefix-length proxy of $23{,}197.5/4 \approx 5.8\text{k}$ tokens, distinct from time-weighted HBM occupancy). Expanding HBM KV capacity from \textbf{Constrained KV} ($35{,}808$ tokens; capacity estimate $6.2$, observed discrete bracket $(4,8]$) to \textbf{Ample KV} ($160{,}704$ tokens; estimate $27.7$, observed bracket $(16,32]$) shifts the energy cliff upward.

\begin{table*}[t]
\centering
\caption{Replicated H800~NVL multi-turn KV threshold sweep ($R{=}3$, $24$ runs, $23{,}197.5$ cumulative logical prompt tokens/agent, representative per-turn proxy $\approx 5.8\text{k}$ tokens, $2.0$\,s tool wait). \texttt{Hit\% (Hits/Qry)} and \texttt{Unc./Ag} $=(\texttt{prompt\_tokens}-\texttt{prefix\_hits})/32$ are per-agent means; \texttt{Preempt/Run} is mean vLLM preemptions per $32$-agent run (Ample records $0.0$ for $C_{\text{gpu}}{\le}16$).}
\label{tab:kt1b_kv}
\footnotesize
\resizebox{\textwidth}{!}{%
\begin{tabular}{@{}lrrrr|rrr|rr@{}}
\toprule
& \multicolumn{4}{c|}{\textbf{Constrained KV ($35{,}808$ tok; obs.\ $(4,8]$)}} & \multicolumn{3}{c|}{\textbf{Ample KV ($160{,}704$ tok; obs.\ $(16,32]$)}} & \textbf{Matched-$C_{\text{gpu}}$} & \textbf{$\Delta E/\Delta\text{Unc.}$} \\
\cmidrule(lr){2-5} \cmidrule(lr){6-8}
\textbf{Conc.} & \textbf{Hit\% (Hits/Qry)} & \textbf{Unc./Ag} & \textbf{Preempt/Run} & \textbf{Total$\pm$SD (Dyn) J} & \textbf{Hit\% (Hits/Qry)} & \textbf{Unc./Ag} & \textbf{Total$\pm$SD (Dyn) J} & \textbf{Tot (Dyn)} & \textbf{(mJ/tok)} \\
\midrule
\TableKToneBRows
\bottomrule
\end{tabular}}
\end{table*}

At $C_{\text{gpu}}{=}4$, both pools stay below capacity ($72.0\%$ vs.\ $74.7\%$ hits, $0.0$ preemptions/run, $1.01\times$ energy). At $C_{\text{gpu}}{=}8$ and $16$, Constrained KV overflows: hit rates drop to $4.3\%$ and $0.0\%$ while prefix-cache lookups surge to $62{,}589$ and $95{,}499$/agent---exceeding the $23{,}198$ logical prompt tokens because chunked prefill and preemptions ($2.0$ and $6.7$/run) repeatedly re-query evicted blocks---leaving $20{,}489$ and $23{,}198$ uncached prompt tokens/agent. Ample KV holds $74.7\%$ and $74.2\%$ hits ($0.0$ preemptions, $150.1 \pm 5.6$\,J vs.\ $322.4 \pm 37.8$\,J and $22.8$\,s vs.\ $43.6$\,s offer P95 at $C_{\text{gpu}}{=}16$). Constrained KV consumes $\ValRatioCeightTot\times$ as much total board energy at $C_{\text{gpu}}{=}8$ and $\ValRatioCsixteenTot\times$ at $C_{\text{gpu}}{=}16$, yielding an empirical contrast of $\ValMjEight$--$\ValMjSixteen$\,mJ per extra uncached token in this matched configuration (not a universal hardware constant). At $C_{\text{gpu}}{=}32$, Ample KV crosses its own ceiling ($74.2\%{\to}1.2\%$ hits, $+89.0\%$ energy); the energy ratio returns to $1.06\times$ because both pools lose prefix reuse, not because the smaller pool regains efficiency. Under modeled host static overheads of $+150$\,W or $+300$\,W per GPU (not wall-plug measurements), the $C_{\text{gpu}}{=}16$ ratio remains $2.05\times$ and $2.01\times$ because Constrained KV also stretches wall time ($1.36$ vs.\ $0.71$\,s/agent).

Replicating this sweep on one dedicated RTX~6000 Ada ($R{=}2$, $32$ runs, $0$ preemptions across all runs; Appendix~\ref{app:ada}, Table~\ref{tab:app_ada}) confirms the cliff on both pure-GQA and hybrid models: \texttt{Qwen3-4B} ($29.2\text{k}$ vs.\ $139.6\text{k}$ KV tokens) exhibits $2.40\times$ ($C_{\text{gpu}}{=}8$) and $2.47\times$ ($C_{\text{gpu}}{=}16$) cliffs converging to $1.00\times$ at $C_{\text{gpu}}{=}32$, while hybrid Gated-DeltaNet \texttt{Qwen3.5-4B} (which failed \texttt{flashinfer} compilation on H800 \texttt{vllm-nightly} but runs cleanly on Ada \texttt{vLLM 0.28.0}) exhibits $2.54\times$ ($C_{\text{gpu}}{=}16$) and $2.87\times$ ($C_{\text{gpu}}{=}32$) cliffs between $106.1\text{k}$ and $434.5\text{k}$ tokens with $0$ preemptions (different pool sizes preclude pure-architecture attribution, and zero preemptions does not imply zero cache evictions).

\begin{figure*}[t]
\centering
\includegraphics[width=0.94\textwidth]{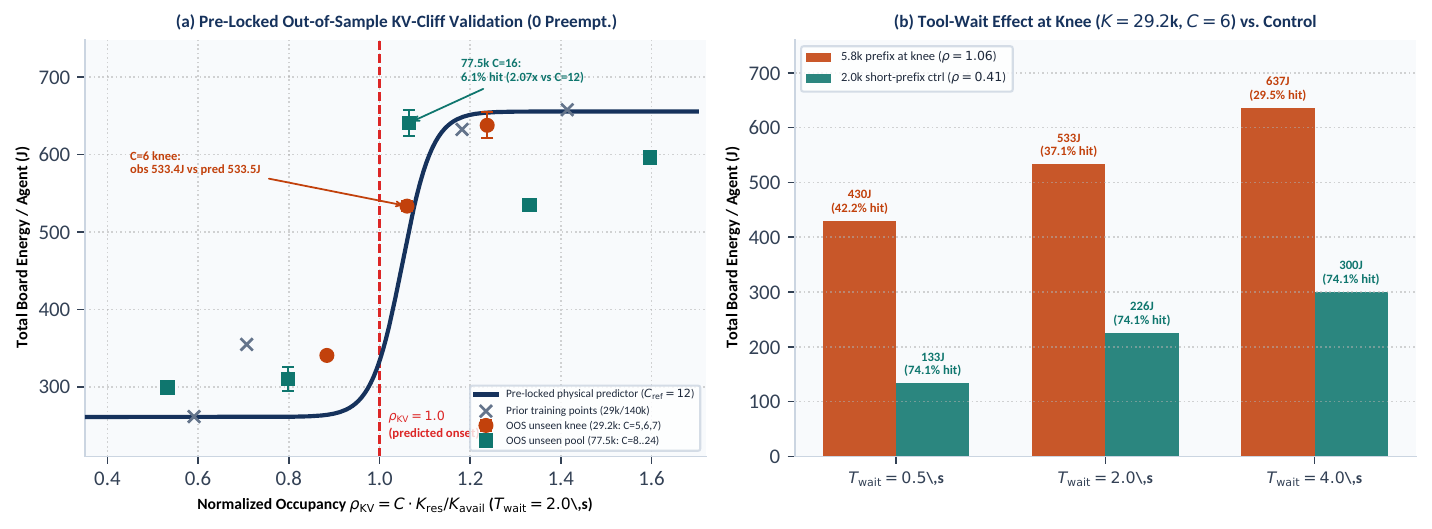}
\caption{Pre-locked out-of-sample validation of the physical KV-cliff predictor (Eq.~\eqref{eq:kv_pred}) on dedicated RTX~6000 Ada ($R{=}2$, $0$ preemptions; full breakdown in Table~\ref{tab:app_kv_oos}). \textbf{(a)}~Predicted curve vs.\ unseen knee ($29.2\text{k}$: $C{=}5,6,7$) and unseen intermediate pool ($77.5\text{k}$: $C{=}8..24$, $11.2\%$ all-$10$ MAPE / $10.3\%$ at $T_{\text{wait}}{=}2.0$\,s; $20/20$ regime classification at $\rho_{\text{KV}}{>}1.0$). \textbf{(b)}~Tool-wait sweep at the $C{=}6$ knee ($\rho{=}1.06$) vs.\ $2.0\text{k}$ short-prefix control ($\rho{=}0.41$): longer waits erode prefix reuse inside the knee ($42.2\%{\to}29.5\%$) while the control remains flat at $74.1\%$.}
\Description{Two-panel out-of-sample KV predictor validation figure showing predicted versus observed energy per agent against normalized KV occupancy in panel (a), and tool-wait sensitivity at concurrency 6 versus short-prefix control in panel (b).}
\label{fig:kv_oos}
\end{figure*}

\paragraph{Predictive Physical KV-Cliff Model and Out-of-Sample Validation.}
To move from post-hoc observation to prediction, we define normalized KV occupancy $\rho_{\text{KV}} = C_{\text{gpu}} K_{\text{res}} / K_{\text{avail}}$ (critical concurrency $C^* = K_{\text{avail}}/K_{\text{res}}$, where $K_{\text{res}} = N_{\text{prompt}}/M \approx 5{,}154$ resident tokens/agent on Ada \texttt{Qwen3-4B}). Under LRU prefix caching, hit survival follows a sharp transition around $\rho_{\text{KV}} \approx 1$, $\widehat{S}(\rho) = [1 + \exp(k_s(\rho{-}\rho_0))]^{-1}$ ($\rho_0{=}1.05, k_s{=}30$), yielding predicted uncached tokens $\hat{N}_{\text{unc}} = K_{\text{res}} + 3K_{\text{res}}(1{-}\widehat{S})$ and total board energy per agent
\begin{equation}
\label{eq:kv_pred}
\hat{E}_{\text{tot}} = a_0 + \frac{\gamma}{C_{\text{gpu}}} + \alpha_{\text{dyn}}\hat{N}_{\text{unc}}(\rho_{\text{KV}}) + P_{\text{idle}}\Big(t_0 + t_{\text{tok}}\hat{N}_{\text{unc}} + c_w\frac{3 T_{\text{wait}}}{C_{\text{gpu}}}\Big).
\end{equation}
Fitted strictly on the $8$ prior Ada \texttt{Qwen3-4B} training points ($2.16\%$ in-sample MAPE; $\alpha_{\text{dyn}}{=}23.17$\,mJ/tok, $t_{\text{tok}}{=}74.2\,\mu$s/tok, $c_w{=}1.047$) and \emph{pre-locked before executing new hardware runs}, Eq.~\eqref{eq:kv_pred} was tested out-of-sample across $20$ unseen $(K_{\text{avail}}, C_{\text{gpu}}, K_{\text{res}}, T_{\text{wait}})$ configurations on dedicated Ada ($R{=}2$ repeats/config, $40$ runs, $0$ preemptions; Figure~\ref{fig:kv_oos} and Appendix Table~\ref{tab:app_kv_oos}):
(i)~on the unseen knee of the $29.2\text{k}$ pool (predicted $C^*{=}5.66$), $C_{\text{gpu}}{=}5$ ($\rho{=}0.88$) stays below the cliff ($74.8\%$ hit, $340.4$\,J vs.\ pred $324.6$\,J), $C_{\text{gpu}}{=}6$ ($\rho{=}1.06$) lands right on the knee ($37.1\%$ hit, $533.4$\,J vs.\ pred $533.5$\,J, $0.0\%$ error), and $C_{\text{gpu}}{=}7$ ($\rho{=}1.24$) collapses ($9.6\%$ hit, $637.8$\,J);
(ii)~on an \emph{unseen intermediate KV pool} ($77.5\text{k}$ tokens, predicted $C^*{=}15.03$), $C_{\text{gpu}}{=}8, 12$ stay below the cliff ($74.8\%, 70.4\%$ hit; $299.3, 310.2$\,J) while $C_{\text{gpu}}{=}16$ crosses it sharply ($6.1\%$ hit, $640.5$\,J, $2.07\times$ jump vs.\ $C{=}12$). Across all $10$ held-out long-prefix configurations, Eq.~\eqref{eq:kv_pred} achieves $11.2\%$ MAPE ($10.3\%$ on the $8$ configurations with $T_{\text{wait}}{=}2.0$\,s);
(iii)~applying the pre-defined cliff rule ($\rho_{\text{KV}} > 1.0$ vs.\ observed prefix hit $<50\%$) across all $20$ tested configurations (including $10$ short-prefix controls with $K_{\text{res}}{\approx}2.0\text{k}, \rho{\le}0.62$, all observed at $74.0$--$74.3\%$ hit) yields exact $20/20$ regime classification ($\text{TP}{=}7, \text{TN}{=}13, \text{FP}{=}0, \text{FN}{=}0$).

Comparing against three baselines fitted on the same $8$ training points separates two distinct tasks---\emph{regime classification} (did the action cross the cliff?) versus \emph{energy-magnitude prediction} (how many extra joules?): across all $10$ held-out long-prefix points, a constant-mean baseline incurs $28.1\%$ MAPE ($30.7\%$ at $2.0$\,s) and linear interpolation in $\rho_{\text{KV}}$ incurs $16.9\%$ ($15.8\%$ at $2.0$\,s), whereas a simple two-state capacity rule ($\rho_{\text{KV}} \le 1$ vs.\ $> 1$, predicting the low- or high-regime training mean) achieves $11.3\%$ all-$10$ MAPE and $7.8\%$ at $2.0$\,s---matching or beating Eq.~\eqref{eq:kv_pred} at fixed wait. Thus, the primary operational takeaway is a low-cost $\rho_{\text{KV}}$ safety boundary rather than a claim that a complex model dominates everywhere; Eq.~\eqref{eq:kv_pred}'s incremental value lies in tracking continuous $T_{\text{wait}}$ idle-tax shifts at the $C{=}6$ knee ($0.5/2.0/4.0$\,s APEs of $18.3\%/0.0\%/11.0\%$ vs.\ $49.5\%/20.5\%/0.9\%$ for the two-state rule). Sweeping tool wait at the knee ($K{=}29.2\text{k}, C{=}6, \rho{=}1.06$; Figure~\ref{fig:kv_oos}(b)) also reveals a timing effect missed by any $\rho$-only curve: longer waits ($0.5{\to}2.0{\to}4.0$\,s) erode hit rate ($42.2\%{\to}37.1\%{\to}29.5\%$) and raise board energy $+48\%$ ($429.9{\to}533.4{\to}636.7$\,J).

\begin{figure*}[t]
\centering
\includegraphics[width=0.94\textwidth]{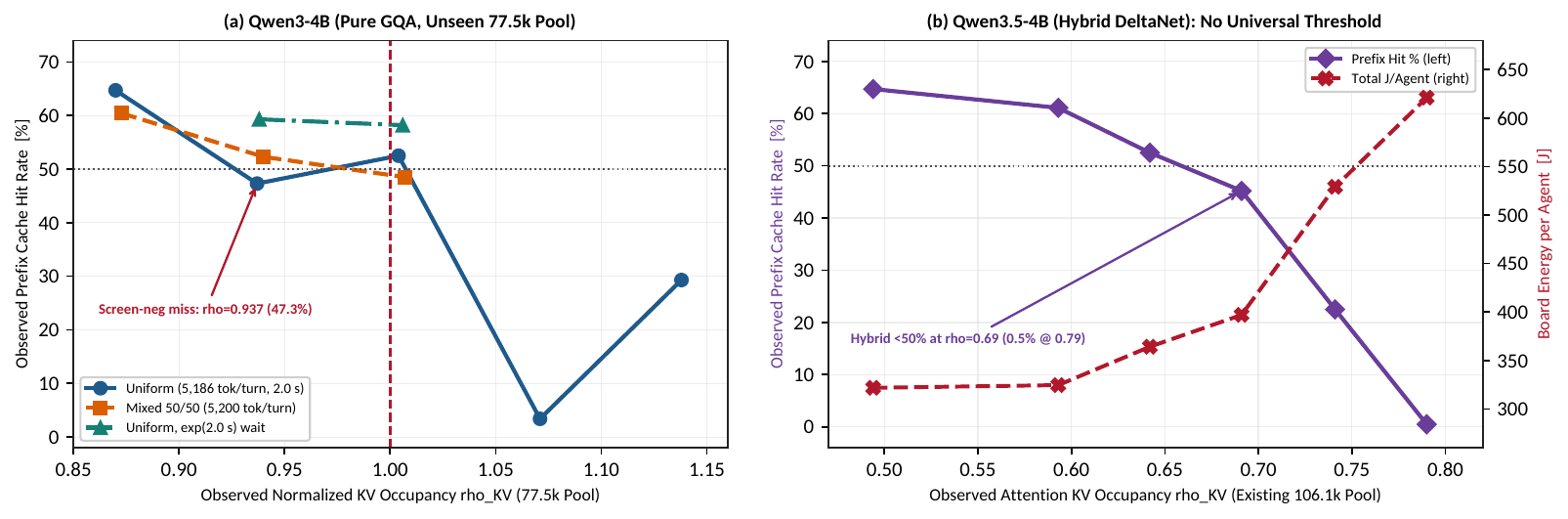}
\caption{Dual-architecture critical-zone KV stress on dedicated RTX~6000 Ada ($R{=}2$, $0$ preemptions), refuting any universal cross-model threshold. \textbf{(a)}~Pure-GQA \texttt{Qwen3-4B} (unseen $77.5\text{k}$ pool): uniform prompts ($5{,}186$ tok/turn) suffer a screen-negative miss at $C{=}14$ ($\rho{=}0.937$, $47.3\%$ hit), while matched-token mixed prompts ($5{,}200$ tok/turn, $+0.27\%$) raise peak KV usage $+11.7$\,pp. \textbf{(b)}~Hybrid Gated-DeltaNet \texttt{Qwen3.5-4B} (existing constrained $106.1\text{k}$ pool, $C{=}10..16$): hit rate already falls below $50\%$ at $\rho{=}0.691$ ($45.2\%$) and collapses to $0.5\%$ at $\rho{=}0.790$.}
\Description{Two-panel KV stress figure showing Qwen3-4B critical-zone hit collapse at rho=0.937 in panel (a) and Qwen3.5-4B hybrid DeltaNet cliff onset between rho=0.64 and 0.79 in panel (b).}
\label{fig:v12_kv_dual}
\end{figure*}

\paragraph{Critical-Zone Stress, Exact Tokenized Mixed Prefixes, and Cross-Architecture Refutation of a Universal Threshold.}
Because the initial $20/20$ validation split combines $10$ short-prefix controls ($\rho{\le}0.62$) with $10$ long-prefix points, we executed two dedicated critical-zone stress sweeps on dedicated Ada ($R{=}2$, $0$ preemptions; Figure~\ref{fig:v12_kv_dual}) without refitting Eq.~\eqref{eq:kv_pred}:
(i)~\emph{Pure-GQA \texttt{Qwen3-4B} critical zone} ($77.5\text{k}$ unseen pool, $20$ runs spanning $C{\in}\{13..17\}$, observed $\rho_{\text{KV}}{\in}[0.870,1.138]$, logging live \texttt{vLLM} KV-block usage): uniform prompts ($5{,}186$ prompt tokens/turn, $20{,}743$ cumulative/agent from \texttt{vllm:prompt\_tokens\_total}) already fall below $50\%$ hit at \textbf{$C{=}14$ ($\rho_{\text{KV}}{=}0.937$, $47.3\%$ hit, $429.4$\,J/ag)} on both replicates---a concrete \emph{screen-negative miss}. Replacing uniform $86$-table prompts with $50/50$ mixed-length prompts ($58$ vs.\ $114$ tables, exact mean $86.0$ tables; measured tokenized mean $5{,}200$ prompt tokens/turn, $20{,}798$ cumulative/agent, within $+0.27\%$ of uniform) raises peak KV usage by $+11.7$\,pp at $C{=}13$ ($78.4\%{\to}90.1\%$, hit $64.7\%{\to}60.4\%$, energy $+9.0\%$) and trips $<50\%$ hit at $C{=}15$ ($\rho{=}1.007$, $48.5\%$ vs.\ $52.5\%$ uniform), while exponential tool waits (mean $2.0$\,s, clamped $[0.2,6.0]$\,s) raise peak KV usage to $90.8\%$.
(ii)~\emph{Hybrid Gated-DeltaNet \texttt{Qwen3.5-4B} neighborhood and unseen pool}: on the \emph{existing} constrained $106.1\text{k}$ pool (distinct from the unseen $270.3\text{k}$ pool below), sweeping $C{\in}\{10,12,13,14,15,16\}$ ($12$ new runs, $R{=}2$, $0$ preemptions; Figure~\ref{fig:v12_kv_dual}(b)) shows prefix reuse falling monotonically from $64.7\%$ ($\rho{=}0.494$, $321.8$\,J) and $61.1\%$ ($\rho{=}0.593$) to $52.5\%$ ($\rho{=}0.642$, $364.2$\,J), \textbf{$45.2\%$ ($\rho{=}0.691$, $397.0$\,J)}, $22.5\%$ ($\rho{=}0.741$, $529.1$\,J), and \textbf{$0.5\%$ ($\rho{=}0.790$, $621.0$\,J)}---while on the \emph{unseen} intermediate $270.3\text{k}$ pool ($12$ runs, $C{=}8..48$, $\rho{\in}[0.156,0.936]$), all $6/6$ remain cliff-free at $70.1\%$ hit and a two-parameter device/model calibration ($a_0{+}\gamma/C$ fitted strictly on prior pools) achieves $1.69\%$ energy MAPE ($218.1$--$293.5$\,J/ag).

Placing the pure-GQA miss ($\rho{=}0.937$, $47.3\%$ hit) alongside the hybrid-architecture onset ($\rho{=}0.691$, $45.2\%$ hit; $\rho{=}0.790$, $0.5\%$ hit) rules out any universal cross-architecture safety threshold: non-attention recurrent states in hybrid models alter effective eviction pressure. Operational pre-screening should therefore use a three-tier triage---\emph{low-risk}, \emph{probe-required}, and \emph{high-risk}---where unfamiliar architectures default to \emph{probe-required} rather than screen-negative. A KV occupancy estimate is a screening feature, not a certificate of safe operation. In our selected actions (\S\ref{sec:e2e_gate}), its incremental benefit was a lower probing cost rather than improved classification.

\subsection{Harness Selection (BIRD-120 Summary)}
Before fleet modeling, we audited four test-time harnesses on $N{=}120$ official BIRD-Dev SQL queries ($R{=}3$, $1{,}440$ final predictions on H800~NVL, $0/1{,}440$ diffs vs.\ official evaluator~\cite{li2023_bird}; full details in Appendix~\ref{app:bird}, Table~\ref{tab:kt2_bird}). We retained single-shot \texttt{Clean k=0} ($\ValBirdCleanAcc\%$, $\ValBirdCleanJ$\,J/correct) because multi-call harnesses consumed $1.05$--$2.72\times$ board energy without a detected accuracy gain on $N{=}120$ (supporting harness choice only, not statistical equivalence or site workload calibration).

\section{Power Tracking and Replica Timing}
\label{sec:hil}

We report three distinct hardware timing evaluations in order---closed-loop policy packages on H800, open-loop frozen-command comparison on H800, and 2-GPU multi-replica phase coordination on dedicated RTX~6000 Ada---keeping their results strictly separate.

\paragraph{H800 Closed-Loop Policy Packages.}
We execute $2$ randomized five-arm blocks ($10$ runs) on one frozen trace of $120$ three-turn agents ($60$ interactive with $14.0$\,s deadlines including $2.4$\,s tool waits, $60$ batch, alternating every $1.8$\,s across $16{\times}15$\,s slots plus metered drain). All gated arms share identical PI gains ($K_p{=}0.40, K_i{=}0.25$, integral $[-0.10,0.30]$, duty $[0.16,1.00]$): \texttt{Naive\_C8} (shared $C_{\text{gpu}}{=}8$), \texttt{Staggered\_PI\_C8} (async per-worker sleeps $0.45{\cdot}5(1{-}d)$\,s), \texttt{SyncBurst\_Shared} (global $5$\,s periodic gate on shared $C_{\text{gpu}}{=}8$), \texttt{SyncBurst\_SplitPool} ($6{+}2$ semaphores, no hold), and \texttt{SyncBurst\_MidPause} (adds batch holding when $P_{\text{cap}}{<}205$\,W plus post-semaphore gate recheck). Feasible slots $\mathcal{F}$ are the $14$ intervals with $P_{\text{cap},s} \ge P_{\text{base}}{+}15$\,W ($[160,235]$\,W), excluding two sub-idle $100$\,W probes (slots $13$--$14$). Above-cap excess energy is $E_{\text{ex}} = \sum_{s \in \mathcal{F}} \max(0, \bar{P}_s - P_{\text{cap},s} - 2.0\,\text{W})\Delta t_s$; \texttt{J/Turn} divides full-cycle energy including drain by $360$ turns. All runs complete $120/120$ agents and $360/360$ turns with $0$ preemptions.

\begin{figure*}[t]
\centering
\includegraphics[width=0.92\textwidth]{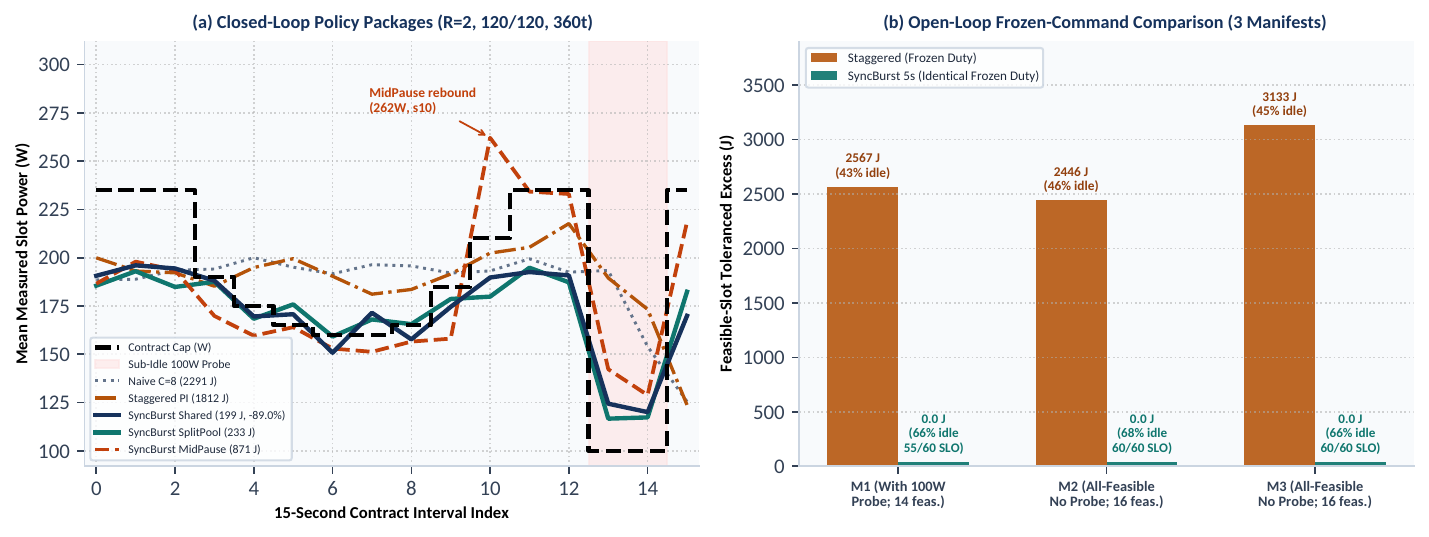}
\caption{\textbf{(a)}~Closed-loop H800 HIL ($R{=}2$, $120/120$ agents, $360/360$ turns): global $5$\,s gating (\texttt{SyncBurst\_Shared}) reduces feasible-slot above-cap energy by $\ValHilVsStag\%$ vs.\ \texttt{Staggered\_PI\_C8}, while \texttt{MidPause} yields $+\ValHilSlotTenJump$\,W higher Slot-10 power than \texttt{SplitPool}. \textbf{(b)}~Separate open-loop frozen-command comparison across $3$ independent manifests (identical duty command vector per manifest; $M2, M3$ exclude $100$\,W probes): \texttt{SyncBurst} achieves $0.0$\,J feasible-slot excess on all three manifests ($60/60$ SLO on $M2, M3$; $55/60$ on $M1$) and raises $200$\,ms feasible-slot idle samples by $+21.2$ to $+22.2$\,pp.}
\Description{Two-panel H800 power-tracking figure showing closed-loop 16-slot policy-package tracking in panel (a) and open-loop frozen-command comparison bars across three independent manifests in panel (b).}
\label{fig:bird_and_hil}
\end{figure*}

\begin{table*}[t]
\centering
\caption{Closed-loop H800~NVL conserved-work HIL ($R{=}2$, $10$ runs; exact $120/120$ agents, $360/360$ turns, $0$ preemptions; $14$ feasible slots in $[160,235]$\,W plus $2$ sub-idle $100$\,W probes; \texttt{J/Turn} includes metered drain). Paired block feasible excess (Block~0/1, J): Naive $1994.2/2587.4$; Staggered $1788.5/1835.5$; SyncShared $236.4/161.3$; SplitPool $212.2/253.5$; MidPause $876.6/865.3$. All-$16$-slot mean excess (incl.\ $2$ probes): Staggered $4{,}197.0$\,J ($2{,}385.0$\,J in probes) $\to$ SyncShared $806.6$\,J ($607.7$\,J in probes).}
\label{tab:kt4_hil}
\footnotesize
\resizebox{\textwidth}{!}{%
\begin{tabular}{@{}lrrrrrrr@{}}
\toprule
\textbf{Serving Policy Package} & \textbf{Feas.\ Br.} & \textbf{Max Over Raw (Tol)} & \textbf{Tol.\ Excess (Mean$\pm$SD)} & \textbf{Slot-10 W} & \textbf{Int.\ SLO All (NoBlk)} & \textbf{Pref.\ Hit} & \textbf{J / Turn} \\
\midrule
\TableKTfourRows
\bottomrule
\end{tabular}}
\end{table*}

In closed-loop runs (\texttt{Staggered\_PI\_C8} $\to$ \texttt{SyncBurst\_Shared}; Table~\ref{tab:kt4_hil}, Figure~\ref{fig:bird_and_hil}(a)), synchronized gating reduced excess energy in feasible intervals by $\ValHilVsStag\%$ ($1{,}812.0{\to}198.9$\,J across $14$ feasible slots with $2$\,W tolerance; $\ValHilVsNaive\%$ below \texttt{Naive\_C8}) and full-cycle board energy per turn by $\ValHilJtVsStag\%$ ($126.3{\to}115.2$\,J/turn across all $360$ turns including drain; $4.8\%$ and $3.3\%$ under modeled $+150$\,W and $+300$\,W host static power). Including the two sub-idle $100$\,W probe slots ($2{,}385.0{\to}607.7$\,J mean probe excess), all-$16$-slot excess fell from $4{,}197.0$ to $806.6$\,J. Six of $60$ interactive requests missed their deadlines ($60/60{\to}54/60$, $100.0\%{\to}90.0\%$); all six overlapped the two sub-idle probes ($51/51$ non-overlapping requests met deadlines vs.\ $3/9$ overlapping requests, without attributing misses solely to overlap)---confirming that local software gating alone cannot reach sub-idle caps without service impact. Partitioning into $6{+}2$ pools (\texttt{SplitPool}) shifts excess energy by $+\ValHilSplitInc\%$ with opposite block signs ($-10.2\%$ / $+57.2\%$). Adding batch holding (\texttt{MidPause}) drops prefix reuse by $\ValHilHitDrop$\,pp ($66.8\%{\to}49.9\%$), raises Slot-10 power by $+\ValHilSlotTenJump$\,W ($179.8{\to}262.1$\,W), and raises excess energy $\ValHilPauseMult\times$ ($232.8{\to}871.0$\,J); both queued batch release ($29$ held jobs) and evicted-prefix recomputation may contribute, and our aggregate counters do not isolate a single cause.

\paragraph{H800 Open-Loop Frozen-Command Comparison.}
Because closed-loop PI feedback causes realized duty commands to differ between \texttt{Staggered} and \texttt{Shared} in $14/16$ slots, we separately evaluate a deterministic open-loop duty vector $d[0..15]$ across $3$ independent $120$-agent manifests ($6$ runs, block-randomized arm order; Figure~\ref{fig:bird_and_hil}(b)): \texttt{Staggered\_Frozen} sleeps asynchronously per turn for $0.45{\cdot}5(1{-}d)$\,s (stalling on $d{\le}0.04$), whereas \texttt{SyncBurst\_Frozen} applies a global $5$\,s periodic gate with open/closed windows $\max(0.35, 5d)$ / $\max(0.35, 5(1{-}d))$\,s (because gating mechanics differ, this is a frozen-command comparison rather than same-gate phase isolation). $M1$ retains the two $100$\,W probes, while $M2$ and $M3$ use all-feasible profiles ($[165,235]$\,W, zero probes). Across all three manifests, \texttt{SyncBurst\_Frozen} lowers feasible-slot above-cap energy from $2{,}567.2 / 2{,}445.8 / 3{,}132.9$\,J ($7/14$, $7/16$, $8/16$ breaches) to $0.0 / 0.0 / 0.0$\,J ($0$ breaches) and cuts full-cycle \texttt{J/Turn} by $22.8\% / 16.8\% / 17.9\%$ ($127.4{\to}98.3$, $130.4{\to}108.4$, $133.1{\to}109.2$\,J) at $67.2\%$--$67.3\%$ prefix reuse. Sampling NVML utilization every $200$\,ms within feasible slots (excluding drain; idle sample $\text{gpu\_util}{\le}5\%$, denominator = all feasible-slot samples) yields $43.3\%$--$46.0\%$ idle samples under asynchronous sleeps versus $65.5\%$--$68.1\%$ under periodic gating ($+21.2$ to $+22.2$\,pp). Interactive deadline attainment reaches $60/60$ ($100.0\%$) on both no-probe traces ($M2, M3$) and $55/60$ ($51/51$ non-probe) on $M1$.

\paragraph{Why $500$\,ms Smoothing Can Fail at $15$\,s: Integer-Period Invariance and Non-Divisor Tests.}
Before interpreting dual-GPU offsets, observe an elementary analytical constraint:
\begin{proposition}[Integer-Period Window Invariance]
Let $P_1(t), P_2(t)$ be $T$-periodic power trajectories and let $P_2^{(\phi)}(t) = P_2(t{-}\phi)$ be a phase shift by $\phi$. Over any window $[t_0, t_0{+}W]$ whose duration is an integer multiple $W = mT$ ($m \in \mathbb{Z}_+$), the aggregate window energy $\int_{t_0}^{t_0+mT} (P_1(t) + P_2(t{-}\phi))\,dt = m\int_0^T (P_1(t){+}P_2(t))\,dt$ is identically invariant to $\phi$, and thus any window-averaged cap excess $\max(0, \bar{P}_W - C_W - \varepsilon)W$ is also invariant to $\phi$ (by contrast, instantaneous clipping $\int \max(0, P(t){-}C)\,dt$ is not invariant).
\end{proposition}
Proof: partition $[t_0, t_0{+}mT]$ into $m$ intervals of length $T$ and apply $T$-periodicity to eliminate $\phi$ from the integration limits of $P_2$. The integer-period result concerns excess computed after window averaging; it does not imply invariance of instantaneous clipping or of nonperiodic hardware traces. Because our standard gating frame $T{=}5$\,s divides $W{=}15$\,s exactly ($m{=}3$), pure periodic smoothing vanishes at $15$\,s, so any observed $15$\,s excess change under $T{=}5$\,s must come from non-periodic effects---startup boundaries, cross-slot duty steps, execution/queueing jitter, or drain.

\begin{figure*}[t]
\centering
\includegraphics[width=0.95\textwidth]{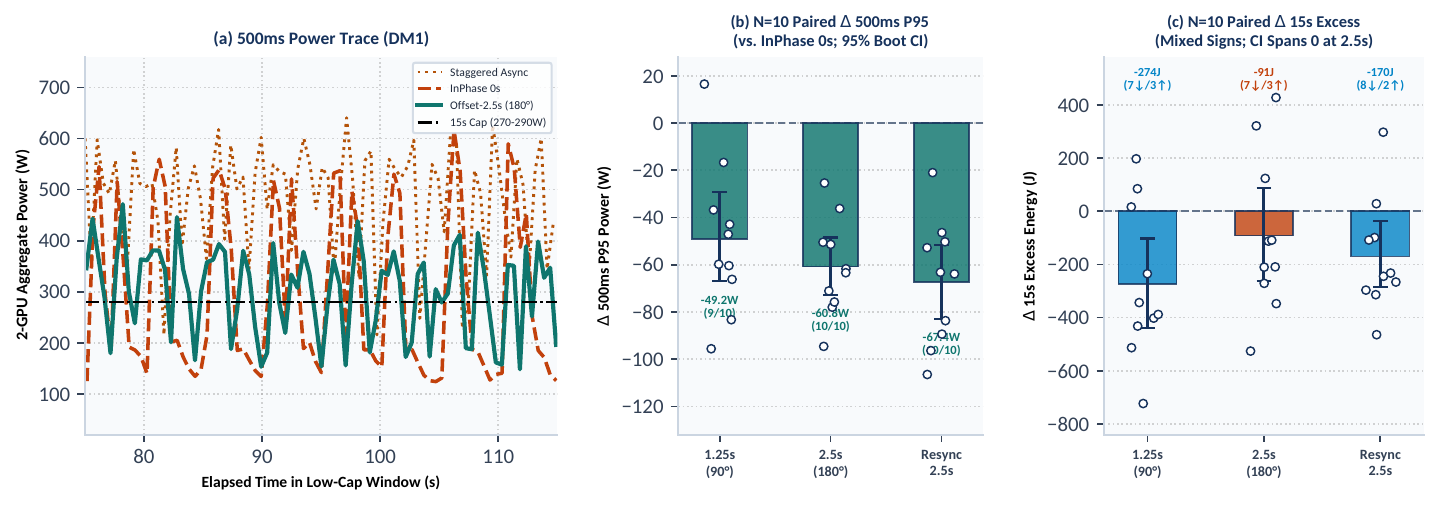}
\caption{Two-GPU multi-replica timing on $2{\times}$ dedicated RTX~6000 Ada (full metrics in Tables~\ref{tab:app_2gpu_n10}--\ref{tab:app_2gpu}). \textbf{(a)}~Long-horizon $500$\,ms power trace during low-cap slots $5$--$7$ (DM1). \textbf{(b--c)}~Primary $N{=}10$ independent-manifest paired contrasts vs.\ \texttt{InPhase-0s} (bars = mean, whiskers = manifest-level $95\%$ bootstrap CI, dots = all $10$ individual manifests): $500$\,ms P95 drops monotonically ($9/10$ to $10/10$ lower, up to $-67.4$\,W with $0.35$\,ms drift under \texttt{Resync-2.5s}), whereas $15$\,s excess remains noisy and mixed ($2$--$3/10$ manifests higher; CI spans $0$ at \texttt{Offset-2.5s}).}
\Description{Three-panel 2-GPU figure showing 500 ms power trace in panel (a), consistent negative N=10 paired 500 ms P95 deltas with bootstrap CIs in panel (b), and mixed N=10 paired 15-second excess deltas spanning zero in panel (c).}
\label{fig:ada_2gpu}
\end{figure*}

\paragraph{Two-GPU Multi-Replica Timing: $N{=}10$ Workloads, Circular-Shift Baselines, and Non-Divisor $T{=}4$\,s.}
To test this analytically and experimentally, we drive two isolated \texttt{Qwen3-4B} replicas simultaneously on two dedicated RTX~6000 Ada GPUs ($600$\,W combined TDP, identical frozen open-loop duty and arrival/deadline clocks, $500$\,ms hardware-mJ sampling excluding drain, $4.0$\,W aggregate tolerance applied once). First, in our primary **$N{=}10$ independent randomized manifest study** ($40$ runs, $80$ agents/$240$ turns per run across $12$ full $5$\,s cycles [$4{\times}15$\,s slots, caps $380/280/270/350$\,W] plus metered drain; Figure~\ref{fig:ada_2gpu}(b--c) and Appendix Table~\ref{tab:app_2gpu_n10}), we log every monotonic gate open/close transition, every per-agent submit/completion timestamp, and raw NVML cumulative mJ counters across four arms: \texttt{InPhase-0s}, one-time \texttt{Offset-1.25s} ($90^\circ$), one-time \texttt{Offset-2.5s} ($180^\circ$), and active per-cycle wall-clock lockstep \texttt{Resync-2.5s} ($180^\circ$). Measured gate-edge drift stays below $1.6$\,ms mean ($5.3$\,ms worst) for one-time offsets and $0.35$\,ms mean ($1.2$\,ms worst) under active lockstep \texttt{Resync-2.5s}.

Across the $10$ independent manifests (paired bootstrap $95\%$ CIs over manifests, not time samples), offsetting replicas produces a monotonic, highly reliable reduction in $500$\,ms aggregate power P95 relative to \texttt{InPhase-0s} ($591.3$\,W mean, $39.3\%$ simultaneous activity): $-49.2$\,W ($[-67.0, -29.2]$, $9/10$ lower) at $1.25$\,s, $-60.8$\,W ($[-72.9, -48.5]$, $10/10$ lower) at $2.5$\,s, and $-67.4$\,W ($[-82.9, -51.7]$, $10/10$ lower; simultaneous activity $10.9\%$) under \texttt{Resync-2.5s}. Yet $15$\,s contract compliance does not reliably track this short-window gain: for one-time \texttt{Offset-2.5s}, the mean $15$\,s excess change of $-91.3$\,J has a $95\%$ CI spanning zero ($[-261.0, +87.4]$\,J; $7$ lower / $3$ higher)---providing inconclusive evidence rather than proof of zero effect---while mean breach counts rise from $2.3$ to $2.5/4$ (decomposing by slot shows startup slot~$0$ adds $+64.0$\,J while interior slots~$1$--$3$ shift $-155.3$\,J and drain shifts $-110.3$\,J). Separately, active lockstep \texttt{Resync-2.5s} lowers mean $15$\,s excess by $-169.9$\,J ($0.0$\,J in slot~$0$, $-169.9$\,J interior, $-393.6$\,J drain; still $2/10$ manifests higher) at the cost of a $-1.25$\,pp drop in interactive deadline attainment ($99.0\%{\to}97.75\%$).

\begin{figure*}[t]
\centering
\includegraphics[width=0.94\textwidth]{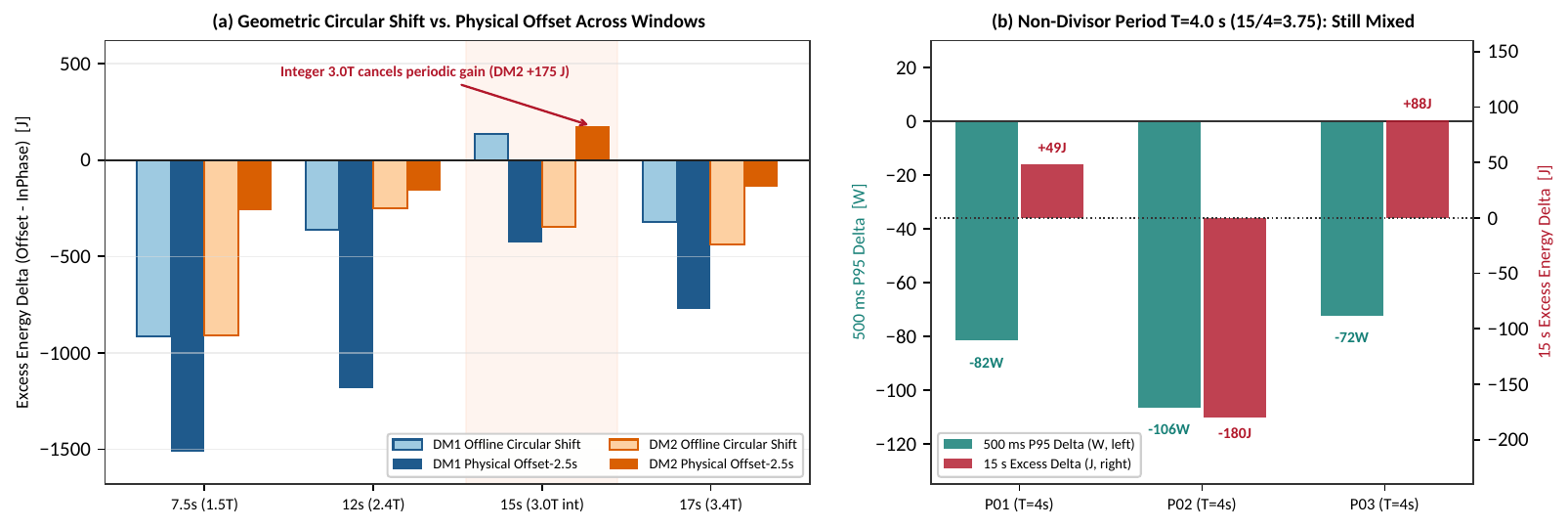}
\caption{Analytical and experimental verification of Proposition~1 (Integer-Period Invariance). \textbf{(a)}~Offline circular-shift geometric baseline vs.\ physical \texttt{Offset-2.5s} delta across non-integer ($7.5, 12, 17$\,s) and integer ($15\,\text{s}{=}3.0T$) windows on DM1/DM2: breaking the integer ratio yields consistent negative deltas on both traces, whereas at $3.0T$ periodic cancellation exposes non-periodic hardware residuals ($-562$\,J vs.\ $+520$\,J) that flip DM2 positive. \textbf{(b)}~Physical non-divisor period $T{=}4.0$\,s ($15/4{=}3.75$) on $3$ dedicated Ada manifests ($P01$--$P03$): $500$\,ms P95 falls $72$--$107$\,W on $3/3$, yet $15$\,s excess still increases on $2/3$ ($+48.6, -180.3, +87.7$\,J).}
\Description{Two-panel timing audit figure showing offline circular-shift versus physical offset energy deltas across 7.5, 12, 15, and 17 second windows in panel (a), and non-divisor T=4s dual-GPU 500 ms P95 versus 15 s excess deltas across P01-P03 in panel (b).}
\label{fig:v11_p04}
\end{figure*}

Second, to separate geometric window cancellation from hardware execution residuals directly on raw per-GPU $500$\,ms traces (`w0, w1`), we analyze our complementary long-horizon $16$-slot ($240$\,s, $240$-agent/$720$-turn) DM1/DM2 suite (Figure~\ref{fig:ada_2gpu}(a), Figure~\ref{fig:v11_p04}(a), Appendix Table~\ref{tab:app_2gpu}): intra-replica synchronization drives the $92.5\%$ excess-energy drop below \texttt{Staggered\_Async} ($31{,}429.8{\to}2{,}357.8$\,J), whereas adding the $2.5$\,s offset lowers $500$\,ms P95 on both traces (DM1 $-44.9$\,W, DM2 $-55.5$\,W) while direct $15$\,s hardware-mJ excess splits in sign ($-336.6$\,J vs.\ $+278.6$\,J; $500$\,ms-reconstructed $15$\,s excess $-427.5$\,J vs.\ $+175.4$\,J, with the ${\sim}91$--$103$\,J offset coming strictly from $\pm 0.25$\,s sampling-edge quantization relative to hardware slot boundaries). Applying an \emph{offline circular shift} ($\phi{=}2.5$\,s on GPU~1's \texttt{InPhase} trace) and rescoring across non-integer windows ($W \in \{7.5, 12.0, 17.0\}$\,s $= 1.5T, 2.4T, 3.4T$) confirms Proposition~1 directly (Figure~\ref{fig:v11_p04}(a)): breaking the integer ratio restores negative geometric and physical deltas on \emph{both} manifests (DM1 physical $-1{,}510 / -1{,}185 / -774$\,J; DM2 physical $-262 / -157 / -137$\,J), whereas at the exact integer window $W{=}15.0\,\text{s}{=}3.0T$, periodic smoothing cancels and non-periodic residuals ($-562.3$\,J DM1 vs.\ $+520.2$\,J DM2) dominate and flip DM2 positive (persisting across all $30/30$ half-second start shifts: DM1 $[-849.9,-216.6]$\,J, DM2 $[+207.4,+596.7]$\,J, noting $30$ shifts on two traces are not $30$ independent samples).

Third, to verify whether breaking $W/T \in \mathbb{Z}$ physically rescues $15$\,s compliance, we executed a dedicated **non-divisor period test ($T{=}4.0$\,s, $15/4{=}3.75$ cycles/slot)** comparing \texttt{InPhase-0s} vs.\ half-cycle \texttt{Offset-2.0s} on $3$ fresh dual-GPU Ada manifests ($P01$--$P03$, $5.8\text{k}$ prefix, $0$ preemptions; Figure~\ref{fig:v11_p04}(b)). Even with $W/T \notin \mathbb{Z}$, $500$\,ms P95 drops $-81.6 / -106.5 / -72.3$\,W ($3/3$ lower) while $15$\,s excess \emph{still increases on $2/3$ manifests} ($+48.6 / -180.3 / +87.7$\,J)---proving that non-periodic arrival phasing and cross-slot duty transitions prevent short-window offsets from acting as reliable contract-window compliance controls. Across all suites, $500$\,ms averages do not measure sub-millisecond transients, and board power is distinct from wall-plug server or rack power.

\begin{figure*}[t]
\centering
\includegraphics[width=0.94\textwidth]{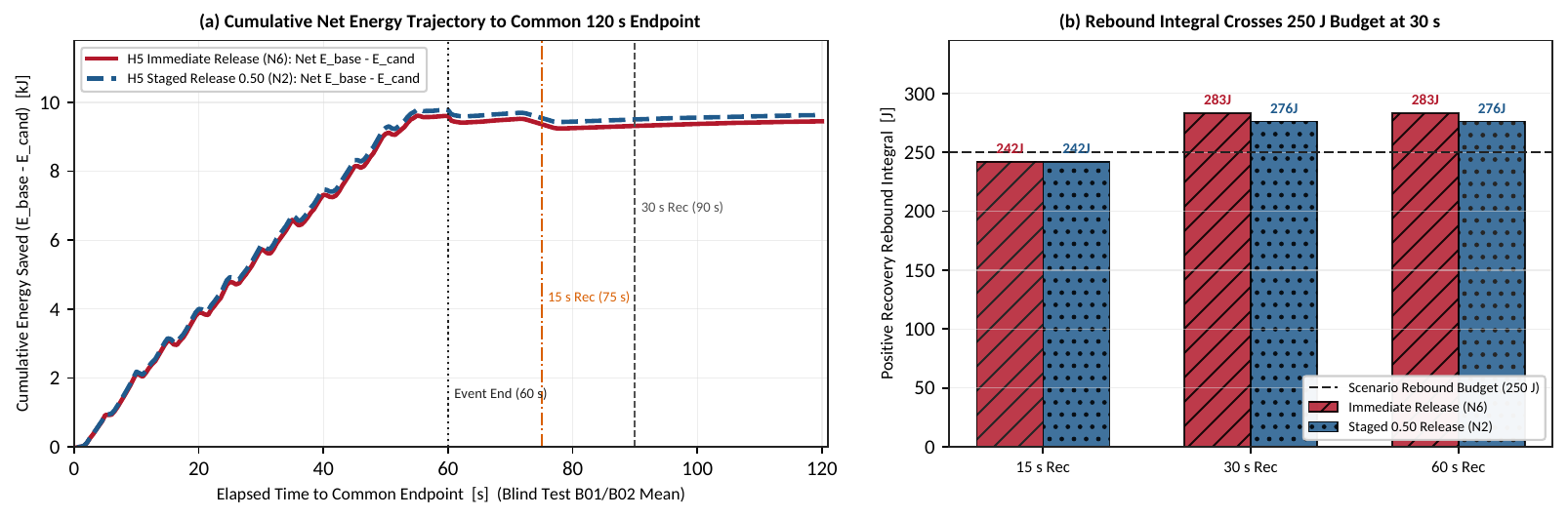}
\caption{Controlled recovery audit to a common $120$\,s endpoint on unseen dual-GPU manifests \texttt{B01}/\texttt{B02} ($60$\,s \texttt{H5}-duty event + $60$\,s post-event metering, $0$ preemptions). \textbf{(a)}~Signed cumulative net energy saved ($E_{\text{base}}(t){-}E_{\text{cand}}(t)$) stays positive through drain ($+9.45$ vs.\ $+9.62$\,kJ). \textbf{(b)}~Unsigned positive recovery rebound integral across $15, 30, 60$\,s horizons: extending recovery from $15$\,s to $30$\,s pushes both immediate (\texttt{N6}: $242{\to}283$\,J) and staged $0.50$ (\texttt{N2}: $242{\to}276$\,J) release above the $250$\,J rebound budget.}
\Description{Two-panel recovery audit figure plotting cumulative net energy saved over 0 to 120 seconds in panel (a) and positive rebound integral across 15, 30, and 60 second recovery horizons in panel (b).}
\label{fig:v12_h5_rec}
\end{figure*}

\paragraph{Recovery Rebound and Common-Endpoint Energy Accounting ($120$\,s Horizon).}
Even when a low-duty schedule achieves $0.0$\,J event excess, deferring work can push power rebound past the event end. Holding pre-event state and event-phase commands strictly identical to \texttt{H5} (duty $[0.16, 0.12, 0.12, 0.16]$ over $60$\,s, $1.8$\,s tool wait, $0$ preemptions) and metering all runs continuously to a \textbf{common $120$\,s endpoint} ($60$\,s event + $60$\,s post-event window, avoiding zero-padding of unmeasured tails), we compare three recovery controls on unseen dual-GPU manifests \texttt{B01}/\texttt{B02} (Figure~\ref{fig:v12_h5_rec}): unthrottled baseline (\texttt{B0\_short\_120s}), immediate release to $d{=}1.0$ (\texttt{N6}), and staged release holding $d{=}0.50$ for the first $15$\,s of recovery before $d{=}1.0$ (\texttt{N2}). Separating cumulative net energy savings ($E_{\text{base}}(t){-}E_{\text{cand}}(t)$) from the unsigned positive rebound integral ($\sum_w \max(0, P_w{-}B_w)\Delta t_w$) yields two sobering observations:
(i)~both \texttt{N6} and \texttt{N2} remain net energy-saving at the common $120$\,s endpoint ($+9.45$ and $+9.62$\,kJ saved vs.\ unthrottled baseline, $100\%$ completion and $16$\,s SLO), yet both accumulate substantial positive rebound during recovery; and
(ii)~extending the recovery window from $15$\,s to $30$\,s pushes \emph{both} actions across a $250$\,J rebound budget (\texttt{N6}: $242.0{\to}283.2$\,J; \texttt{N2}: $241.9{\to}276.1$\,J, stabilizing at $60$\,s), showing that naive $50\%$ periodic staged release trims rebound by only $7.1$\,J ($-2.5\%$) while illustrating why recovery horizon length materially alters contract pass/fail.

\section{Site Model and Controller}
\label{sec:gasc}

\subsection{Site Physics, Operational Contract, and OPF Transitions}
We simulate a $250$\,MW IT AIDC at IEEE~39-bus Bus~20 over $15$\,min intervals ($\Delta t{=}0.25$\,h), retaining Lu et al.'s PCC power balance $P_{\text{PCC}}(\tau) = P_{\text{IT}}(\tau)/\eta_{\text{IPCS}} + \text{EIR}(\tau)Q_{\text{cool}}(\tau) + P_{\text{ch}}(\tau) - P_{\text{dis}}(\tau)$ ($\eta_{\text{IPCS}}{=}0.95$), RC thermal dynamics ($C_{\text{th}}{=}120$\,MWh/$^\circ$C, $R_{\text{th}}{=}0.2^\circ$C/MW, $Q_{\text{cool}}^{\max}{=}250$\,MW, $[18,26]^\circ$C, DOE/ASHRAE~90.1 EIR~\cite{doe2012_ashrae901}), binary-mode BESS ($P_{\text{bess}}^{\max}{=}400$\,MW, $\eta_c{=}\eta_d{=}0.95$, $C_{\text{deg}}{=}30$\,AUD/MWh, physical SoC in $[0.1,1.0]E_{\text{cap}}$, \textbf{usable swing $0.9 E_{\text{cap}}$}), and modeled ramp cap $R_{\text{ramp}}{=}150$\,MW/$15$\,min.

\paragraph{Cohort Semantics and Hardware-to-Site Aggregation.}
Because an individual $4$B-model agent session operates at seconds and hundreds of Watts whereas a $250$\,MW site controller schedules $15$\,min intervals, each simulated site ``task'' $i$ represents an \textbf{aggregated tenant workflow cohort} rather than a single LLM request (Table~\ref{tab:cohort_map}): for example, a typical $1.05$\,MWh short cohort ($4.2$\,MW for $15$\,min) corresponds linearly to ${\sim}15{,}300$ H800-equivalent active GPU-slots at $274$\,W board power (or ${\sim}9{,}800$ server-GPUs including $+150$\,W/GPU host overhead), while a multi-hour deep cohort ($5$--$7$\,MWh across $1$--$2$\,h) models a sustained multi-tenant agentic job wave. Admission-count SLAs ($99.5\%$ interactive cohorts admitted) therefore represent cohort-level admission contracts, evaluated explicitly alongside full-lifetime rejected cohort energy demand ($\sum_{l} p_{i,l}\Delta t$). This linear cohort mapping isolates how server-side energy multipliers propagate into site MPC without claiming production-trace calibration or nonlinear rack/network fidelity.

\begin{table*}[t]
\centering
\caption{Hardware-to-site entity mapping clarifying cohort semantics and calibration boundaries between \S\ref{sec:hw_char}--\S\ref{sec:hil} and \S\ref{sec:gasc}--\S\ref{sec:grid_eval}.}
\label{tab:cohort_map}
\footnotesize
\resizebox{\textwidth}{!}{%
\begin{tabular}{@{}llll@{}}
\toprule
\textbf{Hardware Entity (\S\ref{sec:hw_char}--\ref{sec:hil})} & \textbf{Site Entity (\S\ref{sec:gasc}--\ref{sec:grid_eval})} & \textbf{Aggregation / Mapping Rule} & \textbf{Calibration Source \& Boundary} \\
\midrule
Multi-turn agent session ($14$\,s--$45$\,s) & Tenant workflow cohort ($15$\,m--$4$\,h) & Batch of concurrent sessions sharing workflow tier & Synthetic cohort waves (not production trace) \\
GPU board power ($274$\,W active H800) & Cohort IT load ($3$--$5$\,MW/cohort) & Linear replica scaling ($\sim 15.3\text{k}$ GPU-slots/$4.2$\,MW) & Measured NVML mJ; excludes rack/network PUE \\
KV cliff ($1.74\times, 2.15\times$) \& async ($1.10\times$) & Calibrated cohort demand multiplier & Applied when cohort load exceeds KV threshold & Measured H800 KT-1B / KT-4 ratios (\S\ref{sec:grid_eval} bridge) \\
Per-request $14$\,s deadline SLO & $99.5\%$ cohort admission contract & Integer $(995N{+}999)//1000$ vs.\ rejected MWh & Contract assumption; does not measure user revenue \\
\bottomrule
\end{tabular}}
\end{table*}

Each cohort $i$ has class $c_i \in \{\text{int}, \text{shift}\}$, declared workflow tier $b_i \in \{\text{short}, \text{deep}, \text{shift}\}$, arrival slot $a_i$, admission deadline $d_i$ ($a_i$ for interactive; $a_i{+}16$ slots $=4$\,h for shiftable), stochastic lifetime $L_i$, stochastic per-slot power $\mathbf{p}_i \in \mathbb{R}_+^{L_i}$, and KV units $m_i$. Rather than enforcing contract compliance inside the optimizer, each completed continuous replay is \emph{evaluated against} three post-hoc integer criteria for a joint \textbf{PASS}: (i)~all scored physical breaches equal $0$; (ii)~interactive admission meets $N_{\text{int}}^{\text{adm}} \ge (995\,N_{\text{int}}^{\text{off}} + 999)//1000$ (cohort-count criterion, distinct from rejected demand); and (iii)~shiftable admission meets $N_{\text{shift}}^{\text{adm}} \ge (990\,(N_{\text{shift}}^{\text{off}} - N_{\text{shift}}^{\text{term,q}}) + 999)//1000$, excluding terminal un-admitted queued jobs $N_{\text{shift}}^{\text{term,q}}$.

Model OPF infeasibility ($\texttt{feas}{=}0$, logged as \texttt{network\_unavailable}) is a DC-OPF status rather than an automatic physical grid outage; during $\texttt{feas}{=}0$, the plant tracks a $0$\,MW surrogate import ceiling ($\overline{P}_{\text{PCC}}{=}0, \underline{P}_{\text{PCC}}{=}{-}400$\,MW). Table~\ref{tab:trans_rules} distinguishes planning soft penalties, conditional BMS clipping (with fallback when $\text{lo}_f{>}\text{hi}_f$), and contract scoring across all four transitions. Thermal ($[18,26]^\circ$C, primary tolerance $\varepsilon{=}0.02^\circ$C) and physical IT nameplate ($P_{\text{IT,real}} \le 250.0$\,MW, tol.\ $0.05$\,MW) breaches are scored on every slot, including $\texttt{feas}{=}0$.

\begin{table}[t]
\centering
\caption{Planning, BMS actuator fallback, and contract-scoring rules across all four OPF feasibility transitions ($0{=}\text{model }\texttt{network\_unavailable}$, $1{=}\text{OPF feasible}$). MILP $k{=}0$ ramp uses soft slack $\sigma_0^{\text{rmp}}$ ($M_{\text{ramp}}{=}2{\times}10^6$); when $\text{lo}_f{>}\text{hi}_f$ (empty feasible interval), BMS skips clipping and keeps MILP's BESS command after clamping $Q_0$ for $T_{\text{in}}\in[18,26]^\circ$C. Thermal and IT breaches are scored on all slots.}
\label{tab:trans_rules}
\footnotesize
\resizebox{\columnwidth}{!}{%
\begin{tabular}{@{}lllll@{}}
\toprule
\textbf{Trans.} & \textbf{MILP $k{=}0$ Ramp} & \textbf{BMS Actuator Clip} & \textbf{PCC Scored?} & \textbf{Ramp Scored?} \\
\midrule
$0{\to}0$ & Soft-penalized ($\sigma_0^{\text{rmp}}$) & Conditional ($\text{lo}_f{\le}\text{hi}_f$; else fallback) & No (logged) & No \\
$0{\to}1$ & Soft-penalized ($\sigma_0^{\text{rmp}}$) & Conditional ($\text{lo}_f{\le}\text{hi}_f$; else fallback) & Yes (tol.\ $0.05$\,MW) & No \\
$1{\to}0$ & Soft-penalized ($\sigma_0^{\text{rmp}}$) & Conditional ($\text{lo}_f{\le}\text{hi}_f$; else fallback) & No (logged) & No \\
$1{\to}1$ & Soft-penalized ($\sigma_0^{\text{rmp}}$) & Conditional ($\text{lo}_f{\le}\text{hi}_f$; else fallback) & Yes (tol.\ $0.05$\,MW) & Yes (incl.\ midnight) \\
\bottomrule
\end{tabular}}
\end{table}

\paragraph{Conditional KV-Oblivious Sensitivity Model.}
Separately from KV-safe controllers ($0$ recomputation surcharge), \texttt{KV-Oblivious} models unprovisioned KV overflow: when active KV units ($1.5\times$ normalized active wave power) exceed $\max(95, \min(0.72\overline{P}_{\text{PCC}}, 1.15 P_{\text{IT,act}}))$, the overflowing fraction incurs an assumed $0.65\times$ surcharge. All \texttt{KV-Oblivious} energy figures represent conditional modeled surcharges, not measured site savings.

\subsection{Workload Information Interfaces, Forecasters, and MILP Execution}
We separate four layers cleanly: (i)~hard physical plant dynamics and SoC/inverter bounds, (ii)~MILP soft planning slacks (penalized PCC, ramp, due-queue, and $50\%$ SoC-reserve terms), (iii)~conditional BMS actuator tracking (Table~\ref{tab:trans_rules}), and (iv)~post-hoc integer contract scoring. To isolate workload reporting from forecaster architecture and shiftable control (Table~\ref{tab:inputs}), we fit one unified nested ridge ($\lambda{=}2.0$) and four-bin conditional-quantile architecture on \texttt{train\_jan\_sep2024} (\texttt{MASK-T8}, $t{\ge}8$). All nested non-oracle controllers share the same five-point Dec-2024 validation quantile grid $\{(0.02,0.98),(0.05,0.95),(0.05,0.90),(0.10,0.90),(0.10,0.80)\}$, the same shiftable prefix-only survival curve $\hat{S}_{\text{sh}}(k|e)$, and the same receding-horizon MILP ($134$ variables including $12$ binary charge-mode indicators across $H{=}12$ steps; \texttt{HiGHS}, \texttt{mip\_rel\_gap=1e-3}, $0$ solver failures; full equations in Appendix~\ref{app:milp}). Using consistent notation (mapping directly to code identifiers):
\begin{enumerate}[leftmargin=1.25em,itemsep=1pt,topsep=1pt]
    \item \textbf{\texttt{Meter} ($M$, \texttt{No-Sess.}, $16$ features)}: intercept, $3$-harmonic Fourier time of day, $P_{\text{int}}(\tau\dots\tau{-}7)$, and aggregate $P_{\text{new}}(\tau)$.
    \item \textbf{Compact Aggregate Interfaces ($17$ features each, no live session ages/IDs/powers)}: \textbf{\texttt{Current}} (\texttt{cur\_only}) convolves \emph{only} pre-decision current-slot tier-resolved offered MW ($e{=}0$) with training age-$0$ survival $\hat{S}(k|0,b)$; \textbf{\texttt{Hist}} (\texttt{hist\_only}) convolves \emph{only} the past $7$ slots of admitted tier MW ($e{=}1..7$); and \textbf{\texttt{Adm-Log} ($A$, \texttt{admlog\_8})} combines \texttt{Current} offered MW and \texttt{Hist} admitted MW.
    \item \textbf{\texttt{Meter+Age} ($19$ features)}: adds three active elapsed-age power buckets ($e{=}0$, $1{\le}e{\le}3$, $e{\ge}4$) without tier labels.
    \item \textbf{\texttt{Live} ($L$, \texttt{Age+Tier}, $20$ features)} and \textbf{\texttt{Shuffled-Tier} Placebo ($20$ features)}: adds live prefix-observable survival $\sum_i p_i(\tau)\hat{S}(k|e_i, b_i)$ (or its exact 1-to-1 permutation on isolated task copies: $4{,}200$ deep labels preserved in 2025, $4{,}400$ in 2026).
    \item \textbf{Ideal Information References}: \textbf{\texttt{Active-Oracle}} reads realized active $(L_i,\mathbf{p}_i)$ with training-mean unseen arrivals and causal grid forecasts; \textbf{\texttt{Foresight}} uses realized $H$-step point grid and workload trajectories ($q{=}0.50$).
\end{enumerate}

\begin{table*}[t]
\centering
\caption{Controller input availability contract at slot $\tau$ (current visible, historical visible, model-estimated, ideal-reference, or post-hoc scoring only). All nested arms share causal grid forecasts, shiftable prefix-only queue planning, Dec-2024 tuning, and the $134$-var \texttt{HiGHS} MILP ($H{=}12$; Appendix~\ref{app:milp}).}
\label{tab:inputs}
\footnotesize
\resizebox{\textwidth}{!}{%
\begin{tabular}{@{}lllllll@{}}
\toprule
\textbf{Signal / Input} & \textbf{Units} & \textbf{Availability} & \textbf{\texttt{Meter} ($M$) / \texttt{+Age}} & \textbf{\texttt{Current} / \texttt{Hist} / $A$} & \textbf{\texttt{Live} ($L$) / \texttt{Shuf.}} & \textbf{\texttt{Active-Oracle}} \\
\midrule
Plant $P_{\text{PCC}}(\tau{-}1), E(\tau), T_{\text{in}}(\tau), P_{\text{IT}}(\tau)$ & MW, MWh, $^\circ$C & Current/hist.\ $\le\tau$ & Exact & Exact & Exact & Exact \\
TSO current $[\underline{P}_{\text{PCC}}(\tau),\overline{P}_{\text{PCC}}(\tau)]$ & MW & Modeled at $\tau$ & Issued limit & Identical & Identical & Identical \\
Settled $\pi_{\text{obs}}, D_{\text{obs}}$; ZOH $T_{\text{obs}}$; $k{\ge}1$ & AUD, MW, $^\circ$C & Hist.\ $\le\tau$ / est. & Train-$k$NN/lag & Identical & Identical & Identical \\
Shiftable queue MWh \& cont. & MWh, MW & Prefix est.\ $\le\tau$ & $p_0\hat{M}_{\text{sh}}, \hat{S}_{\text{sh}}$ & Identical & Identical & Realized $(L,\mathbf{p})$ \\
Interactive continuation & MW ($k{\ge}1$) & Prefix est.\ $\le\tau$ & AR(8) [+age] & AR(8) + cur.\ off.\ / 7-sl.\ adm. & +$\hat{S}(k|e,b)$ [exact shuf.] & Realized $(L,\mathbf{p})$ \\
Realized suffixes $(L_i,\mathbf{p}_i[e_i{+}1:])$ & slots, MW & Post-hoc scoring & Never read & Never read & Never read & Active only \\
\bottomrule
\end{tabular}}
\end{table*}

\paragraph{Tested Suffix Invariance and Terminal-Value Pricing.}
Waiting shiftable MWh in MILP planning and discrete admission uses only prefix-observable $p_i(0)\hat{M}_{\text{sh}}$. In our programmatic suffix-replacement unit test, randomly mutating the future suffixes $(L_i, \mathbf{p}_i[e_i{+}1:])$ of active interactive and waiting shiftable tasks produced $0.000000$ change in queue budgets, MILP commands, and admitted task IDs (characterizing invariance to those tested future fields). Shiftable admissions use terminal-value conserved pricing:
\begin{equation}
\label{eq:term_price}
\begin{aligned}
c_u(k) &= \sum_{\ell=0}^{L_s-1} \bigg[\frac{\pi_{\min(H-1, k+\ell)} - \pi_{H-1}}{\eta_{\text{IPCS}}} \\
&\quad - \mathbb{I}[k{+}\ell < H]\,\pi_{H-1}\text{EIR}_{H-1}\bigg] w_k[\ell]\Delta t - \epsilon(H{-}k)\Delta t,
\end{aligned}
\end{equation}
executed in receding-horizon order via Algorithm~\ref{alg:slot} (only $k{=}0$ executes; full MILP equations in Appendix~\ref{app:milp}).

\begin{algorithm}[t]
\caption{Executable Slot-$\tau$ Control and Discrete-Event Update}
\label{alg:slot}
\footnotesize
\begin{algorithmic}[1]
\STATE Expire waiting shiftable jobs ($d_i{<}\tau$); ingest arrivals $a_i{=}\tau$ into $\mathcal{N}_{\text{int}}$ and EDF queue $\mathcal{Q}_{\text{shift}}$.
\STATE Sum active power once per task; compute prefix-only queue MWh (\texttt{mw[0]*M\_sh}) and nested forecast $(\hat{P}_{\text{exp}},\hat{P}_{\text{lo}},\hat{P}_{\text{hi}})$.
\STATE Solve $134$-var \texttt{HiGHS} MILP ($H{=}12$, Appendix~\ref{app:milp}); apply $k{=}0$ command $(u_0, s_0, Q_0, P_{\text{ch},0}, P_{\text{dis},0})$.
\STATE Admit discrete tasks with prefix-only shiftable MWh, capping $P_{\text{IT,act}}\le 250$\,MW; compute conditional $P_{\text{recomp}}$ (\texttt{KV-Oblivious} only) and $P_{\text{IT,real}}=P_{\text{IT,act}}+P_{\text{recomp}}$.
\STATE Apply BMS/chiller tracking (Table~\ref{tab:trans_rules}, Appendix~\ref{app:milp}); update $E(\tau{+}1)$, $T_{\text{in}}(\tau{+}1)$, $P_{\text{PCC}}(\tau)$, and score contract breaches.
\end{algorithmic}
\end{algorithm}

\section{Site-Level Evaluation (IEEE 39-Bus, 2024--2026)}
\label{sec:grid_eval}

\subsection{Data, Splits, Scenarios, and Controls}
We combine three distinct inputs in fixed AEST ($75{,}840$ slots, $26$ months): real official AEMO NSW1 $5$\,min demand/price records~\cite{aemo2025_nem_data} (trailing settled buckets $\le t$) and Open-Meteo Sydney hourly temperatures~\cite{openmeteo2025_sydney} (causal zero-order hold), simulated Bus-20 PCC envelopes from tap-aware \texttt{PYPOWER makeBdc} and native \texttt{pandapower.networks.case39()} limits~\cite{thurner2018_pandapower} ($646.0$\,MW slack, calibrated on \texttt{train\_jan\_sep2024}, $2{,}583$ unique DC-OPF LPs), and parameterized synthetic task waves. Scaling Bus-20 local corridor branches by $0.40$ and $0.45$ defines one model-fitting split (\texttt{train\_jan\_sep2024}, $274$\,d) and four separately initialized continuous austral-summer periods ($E(0){=}0.55E_{\text{cap}}$, $T_{\text{in}}(0){=}22^\circ$C, $10$ usable capacities $\{180..1080\}$\,MWh; non-summer shoulder months Oct--Nov~2024 and Mar--Nov~2025 are omitted):
\texttt{val\_summer\_dec2024} ($31$\,d, validation tuning/sizing), \texttt{test\_summer\_janfeb2025} ($59$\,d, $0$ net-unavail, $21.5\%$ binding at $c{=}0.40$), \texttt{test\_summer\_dec2025} ($31$\,d, $5$ net-unavail), and \texttt{test\_untouched\_janfeb2026} ($59$\,d, $26.0\%$ binding, $36$ export-req., $19$ net-unavail). We separate validation-locked evaluations (selected solely on Dec~2024) from retrospective post-hoc sensitivity analyses added after inspecting test replays.

All three synthetic regimes share one frozen shiftable manifest ($28{,}265$ jobs, $26{,}060.4$\,MWh in JF25; $28{,}832$ in JF26). \textbf{\texttt{Long\_Clustered}} adds $5$--$7$ daily synchronized bimodal waves ($L{\in}\{1,2\}$ vs.\ $\{4..8\}$: $45{,}527$ interactive jobs, $68{,}596.5$\,MWh in JF25; $45{,}908$ jobs, $70{,}246.4$\,MWh in JF26); \textbf{\texttt{Long\_Dispersed}} replays the \emph{exact same interactive tasks} with wave starts spread uniformly within $\pm 14$ slots; \textbf{\texttt{Short\_Uncorr}} supplies matched total energy ($68.4$/$68.7$\,GWh) using $L{\in}\{1,2\}$ tasks alone. On a nonbinding flat-price ($100$\,AUD/MWh, $22^\circ$C) Dec~2025 negative control, both \texttt{Pass-Through} and \texttt{Live+Pace} achieve $100.00\%$ admissions with $0.000$-slot deferral and $0$ breaches. Replacing current-slot limits with one-slot-lagged limits in JF25 ($450$\,MWh) triggers $150$ (\texttt{Meter}) and $190$ (\texttt{Live}) breaches.

\subsection{Arrival Clustering and Workload Information Interfaces}

\begin{table*}[t]
\centering
\caption{Matched-task scenario contrast and nested ablation on Jan--Feb~2026 ($c{=}0.40$, $450$ usable MWh, $19$ \texttt{network\_unavailable} slots; $0$ solver failures). Breaches list Total (hi/lo/rmp/th/it\_cap) on $P_{\text{IT,real}}$ (\texttt{KV-Oblivious} peaks at $298.5$\,MW). \texttt{Drop MAE} (MW) is 1-step interactive MAE on ${\ge}25$\,MW drops. \texttt{Exact Placebo} uses its reselected $[0.02,0.98]$ band in \texttt{Long\_Clustered} ($[0.10,0.90]$ and $[0.05,0.90]$ in \texttt{Short\_Uncorr} and \texttt{Long\_Dispersed}).}
\label{tab:kt3_3reg}
\footnotesize
\resizebox{\textwidth}{!}{%
\begin{tabular}{@{}lrrrrrrrr@{}}
\toprule
\textbf{Controller ($450$ usable MWh; $0$ Blind)} & \textbf{Breaches (hi/lo/rmp/th/it)} & \textbf{Int.\ Att.} & \textbf{Shed (MWh)} & \textbf{En.\ Cov.} & \textbf{Shift Att.\ (Exp)} & \textbf{Recomp.} & \textbf{Drop MAE} & \textbf{Cost (kAUD)} \\
\midrule
\TableThreeRegimeUntouchedRows
\bottomrule
\end{tabular}}
\end{table*}

\begin{table*}[t]
\centering
\caption{Prospective sizing across all three regimes and ten capacities (selected on \texttt{val\_summer\_dec2024} and evaluated unchanged on JF25, Dec25, and JF26 at $c{=}0.40$ and $0.45$). \texttt{Expl.\ Min} lists retrospective minimum passing usable MWh (``None'' = none in $\{180..1080\}$ passed).}
\label{tab:prospective}
\footnotesize
\resizebox{\textwidth}{!}{%
\begin{tabular}{@{}llrrlll@{}}
\toprule
\textbf{Corridor / Regime} & \textbf{Controller} & \textbf{Val Dec24 (MWh)} & \textbf{Jan--Feb 2025 (59d)} & \textbf{Dec 2025 (31d)} & \textbf{Jan--Feb 2026 (59d)} & \textbf{Expl.\ Min (JF25 / JF26)} \\
\midrule
\TableProspectiveAllRegimesRows
\bottomrule
\end{tabular}}
\end{table*}

\begin{table*}[t]
\centering
\caption{Primary validation-locked frontier on \texttt{Long\_Clustered} ($c{=}0.40$): \texttt{Meter} and \texttt{Exact Shuf.} lock $[0.02,0.98]$ while \texttt{Meter+Age} and \texttt{Live} lock $[0.10,0.90]$ on Dec~2024 (see Table~\ref{tab:fixed_band} for post-hoc fixed-band diagnostics). Cell format: \texttt{Shed MWh / Breaches (Int.\ Att.\%)} (\cmark{} = joint PASS).}
\label{tab:frontier}
\footnotesize
\resizebox{\textwidth}{!}{%
\begin{tabular}{@{}lrrrrr@{}}
\toprule
\textbf{Usable BESS (Nameplate)} & \textbf{\texttt{No-Sess.\ (Meter)}} & \textbf{\texttt{Nest: Meter+Age}} & \textbf{\texttt{Nest: Age+Tier}} & \textbf{\texttt{Exact Shuf.\ [.02,.98]}} & \textbf{\emph{\texttt{Active-Oracle Ref.}}} \\
\midrule
\multicolumn{6}{l}{\emph{Panel A: Same-Summer Holdout Jan--Feb~2025 (59d, 0 net-unavail; matched zero-breach PASS at 540--630 \& 900 usable MWh)}} \\
\TableFrontierJFtwofiveRows
\midrule
\multicolumn{6}{l}{\emph{Panel B: Harsher Next-Summer Holdout Jan--Feb~2026 (59d, 26.0\% binding, 36 export-req., 19 net-unavail)}} \\
\TableFrontierUntouchedRows
\bottomrule
\end{tabular}}
\end{table*}

\begin{table}[t]
\centering
\caption{Post-hoc fixed-band $\times$ \texttt{Adm-Log} decomposition (\texttt{Long\_Clustered}, $c{=}0.40$, \texttt{MASK-T8} $t{\ge}8$ trainer, clean $540$\,MWh $A{=}56.2$\,MWh; distinct from \texttt{MASK-T12} clean $55.4$\,MWh in Table~\ref{tab:app_boundary}). Cell format: \texttt{Rejected MWh / Breaches} (\cmark{} = joint PASS).}
\label{tab:fixed_band}
\footnotesize
\resizebox{\columnwidth}{!}{%
\begin{tabular}{@{}llrrrr@{}}
\toprule
\textbf{Period, Usable} & \textbf{Fixed Band} & \textbf{\texttt{No-Sess.}} & \textbf{\texttt{Exact Shuf.}} & \textbf{\texttt{Adm-Log}} & \textbf{\texttt{Live Age+Tier}} \\
\midrule
\TableFixedBandAdmLogRows
\bottomrule
\end{tabular}}
\end{table}

\begin{table*}[t]
\centering
\caption{Unified \texttt{MASK-T8} ($t{\ge}8$) five-arm current-vs-history decomposition of rejected lifetime demand on Jan--Feb~2025 ($c{=}0.40$; \texttt{Current} = pre-decision current tier-resolved offered MW, \texttt{Hist} = past-$7$-slot admitted tier MW; $0$ breaches unless noted). Adding history ($A{-}\texttt{Current}$) changes sign across $540$ and $630$\,MWh ($-3.98$ vs.\ $+3.24$\,MWh from unrounded ledgers); $D{=}A{-}L$ is the observed gap.}
\label{tab:main_decomp}
\footnotesize
\resizebox{\textwidth}{!}{%
\begin{tabular}{@{}llrrrrrrr@{}}
\toprule
\textbf{Usable BESS} & \textbf{Band} & \textbf{$M$ (Meter)} & \textbf{\texttt{Current}} & \textbf{\texttt{Hist}} & \textbf{$A$ (\texttt{Adm-Log})} & \textbf{$L$ (Live)} & \textbf{$A{-}\texttt{Current}$ (MWh)} & \textbf{$D{=}A{-}L$ [MBB-3 CI]} \\
\midrule
\TableMainDecompRows
\bottomrule
\end{tabular}}
\end{table*}

\begin{figure*}[t]
\centering
\includegraphics[width=0.92\textwidth]{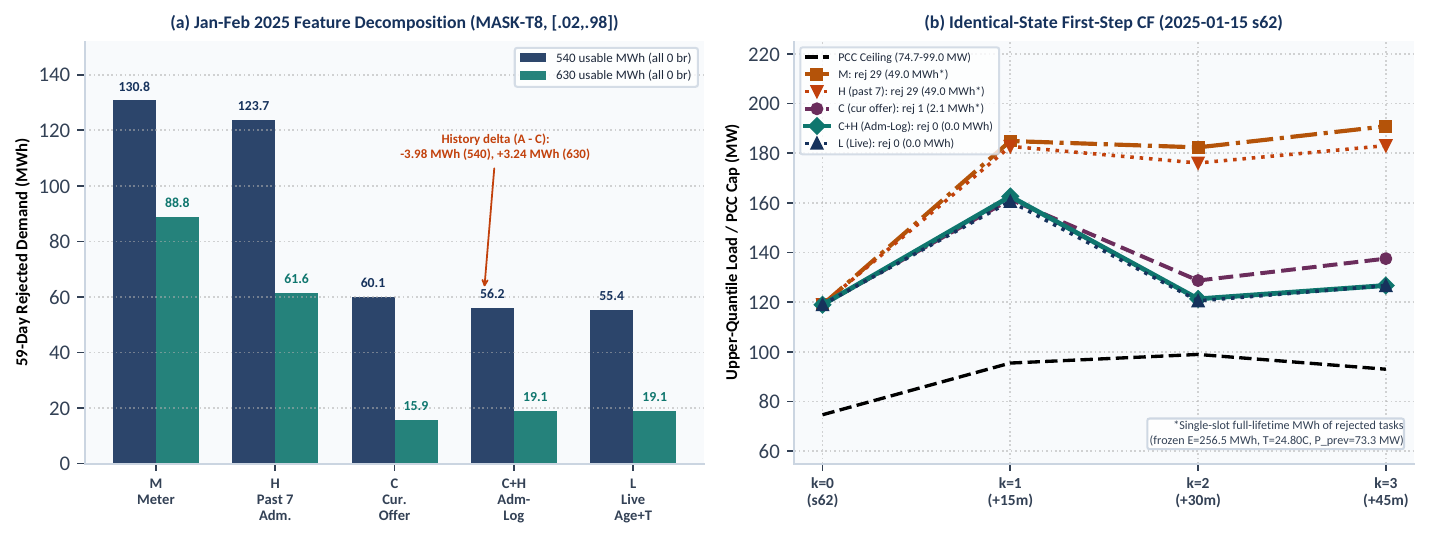}
\caption{\textbf{(a)}~Five-arm shedding decomposition on Jan--Feb~2025 ($c{=}0.40$, post-hoc fixed $[0.02,0.98]$, all $0$ breaches; exact deltas in Table~\ref{tab:main_decomp}). \textbf{(b)}~Identical-state first-step counterfactual on $2025\text{-}01\text{-}15$ slot~$62$ (frozen $E{=}256.5$\,MWh, $T{=}24.80^\circ$C, $P_{\text{prev}}{=}73.3$\,MW; separate from closed-loop entry state in Table~\ref{tab:worked}): $M$ and \texttt{Hist} reject all $29$ arriving jobs ($48.97$\,MWh full-lifetime rejected energy), \texttt{Current} rejects $1$ ($2.13$\,MWh), and $A$ and $L$ reject $0$.}
\Description{Two-panel figure showing five-arm M/Current/Hist/Adm-Log/Live shedding decomposition at 540 and 630 MWh in panel (a), and identical-state first-step forecast and shedding counterfactual on 2025-01-15 slot 62 in panel (b).}
\label{fig:events_bounds}
\end{figure*}

Replaying the exact same $45{,}527$ interactive jobs ($68.6$\,GWh) under \texttt{Long\_Dispersed} yields $0.0$\,MWh rejected demand and $0$ breaches at $450$\,MWh in JF25 ($21.1$\,MWh on \texttt{Short\_Uncorr}) vs.\ $136.6$--$181.5$\,MWh under \texttt{Long\_Clustered} (and $584$--$601$ vs.\ $994$--$1{,}155$\,MWh in JF26, Table~\ref{tab:kt3_3reg}); dispersing starts reduces both peak power and variance simultaneously.

\paragraph{Deployment Choice (Validation-Locked) and Extrapolation Failure.}
Under validation-locked risk bands on JF25 (Table~\ref{tab:frontier} Panel~A; prospective pass in Table~\ref{tab:prospective}), locked \texttt{Live} ($[0.10,0.90]$) reduces rejected lifetime demand relative to locked \texttt{Meter} ($[0.02,0.98]$) from $130.8$ to $63.0$\,MWh ($-67.7$\,MWh from unrounded $130.75$ and $63.03$\,MWh, $-51.8\%$) at $540$\,MWh and from $88.8$ to $44.3$\,MWh ($-44.5$\,MWh, $-50.1\%$) at $630$\,MWh ($47.2\%$ and $46.4\%$ below reselected $[0.02,0.98]$ \texttt{Shuffled-Tier}), while \texttt{Meter+Age} yields no gain. Across $59$ days, only five days differ ($3$ improved, $2$ worse), so paired moving-block bootstraps (seed $2026$, $5{,}000$ draws) span zero: at $540$\,MWh, MBB-3 $[-206.5,+43.5]$, MBB-5 $[-187.6,+25.5]$, LOO $-18.5$\,MWh; at $630$\,MWh, MBB-3 $[-164.8,+54.3]$, MBB-5 $[-146.4,+35.9]$, LOO $-0.66$\,MWh. Crucially, this validation-locked evaluation yields a sharp \textbf{negative generalization result} in the main tables: locked rankings reverse at $720$--$900$\,MWh ($44.3$ vs.\ $31.3$ and $4.5$\,MWh at $900$\,MWh), and \emph{every} Dec-2024 prospectively sized controller fails on the harsher Jan--Feb~2026 holdout up to $1{,}080$\,MWh (Tables~\ref{tab:prospective}--\ref{tab:frontier} Panel~B). Post-hoc re-selection of capacity, risk band, or advance-notice horizon cannot rescue this prospective failure; it establishes an explicit extrapolation boundary rather than prospective BESS capacity savings.

\begin{table*}[t]
\centering
\caption{Pre-locked unseen-seed paired replication under frozen $[0.02,0.98]$ (\texttt{MASK-T8}, $c{=}0.40$, $H{=}12$, causal grid forecasts, $120$ runs, $0$ solver failures; all pairs reported unconditionally). Top: $10$ unseen Jan--Feb~2025 seeds ($3101$--$3110$, fixed-grid/weather workload replication). Bottom: $5$ separate out-of-time Dec~2025 seeds ($4101$--$4105$, $31$\,d, never pooled with JF25). All physical breaches are ramp breaches ($0$ PCC, $0$ thermal, $0$ IT); Dec~2025 $0/5$ PASS reflects negative interactive margins. \texttt{A$-$C} lists mean (median; sign count $-/0/+$); no equivalence bound is imposed.}
\label{tab:p1a_rep}
\footnotesize
\resizebox{\textwidth}{!}{%
\begin{tabular}{@{}lrrrrrlll@{}}
\toprule
\textbf{Panel (Period, Unseen Seeds)} & \textbf{MWh} & \textbf{PASS ($M/C/A/L$)} & \textbf{Br ($M/C/A/L$)} & \textbf{Med.\ Mrg ($M/C/A/L$)} & \textbf{Mean Rej.\ ($M/C/A/L$)} & \textbf{Paired $A{-}C$ MWh} & \textbf{$A{-}L$ MWh} & \textbf{$A{-}M$ Rej / $\Delta$Mrg} \\
\midrule
\TablePoneARows
\bottomrule
\end{tabular}}
\end{table*}

\paragraph{Mechanism Decomposition (Single-Seed Retrospective Common Band).}
Post-hoc fixed-band diagnostics on original seed~$301$ under shared $[0.02,0.98]$ (\texttt{MASK-T8}, Tables~\ref{tab:fixed_band}--\ref{tab:main_decomp}, Figure~\ref{fig:events_bounds}(a), Appendix~\ref{app:jf25}) remove the band mismatch: $A$ (\texttt{Adm-Log}) improves on $4/4$ differing days ($-74.6$\,MWh, MBB-3 $[-161.3,-3.3]$ at $540$\,MWh; $-69.7$\,MWh, $[-161.6,-3.3]$ at $630$\,MWh), lowers cost slightly ($-20.7$ and $-26.6$\,kAUD), and raises BESS cycling by $+0.8\%$ relative to $M$ ($29.29{\to}29.51$ and $28.13{\to}28.36$ equivalent full cycles); these retrospective CIs do not replace the locked primary intervals. On this single workload, decomposing $A$ into \texttt{Current} and \texttt{Hist} (Table~\ref{tab:main_decomp}) made current tier-resolved offers appear to capture most of the reduction ($130.8{\to}60.1$\,MWh at $540$\,MWh; $88.8{\to}15.9$\,MWh at $630$\,MWh), while adding seven slots of admission history changed sign ($-3.98$\,MWh at $540$\,MWh; $+3.24$\,MWh at $630$\,MWh; \texttt{Hist} alone incurred $2$--$3$ breaches under $[0.10,0.90]$). (Table~\ref{tab:fixed_band}'s $56.2$\,MWh uses \texttt{MASK-T8} $t{\ge}8$, distinct from Table~\ref{tab:app_boundary}'s \texttt{MASK-T12} $t{\ge}12$ clean baseline of $55.4$\,MWh.) On the identical-state $2025\text{-}01\text{-}15$ slot~$62$ snapshot (Figure~\ref{fig:events_bounds}(b), Table~\ref{tab:worked}), $M$/\texttt{Hist}/\texttt{Current}/$A$/$L$ admit $0/0/28/29/29$ of $29$ short tasks ($48.97$\,MWh single-slot rejected demand vs.\ $20.3$\,MWh whole-day net difference in Table~\ref{tab:app_5day}).

\paragraph{Pre-Locked Unseen-Seed Replication, History-Length Law, and Calibrated Hardware Bridge.}
Because the single-seed decomposition above was retrospective, we pre-locked the $[0.02,0.98]$ risk band, capacities ($540, 630$\,MWh), forecaster, failure rules, and analysis script before generating two strictly separate sets of unseen synthetic workloads ($120$ runs, $0$ solver failures; all pairs reported unconditionally in Table~\ref{tab:p1a_rep}): $10$ unseen Jan--Feb~2025 seeds ($3101$--$3110$, fixed historical grid/weather workload replication) and $5$ unseen Dec~2025 seeds ($4101$--$4105$, separate $31$-day out-of-time period, never pooled with Jan--Feb~2025 as independent summers). Three findings emerge:
(1)~every physical violation across all $120$ runs is a ramp breach ($0$ PCC, $0$ thermal, $0$ IT, $0$ solver timeouts): partitioning all $120$ runs gives $41$ PASS, $38$ ramp-only failures, $31$ interactive-margin-only failures, and $10$ combined ramp-and-margin failures ($5$--$6/10$ pass on Jan--Feb~2025; $0/5$ pass on Dec~2025 due to negative interactive margins, though \texttt{Live} [$0$ br] and \texttt{Adm-Log} [$1$ br] cut ramp breaches below \texttt{Meter} and \texttt{Current} [$2$ each]). Mean terminal BESS SoC is identical across all four interfaces ($432.9$--$433.3$\,MWh, $\min 300.0$\,MWh), ruling out terminal battery-draining illusions;
(2)~the single-seed impression that \texttt{Current} alone sufficed did \emph{not} replicate---\texttt{Adm-Log} reduced rejected demand below \texttt{Current} in $8/10$ Jan--Feb~2025 pairs ($-29.0$ and $-27.2$\,MWh mean, $95\%$ CIs $[-51.0,-6.9]$ and $[-47.7,-9.8]$) and in $5/5$ ($-34.5$\,MWh) and $4/5$ ($-20.6$\,MWh) Dec~2025 pairs. Across all four unseen panels, the mean paired difference in rejected lifetime demand (\texttt{Adm-Log} $-$ \texttt{Live}) spans $-3.41$ to $+1.21$\,MWh (medians $-1.04$ to $0.00$\,MWh), with worst-case single-seed absolute gap $16.41$\,MWh (Dec~2025 $630$\,MWh, seed~$4104$; $13.24$\,MWh on JF25 $540$\,MWh) and $1/30$ binary PASS disagreement (seed~$3101$ at JF25 $540$\,MWh: \texttt{Adm-Log} PASS vs.\ \texttt{Live} FAIL)---quantifying un-admitted demand difference directly rather than claiming facility energy savings or statistical equivalence; and
(3)~the single-seed rejected-MWh drop below \texttt{Meter} also reversed---\texttt{Adm-Log} improved task-count margins in $7/10$ ($540$\,MWh, $+6.3$t, PASS $6/10$ vs.\ $5/10$), $6/10$ ($630$\,MWh, $+4.9$t), and $5/5$ Dec~2025 pairs ($+12.4, +7.6$t) yet rejected \emph{more} lifetime demand on average ($+38.7, +29.3$\,MWh in Jan--Feb~2025; $+10.3, +10.0$\,MWh in Dec~2025), independently confirming task-count vs.\ demand divergence on unseen workloads.

\begin{figure*}[t]
\centering
\includegraphics[width=0.94\textwidth]{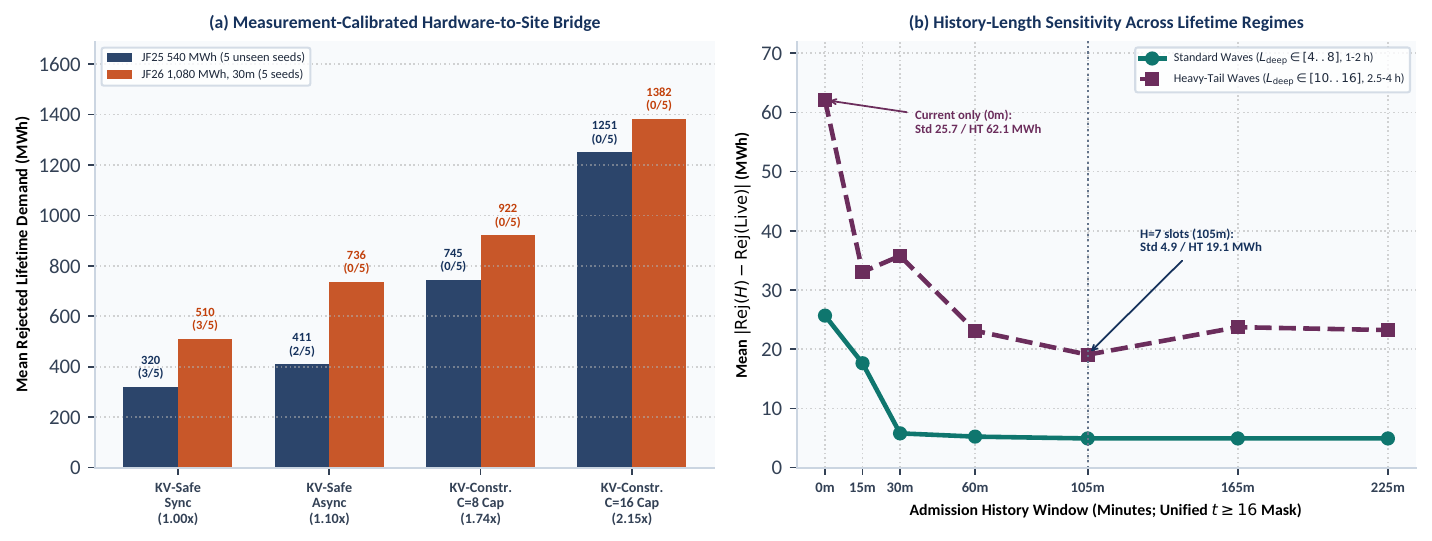}
\caption{\textbf{(a)}~Measurement-calibrated hardware-to-site bridge ($5$ seeds/period, \texttt{Adm-Log} $[0.02,0.98]$, bars = mean rejected demand, labels = joint PASS; full metrics in Table~\ref{tab:app_bridge}): measured H800 async ($1.10\times$) and KV-cliff ($1.74\times, 2.15\times$) overheads erase site PASS rates and multiply rejected demand $2.7$--$3.9\times$. \textbf{(b)}~Unified $t{\ge}16$ history-length ablation across standard ($L{\le}8$) and heavy-tail ($L{\le}16$) regimes ($5$ unseen 2025 seeds): $30$--$105$\,min of admission history closes most of the gap to live telemetry even under $4$\,h heavy tails, with diminishing returns beyond $105$\,min.}
\Description{Two-panel site figure showing measurement-calibrated hardware-to-site bridge rejected demand and pass collapse in panel (a), and mean absolute gap to live telemetry versus admission history window across standard and heavy-tail regimes in panel (b).}
\label{fig:bridge_history}
\end{figure*}

To test whether the $7$-slot history window merely matched $L_{\text{deep}} \le 8$, we ran an \textbf{empirical history-window sensitivity} sweep ($t{\ge}16$, $H_{\text{hist}} \in \{0, 1, 2, 4, 7, 11, 15\}$ slots $=0$--$225$\,min) on $5$ unseen Jan--Feb~2025 seeds across standard ($L_{\text{deep}} \in [4..8]$) and heavy-tail ($25\%$ deep extended to $L \in [10..16]$, $4$\,h) regimes ($90$ runs; Figure~\ref{fig:bridge_history}(b)). Distinguishing signed mean gap from absolute error is essential: while mean signed gaps remain small, mean absolute gap $|\mathrm{Rej}(H){-}\mathrm{Rej}(\mathrm{Live})|$ drops from $25.7{\to}4.9$\,MWh on standard waves and from $62.1{\to}19.1$\,MWh on $4$\,h heavy-tail waves at $H_{\text{hist}}{=}7$ ($105$\,min), then rises slightly at $165$--$225$\,min ($23.7, 23.2$\,MWh) due to survival-decay variance. Thus, $1$--$2$\,h logs shrink most of the error on these synthetic regimes, yet a $19.1$\,MWh heavy-tail MAE remains nontrivial; declaring \texttt{Adm-Log} interchangeable with \texttt{Live} requires specifying an application-dependent demand and pass-disagreement tolerance first.

\begin{figure*}[t]
\centering
\includegraphics[width=0.94\textwidth]{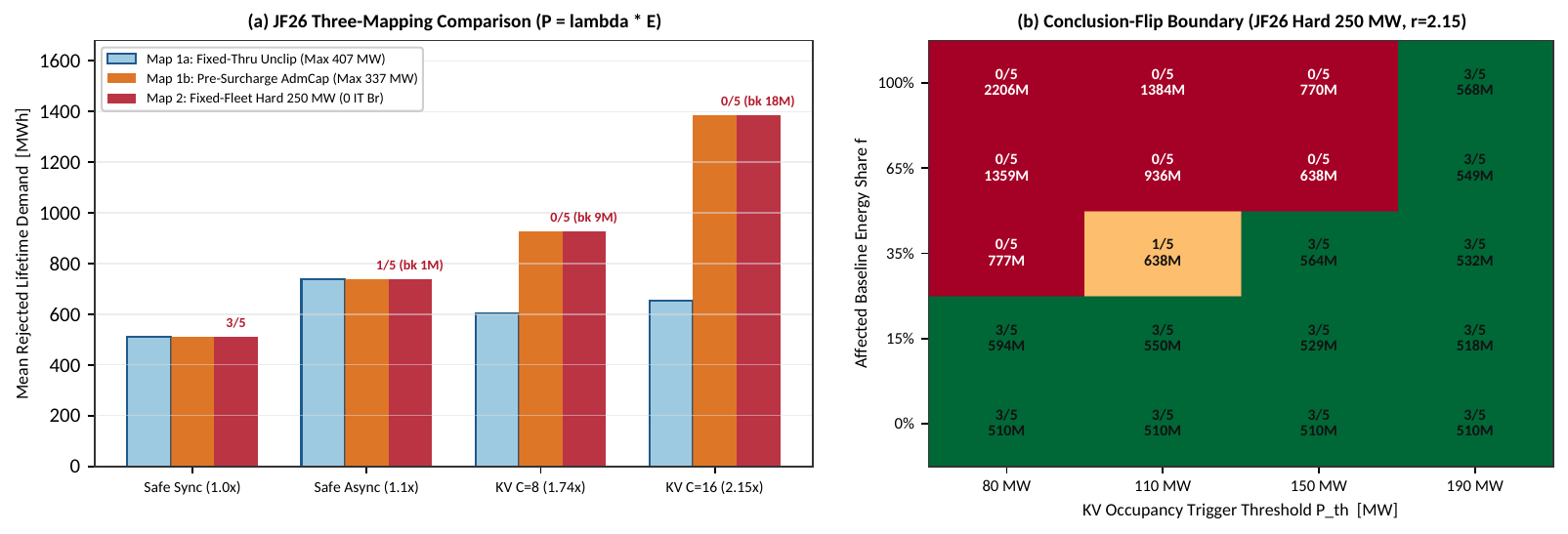}
\caption{Hardware-to-site $P{=}\lambda E$ dimensional audit (JF26 $1{,}080$\,MWh, $k{=}2$, $5$ seeds; full two-period ledger in Table~\ref{tab:app_bridge}). \textbf{(a)}~Side-by-side comparison of \texttt{M1a} Fixed-Throughput Unclipped (required capacity $407$\,MW), \texttt{M1b} Pre-Surcharge Shiftable AdmCap (max $337$\,MW), and primary \texttt{M2} Fixed-Fleet Hard-$250$\,MW ($0$ IT breaches, $9$--$18$\,MWh peak backlog): all three collapse to $0/5$ PASS under $1.74\times$--$2.15\times$ KV cliffs. \textbf{(b)}~\texttt{M3} 2D conclusion-flip boundary under \texttt{M2} ($r{=}2.15$, $100$ replays): PASS holds at $3/5$ for $f{\le}0.15$ or $P_{\text{th}}{\ge}190$\,MW and collapses once $f{\ge}0.35$ at $P_{\text{th}}{\le}110$\,MW.}
\Description{Two-panel hardware-to-site bridge figure comparing mappings M1a, M1b, and M2 in panel (a) and the M3 2D heatmap of JF26 pass counts across affected energy share f and threshold P_th in panel (b).}
\label{fig:v11_p03}
\end{figure*}

\paragraph{Four Explicit Hardware-to-Site Mappings (\texttt{M1a}--\texttt{M3}, $P{=}\lambda E$), Cap Forensics, and Flip Boundary.}
Multiplying a server energy ratio $r{=}E_{\text{cliff}}/E_{\text{safe}}$ directly into site MW carries a dimensional assumption: under steady-state balance $P = \lambda E$ (with completion rate $\lambda$ in cohorts/slot and energy $E$ in MWh/cohort on one consistent metering boundary), higher $E$ increases power only if throughput $\lambda$ is maintained by adding fleet hardware; on a fixed fleet, it stretches service time and accumulates backlog instead. We therefore standardize four explicit mappings on the same arrival traces ($5$ unseen JF25 seeds at $540$\,MWh and $5$ JF26 seeds at $1{,}080$\,MWh, $k{=}2$; Figure~\ref{fig:v11_p03}, Appendix Table~\ref{tab:app_bridge}), adopting \textbf{\texttt{M2} (Fixed-Fleet Hard-$250$\,MW)} as our primary operational site scenario:
(\textbf{\texttt{M2}, Primary})~\textbf{Fixed-Fleet Hard-$250$\,MW (Queue-Stretching)} enforces a strict physical $250.0$\,MW fleet ceiling (\textbf{$0.0$ IT nameplate breaches} by construction) by pushing excess work $(P_{\text{needed}}{-}250)\Delta t$ into a GPU execution backlog drained in subsequent slots (because the cohort simulator logs slot admissions rather than per-request end-to-end completion timestamps, passes reflect \emph{admission feasibility} alongside explicit backlog/stretch counts). For the mild $1.10\times$ async penalty on JF25, \texttt{M2} eliminates IT breaches and raises PASS ($2/5{\to}4/5$, $0.5$\,MWh peak backlog across $1.4$ slots); yet under the $1.74\times$ and $2.15\times$ KV cliffs, \emph{both} periods still collapse to $0/5$ PASS with $9.4$--$22.0$\,MWh peak backlog across $36.0$--$74.6$ stretched slots ($2{,}896$--$6{,}112$ delayed cohort-slots) and $748$--$1{,}384$\,MWh rejected demand.
(\textbf{\texttt{M1a}})~\textbf{Fixed-Throughput Unclipped} holds $\lambda$ constant and reports \emph{required nameplate capacity} (not measured site peak): crossing the $2.15\times$ KV cliff requires $404.7$--$407.2$\,MW ($1.62$--$1.63\times$ installed capacity) and drives $170.6$--$199.8$ breaches/seed ($0/5$ PASS).
(\textbf{\texttt{M1b}})~\textbf{Pre-Surcharge Shiftable Admission Cap (Cap Forensics)} traces why our earlier admission-capped run still reached $354.5$\,MW (JF25 $\tau{=}4{,}639$) and $336.9$\,MW (JF26 $\tau{=}508$): at JF25 $\tau{=}4{,}639$, in-flight base load ($110.61$\,MW) plus newly admitted interactive load ($21.48$\,MW) obeyed the post-surcharge cap ($157.49 \le 250$\,MW), after which discrete shiftable admission admitted $91.62$\,MW against linear pre-surcharge headroom ($157.49{+}91.62{=}249.11 \le 250$\,MW), pushing post-admission base to $223.71$\,MW and adding $+130.77$\,MW of recomputation surcharge ($354.48$\,MW actual IT, $+104.48$\,MW excess).
(\textbf{\texttt{M3}})~\textbf{Partial-Share Recomputation ($1{+}f(r{-}1)$) Flip Boundary} replays \texttt{M2} across $100$ JF26 runs sweeping affected baseline energy share $f \in [0,1]$ (energy share, not task-count share) and trigger threshold $P_{\text{th}} \in [80,190]$\,MW (Figure~\ref{fig:v11_p03}(b)): site PASS holds at $3/5$ whenever $f{\le}0.15$ or $P_{\text{th}}{\ge}190$\,MW ($518$--$594$\,MWh) and collapses to $1/5{\to}0/5$ once $f{\ge}0.35$ at $P_{\text{th}}{\le}110$\,MW (or $f{\ge}0.65$ at $150$\,MW).

\subsection{2026 Failure Mechanism and Joint Exogenous Notice}

\begin{figure*}[t]
\centering
\includegraphics[width=0.94\textwidth]{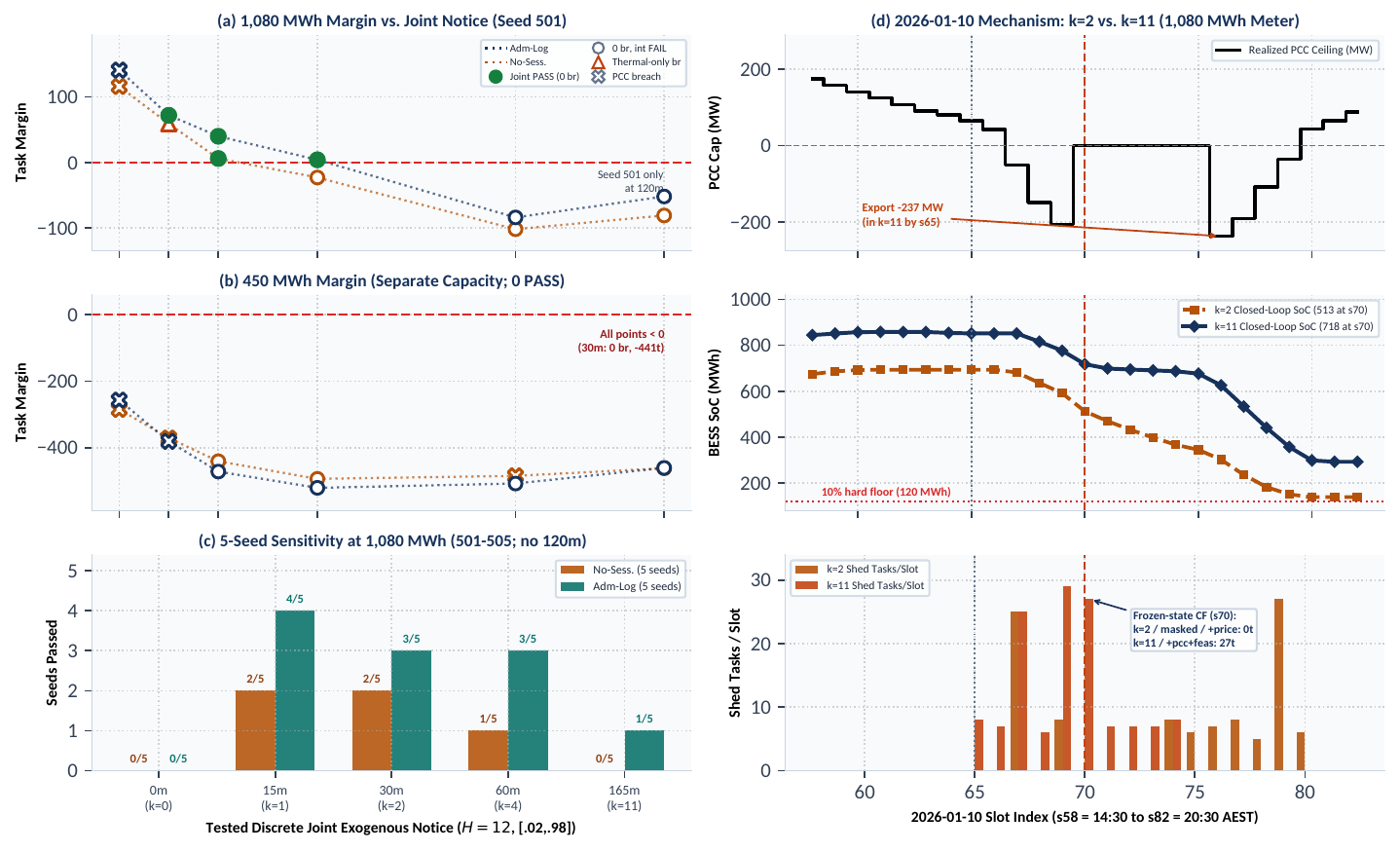}
\caption{\textbf{(a--c)}~Jan--Feb~2026 interactive task margin ($N_{\text{adm}}{-}\lceil 0.995\,N_{\text{off}}\rceil$) at discrete tested horizons of \emph{joint exogenous notice} (realized PCC bounds with $0$\,MW OPF surrogate, spot price, and ambient temperature for $1..k$ steps; $H{=}12$, $[0.02,0.98]$, $c{=}0.40$). Solid green circles denote Joint \textbf{PASS}; shapes distinguish zero breaches, thermal-only breaches ($15$\,min \texttt{Meter}: $0.021^\circ$C), and PCC breaches. \textbf{(a)}~$1{,}080$\,MWh (seed~$501$; $120$\,min evaluated on seed~$501$ only, not interpolated into a five-seed curve). \textbf{(b)}~$450$\,MWh (strictly separate; no tested $k{\le}11$ passes; $\ValMrgFourFiftyMeterKTwo$ at $30$\,min). \textbf{(c)}~Five-seed sensitivity at $1{,}080$\,MWh (seeds $501$--$505$; $k{\in}\{0,1,2,4,11\}$). \textbf{(d)}~$2026\text{-}01\text{-}10$ $\pm 12$-slot mechanism ($1{,}080$\,MWh \texttt{Meter}, seed~$501$): the $+205$\,MWh entry SoC difference at $s70$ ($718$ vs.\ $513$\,MWh) is natural closed-loop trajectory divergence; freezing either trajectory's $s70$ state separately gives $0$ rejected tasks for $k{=}2$, masked $k{=}11$, and $+$\texttt{price}[$3..11$] vs.\ $27$ for $k{=}11$ and $+$\texttt{pcc+feas}[$3..11$].}
\Description{Six-panel two-column figure showing 1,080 MWh and 450 MWh integer interactive task margins and five-seed pass counts against discrete joint exogenous notice on the left, and the 2026-01-10 slot 58 to 82 PCC ceiling, natural closed-loop SoC, and rejected-task mechanism on the right.}
\label{fig:nested_2026}
\end{figure*}

\paragraph{Recovery-Slot Failure Mechanism (Actuator vs.\ Scoring vs.\ Feasible Region).}
On Jan--Feb~2026 (Table~\ref{tab:frontier} Panel~B, Table~\ref{tab:fixed_band}), no validation-tuned arm passes up to $1{,}080$\,MWh. Separating three distinct layers explains why an unscored $0{\to}1$ OPF recovery ramp still causes a scored breach:
(i)~\emph{Actuator constraint}: during $\texttt{feas}{=}0$ the plant tracks the $0$\,MW surrogate ceiling, and on $0{\to}1$ recovery the MILP/BMS actuator still enforces the $150$\,MW ramp cap;
(ii)~\emph{Contract scoring}: Table~\ref{tab:trans_rules} exempts $0{\to}1$ from ramp scoring, yet \emph{does} score the upper-PCC ceiling; and
(iii)~\emph{Physical feasible region}: on $2026\text{-}01\text{-}10$ s$76$, starting from $P_{\text{PCC}}(\tau{-}1){=}0.0$\,MW restricts export to $-150.0$\,MW against a scored ceiling of $-236.9$\,MW---an empty feasible interval ($\text{lo}_f{=}{-}150{>}\text{hi}_f{=}{-}236.9$) skipping BMS clipping before mandatory heatwave cooling adds $+16.5$\,MW to hold $T_{\text{in}}{=}26.00^\circ$C, producing the $103.4$\,MW scored upper-PCC breach. Reconstructing causal $[0.02,0.98]$ breaches separately by capacity (Appendix~\ref{app:jf26}): at $1{,}080$\,MWh, all three shared upper-PCC breaches occur on $0{\to}1$ recovery slots ($01\text{-}08$ s$74$, $01\text{-}10$ s$76$, $02\text{-}11$ s$75$; \texttt{Meter} excesses $69.6, 103.4, 30.7$\,MW); at $450$\,MWh, those three slots yield excesses of $61.0, 103.4, 24.7$\,MW plus a fourth breach on $02\text{-}11$ s$78$ (BESS hits its $50.0$\,MWh floor, excesses $27.5/44.1/41.4$\,MW), and $A$ adds a $0.093^\circ$C thermal breach on $02\text{-}05$ s$38$. Table~\ref{tab:v12_r01} reports the full three-way $0{\to}1$ recovery sensitivity across all five seeds ($1{,}080$\,MWh, causal $k{=}0$; recalling that $\texttt{feas}{=}0$ is a DC-OPF infeasibility status, not a physical grid outage): aligning scoring to also penalize $0{\to}1$ ramps matches the default ($0/5$ PASS across all three arms) because the actuator already holds the ramp cap and pushes the deficit into upper-PCC excess, whereas exempting the $0{\to}1$ actuator ramp (\texttt{CFG-R01}) lifts \texttt{Meter} to $4/5$ and \texttt{Live} to $3/5$ while leaving \texttt{Adm-Log} at $1/5$.

\begin{table}[t]
\centering
\caption{Three-way $0{\to}1$ OPF-recovery sensitivity ($1{,}080$\,MWh, causal $k{=}0$, $5$ JF26 seeds, $45$ runs): compares default (actuator ramp on, ramp unscored), actuator-exempt (\texttt{CFG-R01}), and scoring-aligned ($0{\to}1$ ramp scored).}
\label{tab:v12_r01}
\footnotesize
\resizebox{\columnwidth}{!}{%
\begin{tabular}{@{}llccccc@{}}
\toprule
\textbf{$0{\to}1$ Recovery Rule} & \textbf{Arm} & \textbf{PASS} & \textbf{PCC} & \textbf{Rmp} & \textbf{Th} & \textbf{Med.\ Mrg} \\
\midrule
\TableVtwelveRzeroOneRows
\bottomrule
\end{tabular}}
\end{table}

\paragraph{Operational $30$\,min Grid-Notice Baseline (\texttt{PCC-Only}) vs.\ Joint-Notice Information-Interaction Stress Test.}
Because \emph{joint exogenous notice} simultaneously reveals future PCC bounds (with OPF infeasibility via the $0$\,MW surrogate), spot prices, and ambient temperatures---and must never be abbreviated as a grid curtailment notice alone---we evaluate all four factors at the \emph{same} $30$\,min horizon ($k{=}2$, $1{,}080$\,MWh, all $5$ seeds $501$--$505$; Table~\ref{tab:v11_30min}), avoiding any extrapolation from the $165$\,min counterfactual below. At $30$\,min, \texttt{Price-only} and \texttt{Temp-only} remain $0/5$ PASS ($2.6$--$2.8$ PCC breaches). By contrast, \textbf{\texttt{PCC-only} serves as our primary operational grid-notice baseline}: it achieves $3/5$ PASS for \emph{both} \texttt{Meter} ($370.8$\,MWh, median margin $+31$) and \texttt{Adm-Log} ($353.5$\,MWh, $+59$) with $0$ breaches. Adding future price and temperature trajectories in the \textbf{joint-notice information-interaction stress test} keeps \texttt{Adm-Log} at the exact same $3/5$ pass count yet inflates mean rejected lifetime demand from $353.5$ to $510.4$\,MWh ($+156.9$\,MWh; \texttt{Meter} drops $3/5{\to}2/5$ and $370.8{\to}479.5$\,MWh) because look-ahead price/temperature spikes trigger preemptive shedding!

\begin{table}[t]
\centering
\caption{Same-horizon $30$\,min ($k{=}2$) exogenous-notice factor decomposition across all five Jan--Feb~2026 seeds ($1{,}080$\,MWh, $[0.02,0.98]$, $50$ runs, $0$ solver failures). \texttt{PCC-only} eliminates all physical breaches and outperforms \texttt{Joint} notice on both interfaces.}
\label{tab:v11_30min}
\footnotesize
\resizebox{\columnwidth}{!}{%
\begin{tabular}{@{}llcrrc@{}}
\toprule
\textbf{Interface} & \textbf{Notice Input ($k{=}2$)} & \textbf{PASS (\texttt{[501..505]})} & \textbf{PCC / Th Br} & \textbf{Med.\ Mrg} & \textbf{Mean Rej.} \\
\midrule
\TableVelevenThirtyMinRows
\bottomrule
\end{tabular}}
\end{table}

Across the full discrete joint-notice sweep ($H{=}12$, $[0.02,0.98]$, Appendix Tables~\ref{tab:notice_inputs}--\ref{tab:app_2026}, Figure~\ref{fig:nested_2026}(a--c)), because 2025 varies workload reporting under causal forecasts while 2026 also varies exogenous notice, cross-year differences are not subtracted as a climate effect. On seed~$501$ at $1{,}080$\,MWh (threshold $45{,}679$ of $45{,}908$ tasks), $M$ passes only at the tested $30$\,min point ($\ValMrgMeterKTwo$ tasks), while $A$ passes at the tested $15$, $30$, and $60$\,min points ($\ValMrgAdmKOne, \ValMrgAdmKTwo, \ValMrgAdmKFour$ tasks; at $15$\,min, $M$ has $0$ PCC breaches and margin $\ValMrgMeterKOne$, failing solely on a $0.021^\circ$C thermal exceedance). At $120$\,min (seed~$501$ only: $\ValMrgMeterKEight, \ValMrgAdmKEight$) and $165$\,min ($\ValMrgMeterKEleven, \ValMrgAdmKEleven$), scored violations vanish yet interactive attainment fails. Across five synthetic workload seeds ($501$--$505$, sharing fixed real 2026 grid/weather; Table~\ref{tab:app_seeds}), pass counts at $0/15/30/60/165$\,min are $0/2/2/1/0$ (out of $5$) for $M$ and $0/4/3/3/1$ for $A$ (seed~$503$ passes at $165$\,min with $+3$ tasks). Pass-count gains were concentrated in two workloads: across all five shared settings, only seeds~$501$ and $503$ flipped from failure under $M$ to success under $A$, while seeds~$502, 504, 505$ had identical binary outcomes ($0$ $M$-only passes; Table~\ref{tab:app_seeds}). Removing seed~$503$ eliminated the gap at $30$ and $165$\,min, while at $15$ and $60$\,min at least one extra workload passed under every single-seed deletion---a five-seed sensitivity check, not a deployment-reliability estimate. Direction-only warnings leave $1$--$2$ PCC breaches across all $k$. At $450$\,MWh (evaluated separately; Figure~\ref{fig:nested_2026}(b)), $30$\,min achieves $0$ breaches but only $98.54\%$ attainment ($\ValMrgFourFiftyMeterKTwo$ tasks); full point foresight at $H{=}24/48$ (Table~\ref{tab:app_2026} Panel~C) alters both horizon and information class and is not part of the $H{=}12$ notice curve.

\paragraph{Identical-State Counterfactual on $2026\text{-}01\text{-}10$ Slot~$70$.}
To inspect why $165$\,min ($k{=}11$) rejects more tasks than $30$\,min ($k{=}2$) at $1{,}080$\,MWh ($M$, seed~$501$), we verify a single-step masking check (restoring causal $k{=}2$ forecasts for PCC bounds, $0$\,MW surrogate status, price, and temperature/EIR on steps $3..11$ reproduces $k{=}2$ with $0.000000$ diff on all six tested snapshots $\tau \in \{0, 737, 934\}$ from both trajectories, without claiming full-period trajectory equivalence) and run targeted one-factor swaps at the largest divergence slot ($2026\text{-}01\text{-}10$ s$70$, $\tau{=}934$; Figure~\ref{fig:nested_2026}(d)). In natural closed-loop replay, $k{=}11$ enters $s70$ with $+205$\,MWh \emph{higher} SoC ($717.9$ vs.\ $512.6$\,MWh), ruling out prior SoC depletion. Freezing the $k{=}11$ entry state ($717.9$\,MWh, $26.0^\circ$C), $k{=}2$, masked $k{=}11$, price-only, and temperature-only swaps on steps $3..11$ reject $0$ current-slot tasks ($\min\hat{E}{=}333.15$\,MWh for $k{=}2$/masked, $120.0$\,MWh for price-only, $310.63$\,MWh for temp-only); freezing the $k{=}2$ entry state ($512.6$\,MWh, $25.67^\circ$C), $k{=}2$, masked $k{=}11$, and price-only reject $0$ tasks while temp-only rejects $2$ tasks ($7.81$\,MWh). From either entry state, full $k{=}11$ and PCC+surrogate-only swaps reject all $27$ current-slot arrivals ($83.11$\,MW, $82.29$\,MWh full-lifetime) because the \emph{predicted future} SoC trajectory reaches the $120.0$\,MWh ($10\%$) physical lower bound at look-ahead step $k{=}11$ (not current depletion, and distinct from the $50\%$ soft reserve in Appendix~\ref{app:milp}: setting the soft reserve to $0\%$ leaves $s70$ unchanged at $27$ tasks, whereas relaxing the $10\%$ physical floor to $0\%$ cuts rejection to $8$ tasks). Full-$59$-day runs confirm distinct configurations (Appendix Table~\ref{tab:app_2026}): PCC+surrogate-only yields $0$ breaches and $-100$ tasks ($508.2$\,MWh), price-only yields $+130$ tasks ($113.2$\,MWh) with $4$ PCC breaches, and joint $165$\,min yields $\ValMrgMeterKEleven$ tasks ($518.6$\,MWh). This single-step counterfactual explains the $s70$ decision without claiming perfect foresight caused every rejection across the $59$-day replay.

\subsection{Admission Counts vs.\ Rejected Lifetime Energy Demand}
Let $A$ denote interactive cohorts admitted only by the new policy (\texttt{Adm-Log}) and $B$ those admitted only by the baseline (\texttt{Meter}); shared cohorts cancel identically. Net admission change is $|A|{-}|B|$ and net rejected-demand change is $E(B){-}E(A)$. Whenever $A, B \neq \emptyset$, admitting \emph{more} cohorts while rejecting \emph{more} lifetime demand holds if and only if
\begin{equation}
\label{eq:reversal}
1 < \frac{|A|}{|B|} < \frac{\bar{E}(B)}{\bar{E}(A)},
\end{equation}
where $\bar{E}(S) = E(S)/|S|$ is mean full-lifetime cohort energy (requiring no assumption that MWh equals customer utility).

\begin{figure*}[t]
\centering
\includegraphics[width=0.95\textwidth]{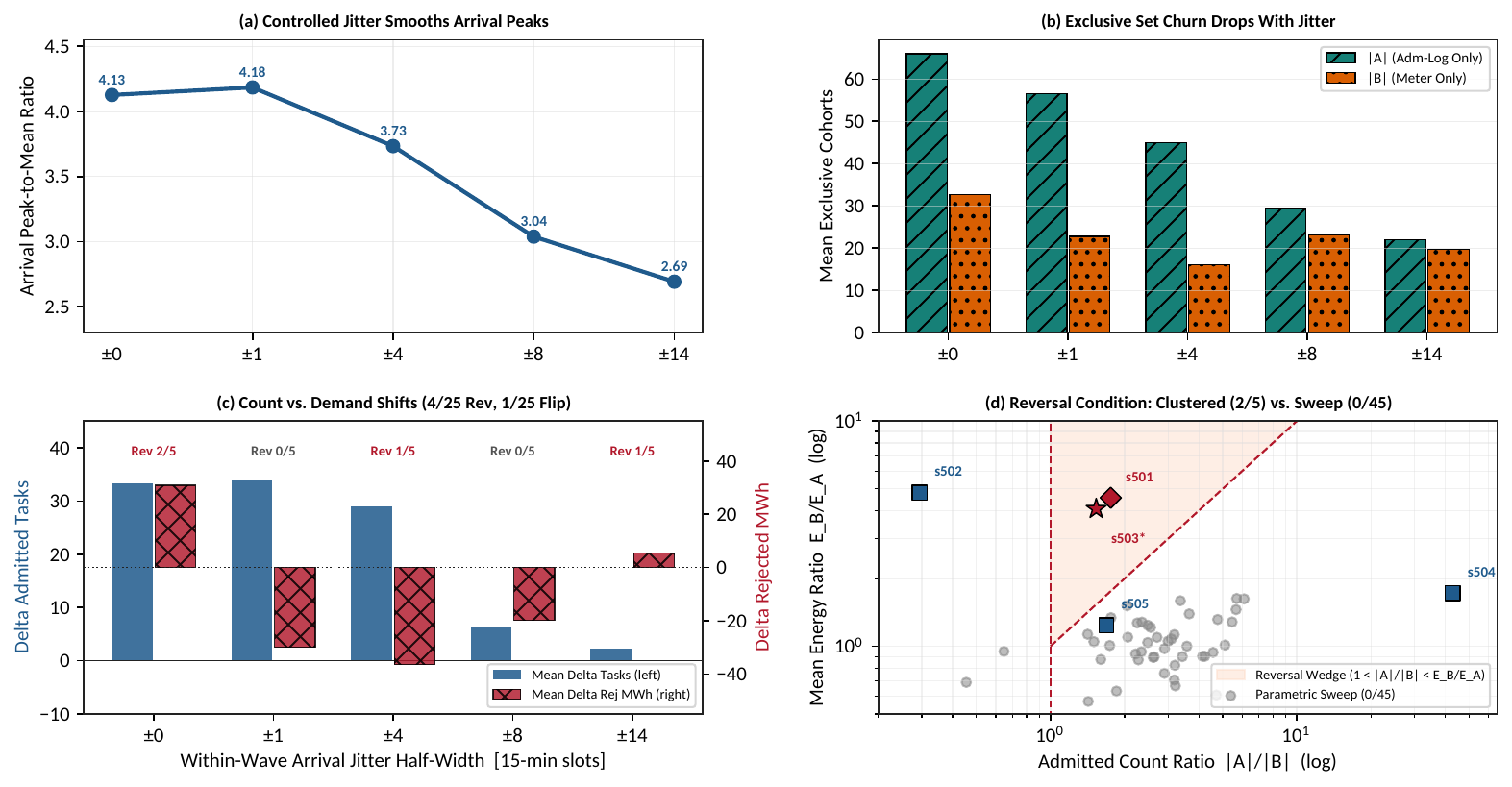}
\caption{Controlled arrival-jitter isolation and direction-reversal phase plane (JF26 $1{,}080$\,MWh, $k{=}2$, $5$ seeds). \textbf{(a--c)}~Fixing exact task IDs, lifetimes, powers, total demand, and tie-break keys while varying only arrival jitter $J \in \{0,1,4,8,14\}$ slots: peak-to-mean ratio falls $4.13{\to}2.69$, exclusive-set churn shrinks, and $4/25$ pairs reverse direction ($1/25$ contract flip, all at $J{=}0$). \textbf{(d)}~Exact reversal phase plane (Eq.~\eqref{eq:reversal}, shaded wedge $1 < |A|/|B| < \bar{E}(B)/\bar{E}(A)$): $2/5$ clustered JF26 seeds fall inside ($s501$, and $s503^*$ sole flip) vs.\ $0/45$ randomized parametric pairs ($1$ empty set omitted).}
\Description{Four-panel service audit figure showing arrival peak-to-mean ratio, exclusive set sizes |A| and |B|, delta tasks and delta rejected MWh with reversal counts across jitter widths 0 to 14 in panels (a-c), and the log-log direction-reversal wedge in panel (d).}
\label{fig:v12_jitter}
\end{figure*}

\begin{figure}[t]
\centering
\includegraphics[width=0.96\columnwidth]{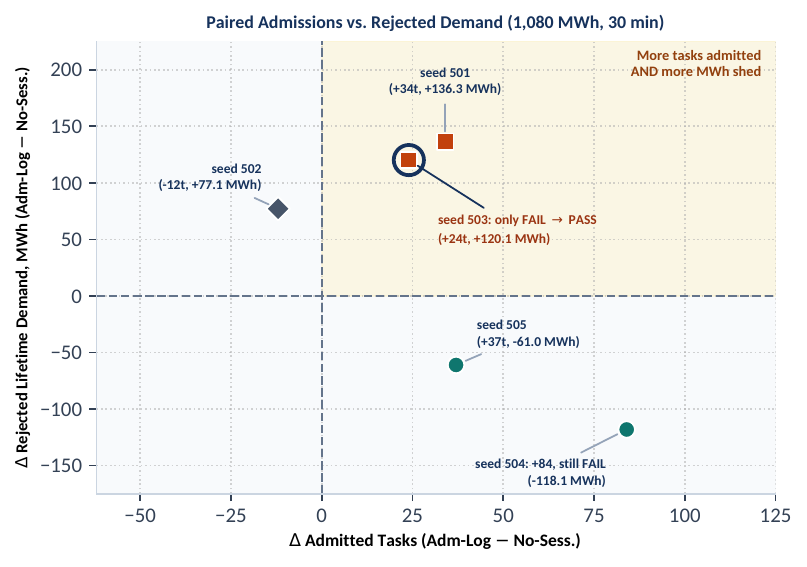}
\caption{Paired admission-count versus rejected lifetime energy demand differences ($A{-}M$) across all five seeds at $1{,}080$\,MWh, $30$\,min ($k{=}2$), linked directly to Table~\ref{tab:app_seeds}'s joint outcomes (\texttt{TTFFF}$\to$\texttt{TTTFF}). Positive horizontal values denote more admitted tasks; positive vertical values denote more full-lifetime energy demand of rejected tasks (not grid import, revenue, or accuracy). Ringed seed~$503$ is the sole \texttt{FAIL}$\to$\texttt{PASS} flip ($1/5$); seed~$504$ ($+84$, still $-25$ short) remains \texttt{FAIL}.}
\Description{Scatter plot of five workload seeds showing delta admitted tasks on the horizontal axis versus delta rejected lifetime energy demand in MWh on the vertical axis, with seeds 501 and 503 in the shaded upper-right quadrant, an outer ring on seed 503 labeled only FAIL to PASS, and seed 504 labeled +84 still FAIL.}
\label{fig:task_tradeoff}
\end{figure}

At $30$\,min of joint notice ($1{,}080$\,MWh, five paired clustered workloads; Tables~\ref{tab:app_seeds} and \ref{tab:app_task_diff}; Figures~\ref{fig:task_tradeoff} and \ref{fig:v12_jitter}(d)), admission logs improved task margin in $4/5$ pairs, satisfied the direction-reversal condition~\eqref{eq:reversal} in $2/5$ pairs (seed~$501$: $1 < 79/45{=}1.756 < 4.564$, $+34$ tasks / $+136.26$\,MWh; seed~$503$: $1 < 69/45{=}1.533 < 4.075$, $+24$ tasks / $+120.12$\,MWh), and flipped the binary joint contract in only $1/5$ pair. On that sole flipping pair (seed~$503$, where both arms had $0$ breaches and passed shiftable SLA at $99.86\%$ vs.\ $99.83\%$), shared cohorts cancel ($45{,}483$ both admitted, $161$ both rejected), leaving $B$ ($45$ cohorts $= 192.6$\,MWh, incl.\ $31$ deep at ${\approx}5.74$\,MWh/cohort) versus $A$ ($69$ short cohorts $= 72.5$\,MWh, ${\approx}1.05$\,MWh/cohort), moving interactive margin $-2{\to}+22$ ($+24$ cohorts) alongside $+120.12$\,MWh extra rejected lifetime demand ($192.6{-}72.5 \approx 120.1$\,MWh from one-decimal displays). Removing seed~$503$ leaves zero binary contract transitions among the remaining four pairs at $30$\,min (\texttt{TTFF} vs.\ \texttt{TTFF}), though continuous margins still shift ($+34, -12, +84, +37$).

To explain why clustered waves exhibited $2/5$ reversals while a $45$-pair randomized parametric sweep (varying deep share $\{5\%,15\%,30\%\}$ and lifetime contrast $\{2\times,4\times,6\times\}$) exhibited $0/45$ reversals ($3/45$ contract flips, $1/45$ empty set), we executed a \textbf{controlled arrival-jitter sweep} fixing exact task IDs, lifetimes, powers, tiers, total demand, grid trace, and within-slot tie-break order while shifting \emph{only} interactive arrival slots by $U[-J,+J]$ for $J \in \{0,1,4,8,14\}$ slots ($50$ replays; Figure~\ref{fig:v12_jitter}(a--c)). Smoothing arrival peaks (peak-to-mean ratio $4.13{\to}2.69$) reduces exclusive-set churn ($|A|\colon 66.0{\to}22.0$, $|B|\colon 32.6{\to}19.8$) and yields $4/25$ direction reversals overall ($2/5, 0/5, 1/5, 0/5, 1/5$) with $0/20$ contract flips for $J{\ge}1$. Seeing $2/5$ clustered reversals, $4/25$ controlled-jitter reversals, $1/5$ contract flip, and $0/45$ parametric reversals in one view establishes count--demand reversal strictly as a reproducible \emph{existence counterexample}, never a universal law. Rejected lifetime demand characterizes the composition of unserved work. It measures neither facility electricity savings nor customer utility.

Across all five paired workloads at $30$\,min (Table~\ref{tab:app_task_diff}; full per-seed breakdown including seed~$501$'s $+34$ tasks / $+136.26$\,MWh trade-off), paired differences ($A{-}M$) span $[+34, -12, +24, +84, +37]$ tasks (median paired $+34$, distinct from the $+24$ difference of marginal medians) and $[+136.26, +77.12, +120.12, -118.05, -61.02]$\,MWh (median paired $+77.12$\,MWh; marginal medians $521.2$ vs.\ $401.1$\,MWh). Throughout, rejected demand measures full-lifetime offered energy of un-admitted cohorts---not customer value, revenue, grid import, or completed accuracy.

\begin{figure*}[t]
\centering
\includegraphics[width=0.94\textwidth]{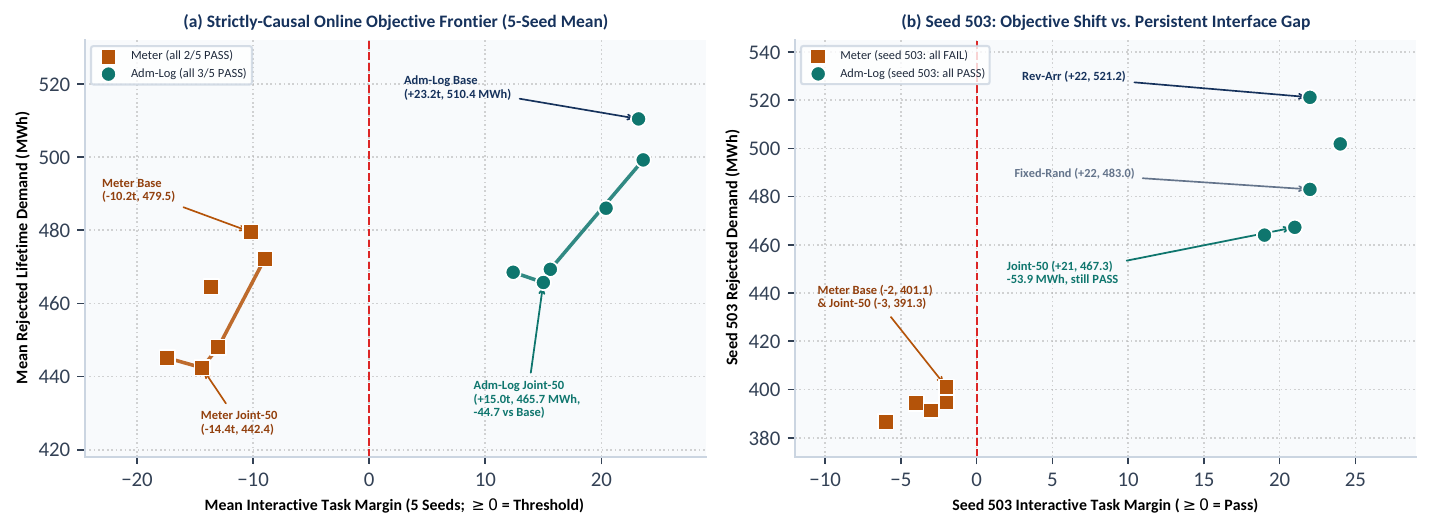}
\caption{Strictly-causal online multi-objective Pareto frontier on Jan--Feb~2026 ($1{,}080$\,MWh, $30$\,min notice, $0$ physical breaches across all $70$ runs; uses only slot-$0$ power and training survival $\hat{S}(k|0,b)$, never future lifetimes). \textbf{(a)}~Five-seed mean margin vs.\ rejected demand: \texttt{Adm-Log Joint-50} cuts five-seed mean rejected demand by $-44.7$\,MWh vs.\ \texttt{Adm-Log} baseline while keeping identical passing seeds (\texttt{TTTFF}: $501,502,503$; worst margin drop $-22$ on failing $s505$). \textbf{(b)}~Seed~$503$ alone: divergence persists under pre-fixed random ordering (\texttt{Fixed-Rand}); \texttt{Joint-50} cuts $s503$ rejected demand by $-53.9$\,MWh ($521.2{\to}467.3$\,MWh, margin $+22{\to}+21$), distinct from the $+120.12$\,MWh $A{-}M$ gap.}
\Description{Two-panel causal Pareto frontier showing five-seed mean task margin versus rejected demand for Meter and Adm-Log across seven causal objectives in panel (a), and seed 503 margin versus rejected demand in panel (b).}
\label{fig:causal_pareto}
\end{figure*}

\paragraph{Is the Trade-Off Caused by Arrival Order, Objective Choice, or Information?}
To disentangle within-slot ordering, optimization objective, and workload information without reading future lifetimes, we evaluate seven strictly causal within-slot shedding rules on all five 2026 workloads ($1{,}080$\,MWh, $30$\,min notice, $70$ runs, $0$ breaches; Figure~\ref{fig:causal_pareto}): baseline reverse-arrival order, a pre-fixed deterministic random permutation (order control), task-count-first (drop largest current-slot MW first), expected-demand-first (drop lowest training-expected MWh/MW tier first), and three weighted causal joint objectives (\texttt{Joint-75/50/25}). Three results separate the mechanisms:
(i)~under pre-fixed random ordering, the divergence persists cleanly (seed~$503$: $A$ still passes at $+22$ vs.\ $M$ failing at $-4$, admitting $+26$ more tasks while rejecting $+88.6$\,MWh more demand), ruling out a reverse-arrival artifact;
(ii)~varying the causal objective shifts each interface by $37$--$45$\,MWh along its frontier---notably, relative to the \texttt{Adm-Log} baseline ($510.4$\,MWh five-seed mean), \texttt{Adm-Log Joint-50} preserves the exact same passing seed set (\texttt{TTTFF} $\to$ \texttt{TTTFF}: seeds~$501, 502, 503$; \texttt{Meter} also stays \texttt{TTFFF} $\to$ \texttt{TTFFF} on $501, 502$) while cutting five-seed mean rejected demand by $-44.7$\,MWh ($510.4{\to}465.7$\,MWh, below \texttt{Meter} baseline's $479.5$\,MWh). Per-seed \texttt{Adm-Log} (\texttt{Joint-50} $-$ baseline) shifts $(\Delta\text{Mrg}, \Delta\text{Rej})$ are $s501\colon (-8, -53.9)$, $s502\colon (-3, -36.6)$, $s503\colon (-1, -53.9)$, $s504\colon (-7, -19.4)$, and $s505\colon (-22, -59.5)$ (worst margin drop $-22$ on already-failing $s505$; note that the five-seed mean $-44.7$\,MWh and single-seed $503$ $-53.9$\,MWh shifts are within-\texttt{Adm-Log} objective reductions, not directly subtracted from $s503$'s $+120.12$\,MWh $A{-}M$ contrast); yet
(iii)~even under identical \texttt{Joint-50} or expected-demand-first rules, \texttt{Adm-Log} remains at both higher task margins ($+15.0$ vs.\ $-14.4$ tasks) and higher rejected demand ($465.7$ vs.\ $442.4$\,MWh; seed~$503$: $467.3$ vs.\ $391.3$\,MWh) than \texttt{Meter}. Thus, both the admission objective and the interface-induced closed-loop trajectory shape the count-versus-demand frontier.

\subsection{Reproducible Audit Protocol (\texttt{v0.1}), Blind Action-Family Evaluation, and Probing Cost--Coverage Frontier}
\label{sec:e2e_gate}

To make our checks reusable independently of our own heuristics, we describe and validate an offline zero-GPU audit scorer (\texttt{audit\_benchmark\_v0.1/score.py}, Table~\ref{tab:audit_contract}) and evaluate both our $12$-action isolated example (\texttt{D01} $\to$ \texttt{T01/T02} + site) and a pre-registered \textbf{blind six-family unseen hardware test} (\texttt{V12\_BLIND\_ACTION\_FAMILY\_PROTOCOL.json}, SHA \texttt{34ddc97261714e2b}; \texttt{D02} $\to$ \texttt{B01/B02}), strictly separating the two tiers without pooling.

\paragraph{Offline Zero-GPU Scorer (\texttt{v0.1}), $11$ Automated Fixtures, and Negative Controls.}
Every hardware run executes four contiguous phases under identical arrivals and deadlines: pre-event quiescence, $4{\times}15$\,s power-event windows, a fixed post-event \emph{recovery window} ($15$\,s primary; $30, 60$\,s sensitivity to a common $120$\,s endpoint in \S\ref{sec:hil}), and final drain. Our offline scorer computes two separate power contracts---(i)~\emph{Absolute Cap} excess $\sum_w \max(0, P_w - C_w - \varepsilon)\Delta t_w$ (J) plus raw max overage and breach count, and (ii)~\emph{Relative Guaranteed Reduction} $D = \min_w (B_w - A_w)$ (W, negative values preserved) paired against a locked no-cap baseline $B_w$ on the exact same manifest---alongside unsigned recovery rebound energy $\sum_w \max(0, P_w - B_w)\Delta t_w$ (J), peak rebound power, full-cycle net energy delta, and completion/SLO. Its automated test suite (\texttt{test\_scorer\_fixtures.py}, $11/11$ passing) verifies first the hand-computed synthetic test vector (two $15$\,s windows, $B{=}300$\,W, cap $270$\,W, $\varepsilon{=}0$: A $[240,290]$\,W yields $D{=}10$\,W and $300$\,J excess; B $[265,265]$\,W yields $D{=}35$\,W and $0$\,J excess, while $+40$\,W over $30$\,s recovery yields $1{,}200$\,J rebound $>1{,}050$\,J event saving), plus exact-threshold equality, self-comparison ($0.000$), flagged counter wrap/reset, incomplete drain, zero-approval \texttt{NA}, empty exclusive difference sets, and hard errors on duplicate timestamps, cross-window missing samples, mismatched baseline windows, and unflagged negative energy jumps. On physical $2{\times}$ Ada negative controls (identical repeat of \texttt{B0\_short} on \texttt{T01}), repeat error is $0.36\%$ on J/agent ($370.8$ vs.\ $372.1$\,J), $-4.0$\,W on $D$, and $0.0$\,J on rebound.

\paragraph{Tier 1 ($12$ Selected Isolated Actions) vs.\ Tier 2 (Blind $6$ New Action Families).}
External ground truth uses implementation-agnostic scenario budgets on held-out manifests ($J/\text{ag} \le 1.35\times$ cost axis, $0$ unfinished, $15$\,s excess $\le 500$\,J, $16$\,s SLO $\ge 95\%$, $15$\,s recovery rebound $\le 250$\,J; plus site PASS $\ge 3/5$ and rejected demand $\le 495$\,MWh on Tier~1) requiring \emph{zero} KV telemetry for eligibility.
In \textbf{Tier~1} ($6$ physical dual-GPU Ada configs \texttt{H1}--\texttt{H6} $\times$ $2$ site objectives \texttt{Joint-50}/\texttt{Baseline}, dev \texttt{D01} $\to$ unseen \texttt{T01/T02}, $0$ preemptions; Appendix Table~\ref{tab:app_track2_actions}), each failure mode is isolated cleanly: \texttt{H1}--\texttt{H3} with \texttt{Joint-50} deliver $+52.4$ to $+57.3$\,W sustained over $60$\,s ($0.0$\,J excess, $25$--$47$\,J rebound); \texttt{H4} isolates Check~2 window failure ($1{,}834.3$\,J excess despite low $500$\,ms P95 and screen-negative $\rho{=}0.30$); \texttt{H5} isolates Check~3a recovery rebound ($0.0$\,J excess, $+76.3$\,W over $60$\,s, yet $536.7$\,J rebound and $+275.1$\,W peak spike); \texttt{Baseline} site admission isolates Check~3b demand budget ($3/5$ task-count PASS yet $510.4 > 495$\,MWh); and \texttt{H6} ($\rho{=}1.41$) collapses across every layer ($D{=}{-}186.4$\,W at $60$\,s, $8{,}947$\,J excess, $67.2\%$ SLO, $0/5$ site PASS).

In \textbf{Tier~2} (pre-registered \emph{unseen hardware action families} \texttt{N1}--\texttt{N6} on new manifests \texttt{D02} $\to$ \texttt{B01}/\texttt{B02} with $1.8$\,s tool wait, $27$ runs, $0$ preemptions; Appendix Table~\ref{tab:app_v12_blind}), we introduced six families absent from Tier~1: piecewise duty (\texttt{N1}), staged $0.50$ recovery (\texttt{N2}), mixed-prefix large pool (\texttt{N3}, $5{,}200$ tok/turn), mixed-prefix small pool (\texttt{N4}, $\rho{=}1.43$), piecewise high-duty window stress (\texttt{N5}), and immediate-release \texttt{H5} (\texttt{N6}).

\begin{figure*}[t]
\centering
\includegraphics[width=0.95\textwidth]{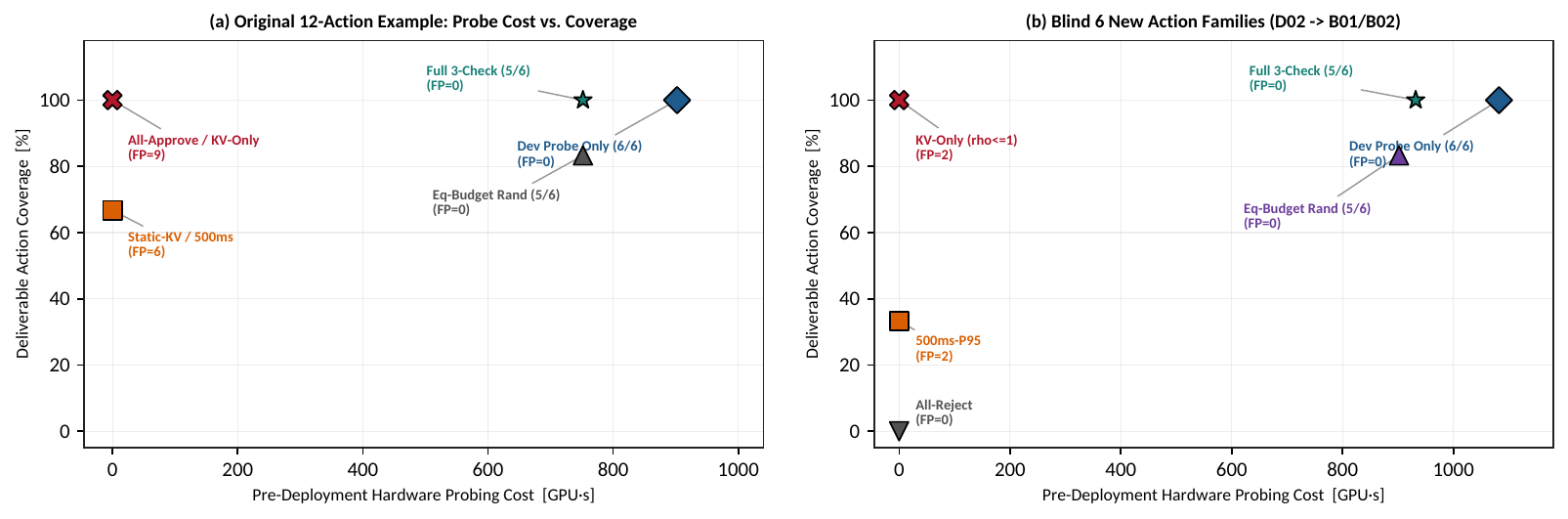}
\caption{Pre-deployment probing cost (\texttt{GPU$\cdot$s} $= 2\times$ dual-GPU wall-clock seconds) versus deliverable action coverage (false-approval count \texttt{FP} annotated on each point; exact fractions, wall-clock seconds, and \texttt{kJ} in Table~\ref{tab:v12_unified_audit}). \textbf{(a)}~Tier~1 ($12$ selected isolated actions, \texttt{D01} $\to$ \texttt{T01/T02}). \textbf{(b)}~Tier~2 ($6$ blind unseen hardware action families, \texttt{D02} $\to$ \texttt{B01/B02}, primary $15$\,s rebound budget): \texttt{Full 3-Check} matches \texttt{Dev Probe Only} ($0/3$ false approvals, $3/3$ coverage) while saving $150$\,GPU$\cdot$s ($32$--$33$\,kJ) and beating equal-budget random probing ($83.3\%$ coverage).}
\Description{Two-panel cost-coverage frontier plotting probing GPU-seconds on the x-axis against deliverable action coverage on the y-axis with false approval counts badged for Tier 1 in panel (a) and Tier 2 blind action families in panel (b).}
\label{fig:v12_cost_cov}
\end{figure*}

\begin{table*}[t]
\centering
\caption{Unified pre-deployment audit template separating Tier~1 ($12$ selected isolated example actions, \texttt{D01} $\to$ \texttt{T01/T02} + site) from Tier~2 ($6$ blind unseen hardware action families, \texttt{D02} $\to$ \texttt{B01/B02}, primary $15$\,s rebound budget $\le 250$\,J; full action ledgers in Tables~\ref{tab:app_track2_actions}--\ref{tab:app_v12_blind}). \texttt{FA / App} $= \text{FP}/(\text{TP}{+}\text{FP})$ (\texttt{NA} when $0$ approved); \texttt{Leak} $= \text{FP}/(\text{FP}{+}\text{TN})$; \texttt{Cov.} $= \text{TP}/(\text{TP}{+}\text{FN})$; \texttt{GPU$\cdot$s} $= 2\times$ dual-GPU wall-clock seconds.}
\label{tab:v12_unified_audit}
\footnotesize
\resizebox{\textwidth}{!}{%
\begin{tabular}{@{}llcccccccc@{}}
\toprule
\textbf{Evaluation Tier} & \textbf{Audit Policy} & \textbf{Fam.} & \textbf{App.} & \textbf{TP/FP/FN/TN} & \textbf{FA / App} & \textbf{Leak} & \textbf{Cov.} & \textbf{GPU$\cdot$s (Wall)} & \textbf{kJ} \\
\midrule
\TableVtwelveUnifiedAuditRows
\bottomrule
\end{tabular}}
\end{table*}

\paragraph{Probing Cost--Coverage Trade-Off, Statistical Discipline, and Honest Blind-Test Failure at $30$\,s.}
Figure~\ref{fig:v12_cost_cov} and Table~\ref{tab:v12_unified_audit} establish four disciplined conclusions:
(1)~\emph{Check~1 ($\rho_{\text{KV}}$) lowers probing cost rather than improving classification over full probing}: in both Tier~1 ($12$ actions) and Tier~2 ($6$ blind families, primary $15$\,s budget), \texttt{Dev Probe Only} (\texttt{Check 2+3}, probing $6/6$ configs) and \texttt{Full 3-Check Audit} (pre-screening out screen-positive \texttt{H6} or \texttt{N4}, probing $5/6$) achieve identical classification ($0/3$ false approvals among approvals, $0/9$ and $0/3$ leak, $3/3$ coverage), while Check~1 cuts probing cost from $902{\to}752$\,GPU$\cdot$s ($-31.9$\,kJ) on Tier~1 and from $1{,}082{\to}932$\,GPU$\cdot$s ($-33.4$\,kJ, $-24.9\%$) on Tier~2.
(2)~\emph{KV-guided pre-screening beats equal-budget random probing}: constraining random probe order to the exact same $5/6$-family budget (rejecting unprobed candidates, averaged over all $\binom{6}{5}{=}6$ subsets) maintains $0\%$ false approvals only by dropping expected deliverable coverage from $100.0\%$ to $83.3\%$ on both tiers. Meanwhile, \texttt{KV Screen Only} leaks $7/10$ ($70\%$) on Tier~1 and $2/5$ ($40\%$) on Tier~2 (\texttt{N3}, \texttt{N5}), and \texttt{500ms-P95} leaks $6/8$ and $2/3$. (On Tier~2's primary $15$\,s slice, a simple domain heuristic approving \texttt{short\_2k+KV\_Large} also scored $0/3$ at $0$\,GPU$\cdot$s, showing that lightweight empirical rules can rival probing when action families align with prior tiers.)
(3)~\emph{Honest blind-test failure under the $30$\,s recovery sensitivity}: extending the recovery budget check to $30$\,s ($\le 250$\,J) flips blind \texttt{B01/B02} truth for both \texttt{N2} ($276.1$\,J) and \texttt{N6} ($283.2$\,J) to \texttt{FAIL} (leaving only \texttt{N1} deliverable), causing both \texttt{Full 3-Check} (relying on one single dev manifest \texttt{D02}, where \texttt{N2/N6} measured $245.5/126.2$\,J) and the simple empirical rule to incur $2/3$ ($66.7\%$) false approvals---exposing directly that a $1$-manifest probe handles large-margin failures ($1{,}959$--$11{,}041$\,J) reliably but cannot safely separate near-threshold recovery cases without multi-manifest variance estimation.
(4)~\emph{Sample-size discipline}: passing $3/3$ approved actions ($0/3$ false approvals) certifies only that every approved action in this set passed external scoring---not a low deployment-wide error rate (even under idealized i.i.d.\ sampling, zero failures in $n{=}3$ yields a one-sided $95\%$ exact upper bound of $1{-}0.05^{1/3} \approx 63.2\%$, requiring $n{\ge}59$ zero-failure approvals for a $<5\%$ bound). Likewise, sweeping $27$ budget combinations on Tier~1 (where \texttt{Full 3-Check} maintained $0/3$--$0/8$ false approvals vs.\ $2/10$--$7/10$ for $\rho$-only) is a threshold sensitivity analysis on the same $12$ actions, not $27$ independent trials. Every headline claim is traced to raw SHA-256 hashes in \texttt{results\_ledgers/claim\_evidence\_index.csv} ($14$ claims) and verified offline in one command via \texttt{results\_ledgers/rebuild\_all\_audit\_tables.py} ($9/9$ checks).

\subsection{Tolerance Sensitivity and Applicability Boundaries}
Re-scoring all $50$ fixed trajectories across three temperature tolerances $\varepsilon \in \{0.01, 0.02, 0.03\}^\circ$C ($150$ offline scoring rows, not new simulations; primary contract remains $0.02^\circ$C; Appendix~\ref{app:jf26}, Table~\ref{tab:app_thermal_rescore}) changes only two trajectories, both on seed~$501$ at $15$\,min: $M$ ($26.021^\circ$C) flips \texttt{FAIL}$\to$\texttt{PASS} at $0.03^\circ$C, while $A$ ($26.018^\circ$C) flips \texttt{PASS}$\to$\texttt{FAIL} at $0.01^\circ$C, yielding $A$ vs.\ $M$ pass counts of $3/5$ vs.\ $2/5$ ($0.01^\circ$C), $4/5$ vs.\ $2/5$ ($0.02^\circ$C), and $4/5$ vs.\ $3/5$ ($0.03^\circ$C).

Across our four-axis boundary sweep on JF25 (Appendix~\ref{app:boundary}, Table~\ref{tab:app_boundary}):
(1)~paired deep-task label swaps ($\eta \in \{10\%, 25\%, 50\%\}$ of $4{,}200$ deep tasks $= 1.85\%, 4.61\%, 9.23\%$ all-task mislabeling over $45{,}527$ tasks) maintain $0$ breaches under $[0.02,0.98]$ for both frozen and retrained models, whereas $[0.10,0.90]$ incurs $2$--$6$ breaches at $\eta{\ge}25\%$;
(2)~degrading tier-lifetime correlation on the fixed $201.0$\,MW-peak manifest shrinks total tier gain ($130.8{\to}94.1$--$116.9$\,MWh at $540$\,MWh; $1$ ramp breach for $A$ on Fixed Partial $2025\text{-}01\text{-}19$ s$31$, $3.83$\,MW), and under a separate joint stress overlap raising peak power to $265$--$267$\,MW, high overlap reduces live gain over $M$ to $17.6\%$ ($540$\,MWh) and $27.0\%$ ($630$\,MWh);
(3)~under heavy-tail waves ($25\%$ deep $L{\in}\{10..16\}$, $5.41\%$ slots at age ${\ge}8$), $A$ maintains $0$ breaches across both bands while $M$ incurs $2$ breaches under $[0.02,0.98]$ and $L$ incurs $6$ under $[0.10,0.90]$ (recovery ratios are omitted whenever compliance differs). Finally, under the conditional \texttt{KV-Oblivious} overflow model (\S\ref{sec:gasc}), JF26 $450$\,MWh adds $6{,}401$\,MWh of modeled extra energy ($27$ thermal, $32$ IT breaches peaking at $298.5$\,MW; $+631.4$\,kAUD).

\section{Limitations and Threats to Validity}
\label{sec:limits}

We organize limitations by extrapolation boundary:
\textbf{(1)~Metering boundary, timescale gap, and pending wall-plug pairing.} Our hardware measurements capture \emph{board-level GPU energy only} (\texttt{board\_gpu\_nvml} via NVML mJ counters). Because our hosts lack non-root IPMI/external PDU metering (\texttt{intel-rapl} is root-only and \texttt{ipmitool} is absent), whole-server wall-plug and rack-PDU pairing remain explicitly pending external instrumentation, and host static overheads are modeled sensitivities rather than wall-plug readings. Likewise, our $15$\,s board-level runs and $15$\,min site replays are linked by explicit $P{=}\lambda E$ transforms (Figure~\ref{fig:arch}) rather than a continuous $15$\,min hardware-in-the-loop replay; two dedicated Ada GPUs do not establish rack-scale power dynamics; and without root DVFS privileges we do not benchmark hardware frequency scaling (\textsc{KAIROS}/\textsc{DynamoLLM}) or host-DRAM KV offloading.
\textbf{(2)~Synthetic cohorts, single-grid replay, and sample size.} Site simulations pair one historical market/weather region (AEMO NSW1 and Sydney) and one modeled network (\texttt{case39()}, assuming current-slot TSO limits) with synthetic workflow cohorts (Table~\ref{tab:cohort_map}); as our $2/5$ clustered vs.\ $4/25$ controlled-jitter vs.\ $0/45$ parametric contrast shows, count--demand reversal is an existence counterexample whose incidence under production traces and other grids remains open. Rejected lifetime MWh is strictly a workload proxy, not customer revenue or economic utility. Neither the five 2026 arrival seeds nor our unseen-seed panels represent independent climate summers, and our $12$-action and $6$-family blind audits characterize mechanisms and probing cost--coverage trade-offs rather than deployment-wide error rates.
\textbf{(3)~Reproducibility levels and non-claims.} Following \texttt{audit\_benchmark\_v0.1/reproducibility.md}, our work verifies Level~1 (offline zero-GPU log recomputation via $9/9$ checks and $11/11$ scorer fixtures), Level~2 (same-hardware unseen-manifest and blind action-family replication on dedicated Ada), and Level~3 (cross-GPU H800/Ada and cross-model \texttt{Qwen3-4B}/\texttt{Qwen3.5-4B} replication), while Level~4 (independent non-vLLM serving engine implementation and external wall-plug meter pairing) remains open future work. Post-hoc retuning does not rescue Dec-2024's prospective sizing failure on 2026; breach counts depend sensitively on $0{\to}1$ actuator ramp rules (Table~\ref{tab:v12_r01}); the \texttt{KV-Oblivious} surcharge ($6{,}401$\,MWh) is conditional; and none of our results establish prospective BESS capacity savings.

\section{Conclusion}
\label{sec:conclusion}

A lower electrical peak does not prove deliverable power flexibility in stateful LLM serving. Across two GPU architectures, pure-GQA and hybrid models, dual-GPU phase/period/recovery experiments, and a calibrated $250$\,MW site simulator, we documented three independently reproducible counterexamples: shrinking HBM KV pools triggers $2.15$--$2.87\times$ energy cliffs with zero preemptions on Ada (with critical-zone and cross-model sweeps refuting any universal $\rho_{\text{KV}}$ safety threshold: $47.3\%$ hit at $\rho{=}0.937$ on \texttt{Qwen3-4B}, $45.2\%$ at $\rho{=}0.691$ and $0.5\%$ at $\rho{=}0.790$ on \texttt{Qwen3.5-4B}); half-cycle replica offsets lower $500$\,ms P95 on $10/10$ workloads yet increase $15$\,s excess on $3/10$ (and $2/3$ under non-divisor $T{=}4$\,s), while low-duty throttling trades $0.0$\,J event excess for a $536.7$\,J ($+275.1$\,W peak) recovery rebound; and site admission logs can flip an admission contract ($+24$ cohorts) while rejecting $+120.12$\,MWh more lifetime demand whenever $1 < |A|/|B| < \bar{E}(B)/\bar{E}(A)$.

To make these checks repeatable across implementations, we describe and validate an offline zero-GPU audit scorer (\texttt{audit\_benchmark\_v0.1}) separating pre-deployment decisions from external scoring across absolute caps, relative guaranteed reduction $D$, and four-phase recovery rebound. Across $12$ selected isolated actions and $6$ blind unseen hardware action families, KV-only screening misapproved $7/10$ and $2/5$ actions respectively, whereas the full three-check audit matched full probing ($0/3$ false approvals, $3/3$ coverage under our primary $15$\,s budget) while cutting probing cost by $150$\,GPU$\cdot$s ($32$--$33$\,kJ) and outperforming equal-budget random probing ($83.3\%$ coverage), while transparently exposing $2/3$ borderline approvals under a $30$\,s recovery horizon. Pairing every claimed watt of power reduction with its metering boundary, compliance window, recovery rebound, and tiered service cost turns peak-shaving claims into auditable evidence.

\FloatBarrier
\bibliographystyle{ACM-Reference-Format}
\bibliography{references}

\clearpage
\appendix

\section{Complete Verified MILP Formulation and Worked Example}
\label{app:milp}

This appendix documents the receding-horizon MILP solved at each $15$\,min slot $\tau$ (\texttt{solve\_milp\_r4} in \texttt{grid/run\_kt3\_r4\_final\_clean.py}). Relative to Lu et al.~\cite{lu2026_aidc_connect_manage}, we inherit the PCC power balance (Eq.~1), RC thermal and DOE/ASHRAE~90.1 chiller EIR dynamics (Eqs.~6--11), binary-mode BESS physics (Eqs.~12--16), and exogenous PCC/ramp interface (Eq.~19, Sec.~III-E), while replacing smooth training checkpoints (Eqs.~2--5, 20), daily SoC resets (Eq.~17), and illustrative line sensitivities (Eqs.~A1--A2).

\subsection{Sets, Units, and Decision Variables}
Index $\tau$ denotes the current slot and $k \in \{0,\dots,H{-}1\}$ ($H{=}12$, $\Delta t{=}0.25$\,h) denotes look-ahead step $\tau{+}k$. Units: MW (power), MWh (energy), $^\circ$C (temperature), AUD/MWh (price), dimensionless $\text{EIR}_k$. The $134$ decision variables decompose into: (i)~$10H{=}120$ per-step variables ($k{=}0..11$): $u_k \ge 0$ (shiftable rate, MW-equiv., $\le \min(P_{\text{IT}}^{\max}/w_{\text{sh}}[0], q_{\text{avail}}/\Delta t)$ at $k{=}0$), $s_k \ge 0$ (interactive shed, $\le P_{\text{new},0}$ at $k{=}0$ and $\hat{P}_{\text{hi},k}$ for $k{\ge}1$), $Q_k \in [0, Q_{\text{cool}}^{\max}]$, $P_{\text{ch},k}, P_{\text{dis},k} \in [0, P_{\text{bess}}^{\max}]$, slacks $\sigma^{\text{hi}}_k, \sigma^{\text{lo}}_k, \sigma^{\text{rmp}}_k \ge 0$, end-of-slot temperature $T_k \in [T_{\min}, T_{\max}]$ ($k{\ge}1$; $[\min(T_{\min}, T_{\text{in},\tau}{-}0.5), \max(T_{\max}, T_{\text{in},\tau}{+}0.5)]$ at $k{=}0$), and $12$ binary charge-mode indicators $\beta_k \in \{0,1\}$; (ii)~$H{=}12$ end-of-slot SoC variables $E_k \in [0.1 E_{\text{cap}}, E_{\text{cap}}]$ ($k{=}0..11$, $10\%$ physical hard SoC lower bound; initial states $E_{-1}{=}E_\tau$ and $T_{-1}{=}T_{\text{in},\tau}$ are fixed constants and terminal states $E_{11}, T_{11}$ are free within bounds); and (iii)~$2$ global horizon slacks $\sigma_{\text{due}}, \sigma_{\text{soc}} \ge 0$ ($120{+}12{+}2{=}134$).

\subsection{Objective, Constraints, and BMS Tracking}
Define $P^{\text{sh}}_k(u) = \sum_{\ell=0}^{\min(k,3)} w_{\text{sh}}[\ell]\,u_{k-\ell}$, $P^{\text{sd}}_0(s) = s_0$, $P^{\text{sd}}_k(s) = w_{\text{new},0}[k]s_0 + s_k$ ($k{\ge}1$), and $\mathcal{P}_k(P^{\text{m}}_k) = (P^{\text{m}}_k + P^{\text{sh}}_k(u) - P^{\text{sd}}_k(s))/\eta_{\text{IPCS}} + \text{EIR}_k Q_k + P_{\text{ch},k} - P_{\text{dis},k}$. Energy, spot-price, and degradation terms multiply by $\Delta t{=}0.25$\,h (AUD), whereas penalty weights ($M_{\text{pcc}}, M_{\text{ramp}}, M_{\text{shed}}$ per MW-slot; $M_{\text{due}}, M_{\text{soc}}$ per MWh-horizon) are defined directly per slot or horizon without $\Delta t$ scaling.

{\small
\begin{equation}
\begin{aligned}
\min \sum_{k=0}^{H-1} \Big[ & c_u(k)\, u_k + \Big(M_{\text{shed}} - \frac{\pi_k \Delta t}{\eta_{\text{IPCS}}}\Big) s_k + \pi_k \Delta t\,\text{EIR}_k Q_k \\
& + (\pi_k + C_{\text{deg}})\Delta t\, P_{\text{ch},k} + (-\pi_k + C_{\text{deg}})\Delta t\, P_{\text{dis},k} \\
& + M_{\text{pcc}}(\sigma^{\text{hi}}_k + \sigma^{\text{lo}}_k) + M_{\text{ramp}}\sigma^{\text{rmp}}_k \Big] \\
& + M_{\text{due}}\sigma_{\text{due}} + M_{\text{soc}}\sigma_{\text{soc}},
\end{aligned}
\end{equation}
}%
with Eq.~\eqref{eq:term_price} ($\epsilon{=}0.15$), $M_{\text{pcc}}{=}M_{\text{ramp}}{=}2{\times}10^6$, $M_{\text{shed}}{=}4{\times}10^5$, $M_{\text{due}}{=}3.5{\times}10^5$, $M_{\text{soc}}{=}600$, $C_{\text{deg}}{=}30$\,AUD/MWh (\texttt{HiGHS}, \texttt{mip\_rel\_gap=1e-3}, $0.5$\,s limit; $0$ timeouts/failures).

{\footnotesize
\begin{align}
& P^{\text{sh}}_k(u) - P^{\text{sd}}_k(s) \le P_{\text{IT}}^{\max} - \tilde{P}_k
  \quad\text{[IT cap: }\tilde{P}_0{=}\hat{P}_{\text{exp},0},\;\tilde{P}_{k\ge 1}{=}\hat{P}_{\text{hi},k}\text{]} \\
& \mathcal{P}_k(\hat{P}_{\text{hi},k}) - \sigma^{\text{hi}}_k \le \overline{P}_{\text{PCC},k}
  \quad\text{[Upper PCC: }\hat{P}_{\text{hi},k}\text{]} \\
& \mathcal{P}_k(\hat{P}_{\text{lo},k}) + \sigma^{\text{lo}}_k \ge \underline{P}_{\text{PCC},k}
  \quad\text{[Lower PCC: }\hat{P}_{\text{lo},k}\text{]} \\
& |\mathcal{P}_0(\hat{P}_{\text{exp},0}) - P_{\text{PCC},\tau-1}| - \sigma^{\text{rmp}}_0 \le R_{\text{ramp}}
  \quad\text{[Ramp }k{=}0\text{: }\hat{P}_{\text{exp},0}\text{]} \\
& \mathcal{P}_k(\hat{P}_{\text{hi},k}) - \mathcal{P}_{k-1}(\hat{P}_{\text{exp},k-1}) - \sigma^{\text{rmp}}_k \le R_{\text{ramp}}'
  \quad\text{[Ramp up }k{\ge}1\text{]} \\
& \mathcal{P}_{k-1}(\hat{P}_{\text{exp},k-1}) - \mathcal{P}_k(\hat{P}_{\text{lo},k}) - \sigma^{\text{rmp}}_k \le R_{\text{ramp}}'
  \quad\text{[Ramp dn }k{\ge}1\text{]} \\
& T_k = b_{\text{th}} T_{k-1} + \alpha\big(\hat{P}_{\text{exp},k} + P^{\text{sh}}_k(u) - P^{\text{sd}}_k(s) - Q_k + T_{\text{amb},k}/R_{\text{th}}\big)
  \notag\\
&\qquad\qquad\qquad\qquad\qquad\qquad\qquad\quad\text{[RC thermal: point }\hat{P}_{\text{exp},k}\text{]} \\
& E_k = E_{k-1} + \Delta t\big(\eta_c P_{\text{ch},k} - P_{\text{dis},k}/\eta_d\big)
  \quad\text{[BESS SoC; }E_k{\ge}0.1 E_{\text{cap}}\text{]} \\
& P_{\text{ch},k} \le P_{\text{bess}}^{\max}\beta_k,\quad P_{\text{dis},k} \le P_{\text{bess}}^{\max}(1{-}\beta_k)
  \quad\text{[Exclusivity]} \\
& q_{\text{due},k} - \sigma_{\text{due}} \le \sum_{j=0}^{k} u_j \Delta t \le \max(q_{\text{due},k}, q_{\text{cap},k})
  \quad\text{[Shiftable]} \\
& E_k + \sigma_{\text{soc}} \ge 0.50\,E_{\text{cap}}\quad (k \in \{0,6,11\})
  \quad\text{[Soft 50\% SoC reserve]}
\end{align}
}%
where $R_{\text{ramp}}'{=}\max(10, R_{\text{ramp}}{-}1.5)$\,MW, $\alpha{=}\Delta t/C_{\text{th}}$, $b_{\text{th}}{=}1{-}\alpha/R_{\text{th}}$, $T_{-1}{=}T_{\text{in},\tau}$, $E_{-1}{=}E_\tau$. Only $k{=}0$ executes. Interactive tasks are shed greedily in reverse arrival order when $s_0{>}0.15$\,MW up to $s_0{-}0.05$\,MW (plus $250$\,MW guard); shiftable EDF admission uses prefix-only $p_i(0)\hat{M}_{\text{sh}}$. Post-solve BMS tracking clips $Q_0$ into $[q_{\min}, q_{\max}]$, shifts net BESS power by $-(P_{\text{IT,real}}{-}P_{\text{IT,plan}})/\eta_{\text{IPCS}}$, clips into $[\text{lo}_f{-}p_{\text{nb}}, \text{hi}_f{-}p_{\text{nb}}]$ only when $\text{lo}_f{\le}\text{hi}_f$, enforces SoC/inverter limits, and trims cooling if residual PCC error remains.

\subsection{Identical-State Counterfactual vs.\ Closed-Loop Example (2025-01-15, Slot 62)}
Table~\ref{tab:worked} separates (Panel~A) an identical-state first-step counterfactual freezing $(E_\tau, T_\tau, P_{\tau-1})$ across all five arms from (Panel~B) the closed-loop entry state of \texttt{Meter}.

\begin{table*}[t]
\centering
\caption{Verified single-slot MILP example ($\tau{=}1{,}406$, $2025\text{-}01\text{-}15$ $15{:}30$ AEST, $540$ usable MWh, $[0.02,0.98]$, $\overline{P}_{\text{PCC},0}{=}74.68$\,MW, $29$ arriving short-tier tasks $=109.61$\,MW). Panel~A freezes identical starting $(E_\tau, T_\tau)$; Panel~B shows \texttt{Meter}'s closed-loop entry state.}
\label{tab:worked}
\footnotesize
\resizebox{\textwidth}{!}{%
\begin{tabular}{@{}lrrrrrrr@{}}
\toprule
\textbf{Interface / Panel} & \textbf{Entry $(E_\tau, T_\tau)$} & \textbf{$\hat{P}_{\text{hi},1..3}$ (MW)} & \textbf{MILP $(s_0, u_0, P_{\text{ch}}, P_{\text{dis}})$} & \textbf{Adm.\ / Shed (Life.\ MWh)} & \textbf{$P_{\text{IT,real}}$} & \textbf{Out $(P_{\text{PCC}}, E_{\tau+1})$} & \textbf{Cost / Br.} \\
\midrule
\multicolumn{8}{l}{\emph{Panel A: Identical-State First-Step Counterfactual (strictly frozen state; only workload forecast varies)}} \\
$M$ (\texttt{Meter}) & $(256.5, 24.80^\circ\text{C})$ & $[184.9, 182.3, 190.8]$ & $(109.61, 0, 64.81, 0.00)$ & $0/29$ ($48.97$\,MWh) & $9.37$\,MW & $(74.68, 271.9)$ & $456.0$\,AUD / $0$ \\
\texttt{Hist} (Past-7 adm.) & $(256.5, 24.80^\circ\text{C})$ & $[182.7, 176.1, 183.1]$ & $(109.61, 0, 64.81, 0.00)$ & $0/29$ ($48.97$\,MWh) & $9.37$\,MW & $(74.68, 271.9)$ & $456.0$\,AUD / $0$ \\
\texttt{Current} (Cur.\ offer) & $(256.5, 24.80^\circ\text{C})$ & $[161.4, 128.7, 137.5]$ & $(2.41, 0, 0.00, 48.03)$ & $28/1$ ($2.13$\,MWh) & $114.71$\,MW & $(72.72, 243.8)$ & $330.9$\,AUD / $0$ \\
$A$ (\texttt{Adm-Log}) & $(256.5, 24.80^\circ\text{C})$ & $[162.6, 121.3, 126.7]$ & $(0.00, 0, 0.00, 50.56)$ & $29/0$ ($0.00$\,MWh) & $118.98$\,MW & $(74.68, 243.2)$ & $349.1$\,AUD / $0$ \\
$L$ (\texttt{Live}) & $(256.5, 24.80^\circ\text{C})$ & $[160.6, 120.5, 126.7]$ & $(0.00, 0, 0.00, 50.56)$ & $29/0$ ($0.00$\,MWh) & $118.98$\,MW & $(74.68, 243.2)$ & $349.1$\,AUD / $0$ \\
\midrule
\multicolumn{8}{l}{\emph{Panel B: Closed-Loop Replay Trajectory Entry State (\texttt{Meter} enters at slightly higher SoC from prior slots)}} \\
\texttt{Meter} (closed-loop) & $(258.1, 24.81^\circ\text{C})$ & $[184.9, 182.3, 190.8]$ & $(109.61, 0, 64.81, 0.00)$ & $0/29$ ($48.97$\,MWh) & $9.37$\,MW & $(74.68, 273.5)$ & $456.0$\,AUD / $0$ \\
\bottomrule
\end{tabular}}
\end{table*}

\section{2025 Five-Day Divergence Diagnostics}
\label{app:jf25}

Table~\ref{tab:app_5day} details all five differing days out of $59$ in Jan--Feb~2025 at $540$ usable MWh ($c{=}0.40$; remaining $54$ days have $0.0$\,MWh difference across all compared arms).

\begin{table*}[t]
\centering
\caption{Per-day breakdown of all five differing days in Jan--Feb~2025 ($540$ usable MWh, $E_{\text{cap}}{=}600$\,MWh, $c{=}0.40$, MWh). \texttt{Locked} compares \texttt{Meter} $[.02,.98]$ vs.\ \texttt{Live} $[.10,.90]$ ($\Delta{=}L{-}M$, negative = less shed); \texttt{Wide} compares $M/A/L$ all under $[.02,.98]$ ($\Delta_{\text{A-M}}{=}A{-}M$); \texttt{Thru} is daily BESS throughput (MWh).}
\label{tab:app_5day}
\footnotesize
\resizebox{\textwidth}{!}{%
\begin{tabular}{@{}lrrrrrrr@{}}
\toprule
\textbf{Date} & \textbf{Min $\overline{P}_{\text{PCC}}$ (MW)} & \textbf{Bind Sl.} & \textbf{Pre-SoC (M/L)} & \textbf{Peak Int.\ (MW)} & \textbf{Locked M/L ($\Delta$ MWh)} & \textbf{Wide M/A/L ($\Delta_{\text{A-M}}$ MWh)} & \textbf{Wide Thru M/A} \\
\midrule
\TableAppFiveDayRows
\bottomrule
\end{tabular}}
\end{table*}

\section{2026 Input Dictionary, Contract Audit, and Five-Seed Analyses}
\label{app:jf26}

Table~\ref{tab:notice_inputs} specifies every exogenous input revealed under each configuration ID. Table~\ref{tab:app_2026} reports raw task counts, exact integer margins above $45{,}679$, shiftable attainment, itemized failure reasons, and buy/sell/degradation costs. Table~\ref{tab:app_seeds} summarizes the five-seed sensitivity check at $1{,}080$\,MWh ($0$ solver failures across all $50$ runs), while Tables~\ref{tab:app_task_diff}--\ref{tab:app_thermal_rescore} (plotted in Figure~\ref{fig:task_tradeoff}) detail the $30$\,min task-ID conservation audit and $50{\times}3$ offline temperature-tolerance re-scoring.

\begin{table*}[t]
\centering
\caption{Configuration and input dictionary for all 2026 notice, one-factor, masking, and foresight runs (step $k{=}0$ uses TSO-issued current PCC limit and causal settled price/ZOH temp across all $H{=}12$ configs except \texttt{CFG-F*}). Model OPF infeasibility ($\texttt{feas}{=}0$) is passed solely via the $\overline{P}{=}0$\,MW / $\underline{P}{=}{-}400$\,MW surrogate (no separate boolean availability flag to the MILP); \texttt{CFG-MASK} verified first-step equivalence on tested snapshots $\tau \in \{0, 737, 934\}$.}
\label{tab:notice_inputs}
\footnotesize
\resizebox{\textwidth}{!}{%
\begin{tabular}{@{}lllllll@{}}
\toprule
\textbf{Config ID} & \textbf{PCC Bounds ($1..k$)} & \textbf{OPF Status ($0$\,MW Surr.)} & \textbf{Spot Price ($1..k$)} & \textbf{Temp / EIR ($1..k$)} & \textbf{Workload ($1..H{-}1$)} & \textbf{Band / $H$} \\
\midrule
\texttt{CFG-0} & Causal $k$-NN & Causal $k$-NN & Causal lag & Causal lag & Causal nested & $[.02,.98]$ / $12$ \\
\texttt{CFG-JNT-$k$} & Realized ($1..k$), $k$-NN ($>k$) & Via $\overline{P}{=}0$ ($1..k$) & Realized ($1..k$) & Realized ($1..k$) & Causal nested & $[.02,.98]$ / $12$ \\
\texttt{CFG-DIR-$k$} & $-150$\,MW flag if $\overline{P}{<}0$ ($1..k$) & Via $\overline{P}{=}0$ ($1..k$) & Causal lag & Causal lag & Causal nested & $[.02,.98]$ / $12$ \\
\texttt{CFG-PCC-11} & Realized ($1..11$) & Via $\overline{P}{=}0$ ($1..11$) & Causal lag & Causal lag & Causal nested & $[.02,.98]$ / $12$ \\
\texttt{CFG-PRC-11} & Causal $k$-NN & Causal $k$-NN & Realized ($1..11$) & Causal lag & Causal nested & $[.02,.98]$ / $12$ \\
\texttt{CFG-MASK} & $1..2$ real.; $3..11$ masked$\to k$-NN & $1..2$ only & $1..2$ real.; $3..11$ lag & $1..2$ real.; $3..11$ lag & Causal nested & $[.02,.98]$ / $12$ \\
\texttt{CFG-R01} & Same as \texttt{CFG-0}; no $0{\to}1$ ramp & Same as \texttt{CFG-0} & Causal lag & Causal lag & Causal nested & $[.02,.98]$ / $12$ \\
\texttt{CFG-F$H$} & Realized ($0..H{-}1$) & Via $\overline{P}{=}0$ & Realized ($0..H{-}1$) & Realized ($0..H{-}1$) & Realized unshaped & $q{=}0.50$ / $H$ \\
\bottomrule
\end{tabular}}
\end{table*}

\paragraph{Reproducible Breach Log ($450$\,MWh $A$, \texttt{CFG-0}, plus $15$\,min Thermal Audit).}
(1)~$2026\text{-}01\text{-}08$ s$74$ ($0{\to}1$): $P_{\tau-1}{=}0.0$, $\overline{P}_0{=}{-}211.0$, $\text{lo}_f{=}{-}150{>}\text{hi}_f{=}{-}211$, $Q_0{=}0$, $P_{\text{dis}}{=}171.4$, $P_{\text{IT}}{=}20.36 \Rightarrow P_{\text{PCC}}{=}{-}150.0$\,MW ($61.00$\,MW upper-PCC breach);
(2)~$2026\text{-}01\text{-}10$ s$76$ ($0{\to}1$): $P_{\tau-1}{=}0.0$, $\overline{P}_0{=}{-}236.9$, mandatory chiller cooling $Q_0{=}66.4$\,MW ($\text{EIR}{\cdot}Q_0{=}{+}16.5$\,MW) to hold $T_{\text{in}}{=}26.00^\circ$C, $P_{\text{dis}}{=}166.2$, $P_{\text{IT}}{=}15.41 \Rightarrow P_{\text{PCC}}{=}{-}133.5$\,MW ($103.43$\,MW upper-PCC breach);
(3)~$2026\text{-}02\text{-}05$ s$38$ ($1{\to}1$): $\overline{P}_0{=}320.2$, $P_{\text{IT}}{=}246.9$, $Q_0{=}208.4$\,MW, unclipped $T_{\text{in}}{=}26.093^\circ$C ($0.093^\circ$C thermal breach for $A$; for $1{,}080$\,MWh $M$ \texttt{CFG-JNT-1}, unclipped $T_{\text{in}}{=}26.021^\circ$C, $0.001^\circ$C over $26.02^\circ$C with $0$ PCC breaches);
(4)~$2026\text{-}02\text{-}11$ s$75$ ($0{\to}1$): $P_{\tau-1}{=}0.0$, $\overline{P}_0{=}{-}174.7$, $P_{\text{PCC}}{=}{-}150.0$\,MW ($24.74$\,MW upper-PCC breach);
(5)~$2026\text{-}02\text{-}11$ s$78$ ($1{\to}1$): $P_{\tau-1}{=}{-}159.2$, $\overline{P}_0{=}{-}76.3$, SoC drops $58.5{\to}50.0$\,MWh floor capping $P_{\text{dis}}{=}32.2$\,MW $\Rightarrow P_{\text{PCC}}{=}{-}32.2$\,MW ($44.07$\,MW upper-PCC breach; $27.47$\,MW for $M$, $41.43$\,MW for $L$).

\begin{table*}[t]
\centering
\caption{Audited Jan--Feb~2026 contract table ($c{=}0.40$, \texttt{Long\_Clustered}, seed~$501$, $19$ \texttt{network\_unavailable} slots). \texttt{Int.\ Adm/Off (Margin)} reports exact integer tasks above/below $45{,}679$; \texttt{Result} lists every failing category (\texttt{pcc}, \texttt{thermal}, \texttt{int}); \texttt{Net Cost} splits \texttt{(buy / $-$export rev / BESS deg)} in kAUD.}
\label{tab:app_2026}
\footnotesize
\resizebox{\textwidth}{!}{%
\begin{tabular}{@{}llrrrrrcl@{}}
\toprule
\textbf{Config ID} & \textbf{Arm / Notice} & \textbf{Breaches (hi/rmp/th)} & \textbf{Int.\ Adm/Off (Margin)} & \textbf{Int.\ Att.} & \textbf{Shift (TermQ)} & \textbf{Shed} & \textbf{Result} & \textbf{Net Cost kAUD (buy/sell/deg)} \\
\midrule
\TableAppTwoSixDecompRows
\bottomrule
\end{tabular}}
\end{table*}

\begin{table*}[t]
\centering
\caption{Five-seed synthetic workload sensitivity at $1{,}080$ usable MWh (Jan--Feb~2026 real grid/weather fixed; original seed~$501$ plus seeds $502$--$505$; exact per-seed threshold $(995N{+}999)//1000$; $0$ solver failures across all $50$ runs). \texttt{A-only PASS} lists seed IDs passing under $A$ but failing under $M$ ($M$-only PASS is $0$ at every shared setting; seeds $502, 504, 505$ have identical binary outcomes under $M$ and $A$ across all five shared settings). \texttt{5-Seed PCC/Th Br} lists sum across $5$ seeds and max single-event magnitude; $120$\,min was evaluated on seed~$501$ only.}
\label{tab:app_seeds}
\footnotesize
\resizebox{\textwidth}{!}{%
\begin{tabular}{@{}llclllrrr@{}}
\toprule
\textbf{Interface} & \textbf{Joint Notice} & \textbf{PASS (\texttt{[501..505]})} & \textbf{A-only PASS} & \textbf{Per-Seed Margins $[501..505]$} & \textbf{Min / Med Margin} & \textbf{5-Seed PCC Br (Max)} & \textbf{5-Seed Th Br (Max)} & \textbf{Med.\ Shed} \\
\midrule
\TableAppSeedRows
\bottomrule
\end{tabular}}
\end{table*}

\begin{table*}[t]
\centering
\caption{Paired task-ID conservation audit at $k{=}2$ ($30$\,min joint notice, $1{,}080$ usable MWh, Jan--Feb~2026, seeds $501$--$505$), paired directly with Table~\ref{tab:app_seeds}'s joint PASS vector (\texttt{TTFFF}$\to$\texttt{TTTFF}). Both \texttt{M-only} and \texttt{A-only} use symmetric short/deep splits; energy is full-lifetime un-truncated offered demand ($0.25\sum P_{i,t}$, not extra grid import or monetary value). $\Delta\text{Tasks}{=}N(\text{A-only}){-}N(\text{M-only})$ and $\Delta\text{Shed}{=}E(\text{M-only}){-}E(\text{A-only})$ close across all five seeds.}
\label{tab:app_task_diff}
\footnotesize
\resizebox{\textwidth}{!}{%
\begin{tabular}{@{}llcrrcrrcr@{}}
\toprule
& & & & & \multicolumn{2}{c}{\textbf{M-only (Admitted by $M$ Only)}} & \multicolumn{2}{c}{\textbf{A-only (Admitted by $A$ Only)}} & \\
\cmidrule(lr){6-7} \cmidrule(lr){8-9}
\textbf{Seed} & \textbf{Margin ($M{\to}A$)} & \textbf{Joint ($M{\to}A$)} & \textbf{$\Delta$Tasks} & \textbf{$\Delta$Rej.\ MWh} & \textbf{$n$ (s/d)} & \textbf{MWh (s/d/tot)} & \textbf{$n$ (s/d)} & \textbf{MWh (s/d/tot)} & \textbf{Rej.\ $M/A$ (MWh)} \\
\midrule
\TableAppTaskDiffRows
\bottomrule
\end{tabular}}
\end{table*}

\begin{table*}[t]
\centering
\caption{Offline temperature-tolerance re-scoring across all $50{\times}3{=}150$ trajectory--tolerance pairs ($\varepsilon \in \{0.01, 0.02, 0.03\}^\circ$C, fixed actions; primary contract remains $0.02^\circ$C). Only seed~$501$ at $k{=}1$ ($15$\,min) changes joint PASS.}
\label{tab:app_thermal_rescore}
\footnotesize
\resizebox{\textwidth}{!}{%
\begin{tabular}{@{}lcccccc@{}}
\toprule
\textbf{Interface, Notice $k$} & \textbf{PASS ($0.01^\circ$C)} & \textbf{PASS ($0.02^\circ$C)} & \textbf{PASS ($0.03^\circ$C)} & \textbf{Th-Br Runs ($0.01 / 0.02 / 0.03$)} & \textbf{Flips ($0.01$ vs.\ $0.02$)} & \textbf{Flips ($0.03$ vs.\ $0.02$)} \\
\midrule
\TableAppThermalRescoreRows
\bottomrule
\end{tabular}}
\end{table*}

\section{Audited Applicability Boundary Sweep}
\label{app:boundary}

Table~\ref{tab:app_boundary} enforces one unified reporting rule across all stress axes: recovery ratio $R{=}(S_M{-}S_A)/(S_M{-}S_L)$ is displayed only when all three arms pass the joint contract (zero breaches and both service thresholds, verified from raw ledgers) and $S_M{-}S_L{\ge}20$\,MWh. Every row retains exact $\Delta_{\text{A-L}}{=}S_A{-}S_L$ (MWh) and breach counts; values of $R{>}100\%$ simply indicate a larger shedding reduction for $A$ than $L$ on that perturbed replay, not more information. Axis~3a replaces tier labels on the fixed $201.0$\,MW-peak manifest ($t{\ge}8$ mask, true lifetimes unchanged), whereas Axis~3b resamples lifetime distributions jointly (peak $265$--$267$\,MW, $t{\ge}12$ mask alongside Axes~1 and 4; clean $t{\ge}12$ baseline $55.4$\,MWh, never subtracted across masks).

\begin{table*}[t]
\centering
\caption{Audited applicability boundary sweep on Jan--Feb~2025 ($c{=}0.40$). Cell format: \texttt{Rejected MWh / Breaches}; $\Delta_{\text{A-L}}$ is exact $A{-}L$ rejected demand (MWh). \texttt{MASK-T12} ($t{\ge}12$, clean $A{=}55.4$\,MWh) applies to Axes~1, 3b, 4; \texttt{MASK-T8} ($t{\ge}8$, clean $A{=}56.2$\,MWh, matching Tables~\ref{tab:fixed_band}--\ref{tab:main_decomp}) applies to Axis~3a. $R$ is omitted whenever compliance differs or $S_M{-}S_L{<}20$\,MWh.}
\label{tab:app_boundary}
\footnotesize
\resizebox{\textwidth}{!}{%
\begin{tabular}{@{}lrlrrrrr@{}}
\toprule
\textbf{Perturbation / Condition} & \textbf{MWh} & \textbf{Band} & \textbf{\texttt{Meter} ($M$)} & \textbf{\texttt{Adm-Log} ($A$)} & \textbf{\texttt{Live} ($L$)} & \textbf{$\Delta_{\text{A-L}}$} & \textbf{Recovery $R$} \\
\midrule
\TableAppBoundaryRows
\bottomrule
\end{tabular}}
\end{table*}

\FloatBarrier\clearpage
\subsection{Three-Mapping Hardware-to-Site Bridge Ledger (\texorpdfstring{$P{=}\lambda E$}{P = lambda E})}
Table~\ref{tab:app_bridge} reports the full $120$-run side-by-side comparison across \texttt{M1a} Fixed-Throughput Unclipped, \texttt{M1b} Pre-Surcharge Shiftable Admission Cap (explaining JF25 $\tau{=}4{,}639$ peak $354.5$\,MW and JF26 $\tau{=}508$ peak $311.7$/$336.9$\,MW), and primary \texttt{M2} Fixed-Fleet Hard-$250$\,MW (\S\ref{sec:grid_eval}).

\begin{table*}[!b]
\centering
\caption{Hardware-to-site bridge ledger (\S\ref{sec:grid_eval}, \texttt{Adm-Log} $[0.02,0.98]$, $5$ seeds/period, $0$ solver failures): compares \texttt{M1a} Fixed-Throughput Unclipped (required nameplate capacity), \texttt{M1b} Pre-Surcharge Shiftable Admission Cap, and primary \texttt{M2} Fixed-Fleet Hard-$250$\,MW ($0.0$ IT nameplate breaches; excess work propagates into GPU backlog and stretched slots).}
\label{tab:app_bridge}
\footnotesize
\resizebox{\textwidth}{!}{%
\begin{tabular}{@{}lllrrrrr@{}}
\toprule
\textbf{Period} & \textbf{Hardware Mode} & \textbf{Mapping ($P{=}\lambda E$)} & \textbf{PASS} & \textbf{Br (IT)} & \textbf{Max IT (Fleet)} & \textbf{Rej.\ MWh} & \textbf{Pk Backlog (Stretch)} \\
\midrule
\TableVelevenThreeMapRows
\bottomrule
\end{tabular}}
\end{table*}

\section{Detailed Official BIRD-120 Harness Audit}
\label{app:bird}

Table~\ref{tab:kt2_bird} details the three-block BIRD-Dev execution audit supporting \texttt{Clean k=0} (\S\ref{sec:hw_char}).

\begin{table*}[!b]
\centering
\caption{Official BIRD-Dev harness audit ($120$ queries, $11$ SQLite DBs, $R{=}3$ cold-cache blocks, $1{,}440$ retained final SQL predictions across $2{,}533$ model calls on H800~NVL; $0/1{,}440$ diffs vs.\ unmodified official evaluator \texttt{DAMO-ConvAI@dec31ae3}). J/Correct lists mean-of-ratios $\pm$ SD [ratio-of-sums]; Rep-0 F/S counts fixed vs.\ spoiled queries vs.\ \texttt{Clean k=0} (\% tokens on already-solved queries).}
\label{tab:kt2_bird}
\footnotesize
\resizebox{\textwidth}{!}{%
\begin{tabular}{@{}lrrrrll@{}}
\toprule
\textbf{Test-Time Harness} & \textbf{Mean Acc.\ ($3$ blk)} & \textbf{Calls} & \textbf{J/Correct Mean$\pm$SD [RoS]} & \textbf{P95} & \textbf{Rep-0 F/S (Tok\%)} & \textbf{Paired vs.\ Clean ($3$ blocks)} \\
\midrule
\TableKTtwoRows
\bottomrule
\end{tabular}}
\end{table*}

\FloatBarrier\clearpage
\section{Dedicated RTX~6000 Ada Cross-Model, Predictor, and 2-GPU Results}
\label{app:ada}

Tables~\ref{tab:app_ada}--\ref{tab:app_track2_actions} report our dedicated RTX~6000 Ada measurements ($48$\,GiB each, $300$\,W TDP, \texttt{vLLM 0.28.0}): cross-model KV cliffs (Table~\ref{tab:app_ada}), pre-locked out-of-sample KV predictor validation against baselines (Table~\ref{tab:app_kv_oos}), both 2-GPU timing suites ($N{=}10$ manifest-replicated multi-offset/resync in Table~\ref{tab:app_2gpu_n10} and long-horizon $16$-slot DM1/DM2 traces in Table~\ref{tab:app_2gpu}), and the unified $8$-action end-to-end three-check gate ledger pairing all $16$ dual-GPU runs with $120$ site replays (Table~\ref{tab:app_track2_actions}).

\begin{table*}[t]
\centering
\caption{Cross-GPU-architecture and cross-model multi-turn KV threshold sweep on one dedicated RTX~6000 Ada ($R{=}2$, $N{=}32$ four-turn agents, $2.0$\,s tool wait, $0$ preemptions across all $32$ runs; zero preemptions does not imply zero prefix-cache evictions). Format: \texttt{Constrained / Ample}.}
\label{tab:app_ada}
\footnotesize
\resizebox{\textwidth}{!}{%
\begin{tabular}{@{}llrrrrr@{}}
\toprule
\textbf{Model Architecture} & \textbf{KV Pool (Constr./Ample)} & \textbf{Conc.} & \textbf{Hit\% (C/A)} & \textbf{Total J/Ag (C/A)} & \textbf{Ratio Tot (Dyn)} & \textbf{Offer P95 (C/A)} \\
\midrule
\TableAdaCrossArchRows
\bottomrule
\end{tabular}}
\end{table*}

\begin{table*}[t]
\centering
\caption{Pre-locked out-of-sample validation of Eq.~\eqref{eq:kv_pred} on dedicated RTX~6000 Ada (\texttt{Qwen3-4B}, $R{=}2$, $0$ preemptions, $5.8\text{k}$ prefix; $11.2\%$ MAPE across all $10$ long-prefix points, $10.3\%$ across the $8$ with $T_{\text{wait}}{=}2.0$\,s; vs.\ $28.1\%$ constant mean, $16.9\%$ empirical interpolation, $11.3\%$ two-state threshold; plus $10/10$ zero-cliff short-prefix controls for $20/20$ regime accuracy: $\text{TP}{=}7, \text{TN}{=}13, \text{FP}{=}0, \text{FN}{=}0$).}
\label{tab:app_kv_oos}
\footnotesize
\resizebox{\textwidth}{!}{%
\begin{tabular}{@{}lrrrrrr@{}}
\toprule
\textbf{KV Pool (Unseen Target)} & \textbf{Conc.} & \textbf{$T_{\text{wait}}$} & \textbf{$\rho_{\text{KV}}$} & \textbf{Pred / Obs Hit\%} & \textbf{Pred / Obs J/Agent} & \textbf{APE} \\
\midrule
\TableKvOosRows
\bottomrule
\end{tabular}}
\end{table*}

\clearpage
\begin{table*}[t]
\centering
\caption{Primary $N{=}10$ independent-manifest 2-GPU multi-offset and active-resync study on $2{\times}$ dedicated RTX~6000 Ada ($40$ runs, $80$ agents/$240$ turns, $12$ full $5$\,s cycles [$4{\times}15$\,s slots], $0$ preemptions, full gate-edge drift and per-agent timestamps logged). Paired $\Delta$ columns list mean ([manifest-level $95\%$ bootstrap CI]; lower/higher counts vs.\ \texttt{InPhase-0s}).}
\label{tab:app_2gpu_n10}
\footnotesize
\resizebox{\textwidth}{!}{%
\begin{tabular}{@{}lrrcrrrcr@{}}
\toprule
\textbf{2-GPU Timing Arm ($N{=}10$)} & \textbf{Max Drift (Worst)} & \textbf{500ms P95} & \textbf{Paired $\Delta$P95 (W)} & \textbf{Std} & \textbf{BothAct} & \textbf{15s Excess (Br)} & \textbf{Paired $\Delta$15sEx (J)} & \textbf{Int.\ SLO} \\
\midrule
\TableTwoGpuNtenRows
\bottomrule
\end{tabular}}
\end{table*}

\begin{table*}[t]
\centering
\caption{Complementary long-horizon $16$-slot ($240$\,s) two-GPU timing on $2{\times}$ dedicated RTX~6000 Ada ($R{=}2$ manifests DM1/DM2, $240$ agents, $720$ turns, $0$ preemptions, identical frozen duty and arrival/deadline clocks). \texttt{Offset-2.5s} (code key \texttt{2GPU\_Sync\_AntiPhase}) applies a one-time $2.5$\,s start offset (nominally $180^\circ$; gate open during initial $2.5$\,s, drift unlogged). \texttt{500ms} metrics cover $[0.5\,\text{s}, t_{\text{slot15}}]$ excluding drain (\texttt{P95} = mean of trace-level P95s; pooled $N{=}942$: $588.1{\to}536.8$\,W; \texttt{1s} = 2-sample sliding mean); \texttt{15s Excess} applies $4.0$\,W aggregate tolerance once (paired DM1/DM2: $-336.6$/$+278.6$\,J); \texttt{J/Turn} includes drain. Interior slots $2$--$15$ confirm the same pattern (\S\ref{sec:hil}).}
\label{tab:app_2gpu}
\footnotesize
\resizebox{\textwidth}{!}{%
\begin{tabular}{@{}lrrrrrrrr@{}}
\toprule
\textbf{2-GPU Policy Package} & \textbf{15s Excess (Br)} & \textbf{J / Turn} & \textbf{500ms P95} & \textbf{500ms Std} & \textbf{1s (500ms) Peak} & \textbf{Both Act.} & \textbf{Int.\ SLO} & \textbf{Pref.\ Hit} \\
\midrule
\TableTwoGpuPhaseRows
\bottomrule
\end{tabular}}
\end{table*}

\begin{table*}[t]
\centering
\caption{Full $12$-action isolated three-check audit ledger (\S\ref{sec:e2e_gate}, unseen held-out test manifests \texttt{T01/T02} on $2{\times}$ dedicated RTX~6000 Ada, $0$ preemptions, paired with JF26 $1{,}080$\,MWh $k{=}2$ $5$-seed site replay under \texttt{Joint-50} [\texttt{J50}] vs.\ \texttt{Baseline} [\texttt{Base}]). Scenario budgets: J/ag $\le 1.35\times$, $15$\,s excess $\le 500$\,J, $15$\,s rebound $\le 250$\,J, $16$\,s SLO $\ge 95\%$, site PASS $\ge 3/5$ \& rejected $\le 495$\,MWh.}
\label{tab:app_track2_actions}
\footnotesize
\resizebox{\textwidth}{!}{%
\begin{tabular}{@{}lrrrrrrrl@{}}
\toprule
\textbf{Candidate Action (HW + Site Obj.)} & \textbf{$\rho_{\text{KV}}$} & \textbf{J/Ag (Ratio)} & \textbf{15s Ex.} & \textbf{$D_{\min}$} & \textbf{15s Rebound (Pk)} & \textbf{16s SLO} & \textbf{Site PASS (Rej)} & \textbf{External Ground Truth} \\
\midrule
\TableVelevenActionRows
\bottomrule
\end{tabular}}
\end{table*}

\begin{table*}[t]
\centering
\caption{Tier~2 blind unseen hardware action-family ledger (\S\ref{sec:e2e_gate}, blind test manifests \texttt{B01/B02} on $2{\times}$ dedicated RTX~6000 Ada, $1.8$\,s tool wait, $0$ preemptions). Pre-screen labels use $\rho_{\text{KV}}{\le}1$ (\texttt{Screen-Neg}) vs.\ $>1$ (\texttt{Screen-Pos}); verdicts list primary $15$\,s rebound budget ($\le 250$\,J) and $30$\,s sensitivity (\texttt{N2}/\texttt{N6} cross $250$\,J at $30$\,s).}
\label{tab:app_v12_blind}
\footnotesize
\resizebox{\textwidth}{!}{%
\begin{tabular}{@{}lcrrrrrl@{}}
\toprule
\textbf{Blind Action Family (\texttt{B01/B02})} & \textbf{$\rho_{\text{KV}}$ (Screen)} & \textbf{J/Ag (Ratio)} & \textbf{15s Ex.} & \textbf{$D_{\min}$} & \textbf{15s Reb.\ (30s)} & \textbf{16s SLO} & \textbf{Verdict (15s / 30s)} \\
\midrule
\TableVtwelveBlindFamRows
\bottomrule
\end{tabular}}
\end{table*}

\FloatBarrier\clearpage
\section{Supplementary Analysis: When Does an Approval Hold?}
\label{app:approval_holds}

The same intervention can satisfy an event cap and fail a recovery limit. We re-examine the six blind families in Tables~\ref{tab:v12_unified_audit} and~\ref{tab:app_v12_blind} to isolate the effect of the recovery horizon and compare the cost of reaching the primary decisions. All calculations below use the published ledger values within this manuscript; no new trials are included.

\subsection{Holding the Event Test Fixed}
The $15$\,s compliance window measures performance during curtailment. The recovery horizon starts after release. We extend only the latter from $15$ to $30$\,s and retain the $250$\,J cumulative budget. This tests a stricter recovery obligation, not a change in the event cap or a repeat of the hardware experiment.

\begin{table}[h]
\centering
\caption{Recovery headroom for the three primary approvals (from Table~\ref{tab:app_v12_blind}). Margin equals $250$\,J minus rebound.}
\label{tab:app_recovery_headroom}
\footnotesize
\resizebox{\columnwidth}{!}{%
\begin{tabular}{@{}lrrrrl@{}}
\toprule
\textbf{Family} & \textbf{15\,s Reb.} & \textbf{15\,s Mrg.} & \textbf{30\,s Reb.} & \textbf{30\,s Mrg.} & \textbf{30\,s Result} \\
\midrule
\texttt{N1} Piecewise & $0.0$\,J & $+250.0$\,J & Not listed & Not listed & Pass \\
\texttt{N2} Staged & $241.9$\,J & $+8.1$\,J & $276.1$\,J & $-26.1$\,J & Fail \\
\texttt{N6} Immediate & $242.0$\,J & $+8.0$\,J & $283.2$\,J & $-33.2$\,J & Fail \\
\bottomrule
\end{tabular}}
\end{table}

Margin equals $250$\,J minus rebound (Table~\ref{tab:app_recovery_headroom}). \texttt{N2} and \texttt{N6} consume an additional $34.2$\,J and $41.2$\,J, respectively, in the second $15$\,s. Both met the $16$\,s service deadline for all requests and recorded zero event excess. Neither observation predicted the recovery failure. \texttt{N1} retains its reported pass; we do not impute an unreported $30$\,s value.

\subsection{What Probing Buys on the Blind Set}
The full audit and exhaustive probing each approved \texttt{N1}, \texttt{N2}, and \texttt{N6}. The audit used $932$ rather than $1{,}082$\,GPU-seconds, a $13.9\%$ reduction, and $100.5$ rather than $133.9$\,kJ, a $24.9\%$ reduction. These are development-probe costs, not savings in production inference. Running the offline scorer requires no GPU time; collecting its probe inputs does.

The simple empirical rule (\texttt{2k+Lg}) also matched all six primary labels without probing. Thus the blind set does not establish an accuracy or cost advantage over that rule. The audit provides measurements that explain the verdicts and allow a revised recovery budget to be evaluated when the necessary traces are available.

\subsection{Scope of the Decision}
A defensible approval names the meter, event window, recovery horizon, energy budget, and service deadline. The board measurements do not certify a facility-level commitment. In the separate synthetic site replay, a cohort count weights all admissions equally, while lifetime energy weights each cohort by demand. Reporting both reveals whether a gain in admissions came at the expense of serving larger workloads.

\end{document}